\documentclass[aps,nofootinbib,notitlepage,superscriptaddress,twocolumn,10pt,prd,floatfix]{revtex4-1}
\pdfoutput=1

\usepackage[T1]{fontenc}
\usepackage[utf8]{inputenc}
\usepackage[margin=0.8in]{geometry}
\usepackage{amsmath,amssymb,mathtools}
\usepackage{graphicx}
\usepackage{booktabs}
\usepackage{enumitem}
\usepackage[caption=false]{subfig}
\usepackage[colorlinks=true,linkcolor=red,urlcolor=blue]{hyperref}

\setlist[itemize]{leftmargin=*,topsep=3pt,itemsep=3pt,parsep=1pt}
\setlist[itemize,2]{label=$\circ$}
\setlist[itemize,3]{label=--}

\newcommand{\xe}{x_e}
\newcommand{\xHI}{x_{\mathrm{HI}}}
\newcommand{\fHe}{f_{\mathrm{He}}}
\newcommand{\Leff}{\mathcal{L}_{\mathrm{eff}}}
\newcommand{\cmb}{D_{\mathrm{CMB}}}

\begin{document}

\title{Normalizing Flow Reionization Likelihood for Cosmological and Astrophysical Constraints}

\author{Giorgio Tolomelli}
\affiliation{Department of Physics, University of Genova, Via Dodecaneso 33, 16146, Italy}
\author{Marco Raveri}
\affiliation{Department of Physics, INFN and INAF, University of Genova, Via Dodecaneso 33, 16146, Italy}
\author{Wayne Hu}
\affiliation{Kavli Institute for Cosmological Physics, Enrico Fermi Institute,
and Department of Astronomy \& Astrophysics, University of Chicago, Chicago IL 60637}

\begin{abstract}
The standard cosmological analysis of the cosmic microwave background (CMB) models reionization as a step-like transition. We show that current data disfavor this model, and that the optical depth $\tau$, which is degenerate with the amplitude of the primordial fluctuations, depends on the assumed ionization history. 
We perform a principal-component analysis of reionization, which assumes no functional form for its history between $5 < z< 30$, with CMB data from Planck, ACT and SPT-3G, and find $\tau=0.063\pm0.006$, of which $\tau_8=0.013\pm0.008$ comes from $z>8$ ($\tau<0.074$ and $\tau_8<0.026$ at the $95\%$ confidence level).
We provide the resulting posterior as a normalizing flow effective CMB likelihood that can constrain any model for the ionization history in this range, orders of magnitude faster than a Boltzmann solver.
We also build a likelihood for current astrophysical constraints on the neutral hydrogen
fraction and for the kinetic Sunyaev--Zel'dovich (kSZ) amplitude.
As worked examples we constrain four reionization models with both likelihoods.
The CMB alone does not distinguish them. With the astrophysical data and the kSZ amplitude, the standard step-like transition is disfavored at $2.5\sigma$ against a single transition that occurs significantly more slowly. Other, more flexible reionization histories, including ones with an additional early partial ionization, remain allowed: they keep $\tau_8\simeq0.006$--$0.007$, against $\tau_8\lesssim0.001$ for the single transitions, and improved data at $z>8$ can distinguish them.
\end{abstract}

\maketitle

\section{Introduction} \label{Sec:Introduction}
The cosmic microwave background (CMB) has established $\Lambda$CDM as the standard cosmological model~\cite{Planck:2018vyg}.
Among its ingredients, the epoch of reionization remains one of the least understood.
CMB analyses usually summarize it with a single number, the Thomson optical depth $\tau$ to recombination, under the assumption of a sharp, step-like transition.
Scattering off the free electrons suppresses the primary anisotropy spectra by $e^{-2\tau}$, so the small-scale spectra measure the combination $A_s e^{-2\tau}$ rather than the primordial scalar amplitude, $A_s$, alone.
The uncertainty in $\tau$ therefore propagates to the amplitude of matter fluctuations, and to any inference that compares the CMB with the growth of structure, such as CMB lensing analyses~\cite{Planck:2018lbu,ACT:2023dou,ACT:2023kun,SPT:2023jql} and bounds on the sum of the neutrino masses $\sum m_\nu$.
This limitation has become pressing now that the DESI baryon acoustic oscillations (BAO) measurements and the CMB together give $\sum m_\nu<0.064\,\mathrm{eV}$ in $\Lambda$CDM~\cite{DESI:2025zgx}.
Without the large-scale polarization, small-scale CMB, CMB lensing and BAO data together prefer $\tau=0.091\pm0.011$~\cite{Jhaveri:2025neg}.

The most direct and powerful CMB measurement of $\tau$ comes from the $E$-mode polarization on large angular scales.
Thomson scattering of the temperature quadrupole during reionization generates a feature at the lowest multipoles, whose amplitude is set by $\tau$ and whose shape depends on how the ionization evolves with redshift~\cite{Zaldarriaga:1996ke,Hu:1997hv,Kaplinghat:2002vt,Holder:2003eb}.
The standard analysis models reionization as a step-like transition in the ionization history $\xe(z)$~\cite{Lewis:2008wr}.
With this model, Planck 2018 finds $\tau=0.054\pm0.007$~\cite{Planck:2018vyg}, and the SRoll2 maps, with lower large-scale systematics, give $\tau=0.059\pm0.006$~\cite{Delouis:2019bub,Pagano:2019tci}.
By construction, this model has negligible ionization before the transition, saturates quickly after it, and is symmetric around its midpoint.
Assuming it therefore discards part of the information in the $E$-mode spectrum~\cite{Kaplinghat:2002vt,Holder:2003eb,Mortonson:2007hq,Heinrich:2016ojb}.

The principal component (PC) method removes this assumption~\cite{Hu:2003gh,Mortonson:2007hq}. A few PCs of the $E$-mode Fisher matrix capture the effect of any ionization history, within a given redshift range, on the large-angle $E$-mode spectrum.
This technique has already been applied to WMAP~\cite{Mortonson:2007hq,Mortonson:2008rx} and Planck data~\cite{Heinrich:2016ojb,Heinrich:2018btc,Millea:2018bko,Planck:2018vyg}.
The Planck 2015 data preferred a contribution to the optical depth from $z>15$ at the $2\sigma$ level~\cite{Heinrich:2016ojb,Heinrich:2018btc}.
With the lower large-scale systematics of later Planck data, this preference became an upper limit~\cite{Millea:2018bko,Planck:2018vyg}, whose value depends on the prior over ionization histories~\cite{Millea:2018bko,Heinrich:2021ufa}.
In Ref.~\cite{Heinrich:2021ufa} the authors turned the PC constraints from Planck 2018 and SRoll2 into an effective likelihood, \texttt{RELIKE}: a kernel density estimate (KDE) of the posterior of five PC amplitudes on $6<z<30$.
This computes the CMB likelihood of any ionization history in that range using the PC expansion, without rerunning the more expensive CMB calculation.
Since then, ACT DR6~\cite{AtacamaCosmologyTelescope:2025blo} and SPT-3G D1~\cite{SPT-3G:2025bzu} have improved the small-scale CMB measurements.
Neither experiment measures the reionization bump, but they tighten the $\Lambda$CDM parameters over which the reionization constraints are marginalized.
Through the lensing smoothing of the acoustic peaks, they are also sensitive to $A_s$ and hence to $\tau$ at fixed $A_s e^{-2\tau}$.

While the CMB constrains reionization through redshift-integrated quantities, astrophysical observations measure the neutral hydrogen fraction $\xHI$ of the intergalactic medium (IGM) at specific redshifts~\cite{Fan:2022fhc}.
These measurements include dark gaps and dark pixels in the Lyman-series forests of quasars~\cite{Zhu:2022rkx,Davies:2025zbl}; Ly$\alpha$ damping wings~\cite{Miralda-Escude:1997ham} in the spectra of quasars~\cite{Greig:2021hpl,Durovcikova:2024nzi} and of gamma-ray burst (GRB) afterglows~\cite{Totani:2005ng,Totani:2013nra,Fausey:2024xwt}; the equivalent widths (EWs), luminosity functions (LFs) and clustering of Ly$\alpha$-emitting galaxies~\cite{Mason:2019ixe,2020ApJ...904..144J,Whitler:2019nul,2022MNRAS.517.3263B,2022ApJ...927...36W,2025ApJS..277...37U}; and JWST spectroscopy of galaxies up to $z\simeq13$, through Ly$\alpha$ emission and visibility~\cite{2024ApJ...975..208T,2025ApJS..278...33K,Zhu:2026auu} and damping wings~\cite{Umeda:2025kwj,Mason:2025xae}.
Compilations of these measurements give the optical depth without the CMB large-scale polarization: $\tau=0.0492^{+0.0014}_{-0.0030}$ from the $\xHI$ constraints with BAO and Big Bang nucleosynthesis~\cite{Elbers:2025xvk}, and $\tau\simeq0.055$ from $\xHI(z)$ with the Planck spectra excluding the large-scale $E$ modes~\cite{Kageura:2026ryq}.
Combining the Planck likelihoods with the Lyman-series forests gives a midpoint of reionization at $z=7.7^{+0.7}_{-0.8}$~\cite{Lopez:2026zdm}.

The kinetic Sunyaev--Zel'dovich (kSZ) effect~\cite{Sunyaev:1980nv} adds information on the duration of reionization: its patchy component, sourced by the growing ionized regions, increases with the duration~\cite{Gruzinov:1998un,Knox:1998fp,Zahn:2011vp,Battaglia:2012im}.
SPT-3G D1 measured the kSZ power at $\ell=3000$~\cite{SPT-3G:2026mcr}, which simulation-dependent scalings relate to the midpoint and duration of the reionization history~\cite{Calabrese:2014gwa,Trac:2021qbn,Kramer:2025uwv}.

The optical depths inferred from the astrophysical data agree with the large-scale polarization, while the value preferred by the CMB acoustic peaks, CMB lensing and BAO is substantially higher~\cite{Elbers:2025xvk,Jhaveri:2025neg}.
This value is hard to reach by changing the main transition.
With the end of reionization fixed by the Ly$\alpha$ forest, $\tau$ also constrains its duration, and $\tau\simeq0.09$ is in $\approx2\sigma$ tension with the SPT patchy kSZ limits for monotonic histories~\cite{Cain:2025usc}, for which most probes, including the patchy kSZ, also mildly prefer a late start~\cite{Cain:2024fbi}.
Ionization at high redshift, before the main transition, could instead supply the additional optical depth: for example, a transient early ionization at $z\simeq20$--$25$ by supermassive Population~III (Pop~III) stars~\cite{Tan:2025cua} can raise $\tau$ to $\simeq0.09$ while remaining consistent with the kSZ and Ly$\alpha$ forest constraints~\cite{Bansal:2026rwr}.
For the same $\tau$, a flash at $z\simeq20$--$25$ gives less $EE$ power than a late reionization at $\ell\lesssim6$, and more at $\ell\gtrsim6$~\cite{Tan:2025obi}. Whether the CMB allows such histories depends on the shape of the reionization bump. Our PC constraints test this directly: the flash history of Ref.~\cite{Bansal:2026rwr} has an optical depth from $z>8$ of $\tau_8\simeq0.046$, against $\tau_8=0.013\pm0.008$ from the CMB alone.  
Nonetheless, this relatively small allowed increase can help reduce the tension between the CMB and BAO measurements.

First, we extend the PC basis down to $z=5$, where the current $\xHI$ constraints indicate a negligible neutral fraction, so that it covers $5<z<30$.  Then we construct its effective likelihood and combine it with the astrophysical probes.
We build the PC basis on $5<z<30$ with a modified version of \texttt{CAMBv2.0}~\cite{Lewis:2026mif}, lowering the minimum redshift from $6$ to $5$.
We then constrain five PC amplitudes with Planck PR3 and SRoll2 on large scales and with Planck, ACT DR6 and SPT-3G D1 on small scales, both for fixed and for free lensing amplitude $A_L$~\cite{Calabrese:2008rt}.
From the amplitudes we obtain model-independent constraints on the optical depth, $\tau=0.063\pm0.006$, and on the part collected at $z>8$, $\tau_8\equiv\tau(8,30)=0.013\pm0.008$, which separates histories with an early partial ionization from a single late transition.
We replace the KDE of \texttt{RELIKE} with a normalizing flow (NF)~\cite{Rezende:2015ocs,Papamakarios:2019fms}, trained on the PC chains with \texttt{Tensiometer}~\cite{Raveri:2021wfz,Raveri:2024dph}.
The flow gives the effective CMB likelihood of any history on the PC interval, already marginalized over the $\Lambda$CDM and nuisance parameters.
We call the resulting likelihood code \texttt{CosmoXe}. With a sampler that also computes the Bayesian evidence, such as Nautilus~\cite{Lange:2023ydq}, it gives the posterior and the evidence of a model in under two CPU-minutes, so that models can be compared quickly; the full CMB analysis of the standard step-like model, the fixed-width tanh of Sec.~\ref{Sec:ProjectionToStandardTanh}, with an Einstein--Boltzmann solver, takes more than $10^4$ times longer (Sec.~\ref{Sec:PrincipalComponentNormalizingFlowLikelihood}).

We also build \texttt{AstroXHI}, a \texttt{Cobaya}~\cite{Torrado:2020dgo} likelihood with a catalog of 36 published constraints on $\xHI$ at $4.875\leq z\leq11$ and with the SPT-3G kSZ amplitude.
Where a source shows its posterior of $\xHI$, the likelihood uses that curve.
It also handles detections with asymmetric errors, one-sided limits, the redshift range over which each constraint averages, and the difference between volume- and mass-weighted ionization fractions.
For the kSZ likelihood we include additive and multiplicative systematic error parameters that can be used to characterize component separation and simulation-based calibrations.

We apply the CMB, $\xHI$ and kSZ likelihoods to four models: the fixed-width tanh, which also validates the effective likelihood; the free-width tanh; a double tanh with a partially ionized plateau before the main transition; and the modified-Weibull history of AMBER~\cite{Trac:2021qbn}.
The CMB alone does not distinguish them.
With the $\xHI$ constraints and the kSZ amplitude, the fixed-width tanh is disfavored at $2.5\sigma$ against the free-width tanh.
The other three models fit equally well but differ in the optical depth they collect at $z>8$: the histories with an early partial ionization keep $\tau_8\simeq0.006$--$0.007$, against $\tau_8\lesssim0.001$ for the single transitions, so that improved data at $z>8$ can distinguish them.

The paper is organized as follows.
In Sec.~\ref{Sec:ReionizationHistoryWithPrincipalComponents} we review the PC method and define our basis.
In Sec.~\ref{Sec:CMBDatasetsAndCosmologicalModel} we describe the CMB data and the cosmological model, and in Sec.~\ref{Sec:PrincipalComponentConstraints} we present the PC constraints.
In Sec.~\ref{Sec:PrincipalComponentNormalizingFlowLikelihood} we present the NF likelihood and in Sec.~\ref{Sec:DirectMeasurementsLikelihood} the astrophysical likelihoods.
In Sec.~\ref{Sec:ExampleCases} we apply them to explicit models, which we compare in Sec.~\ref{Sec:ModelComparison}.
We conclude in Sec.~\ref{Sec:Conclusions}.
In the appendices we test our choices for the reionization analysis.
Appendices~\ref{App:CompletenessTests}--\ref{App:UsvsRELIKE} check the completeness and statistical orthogonality of the PC basis and compare our constraints with those of \texttt{RELIKE}.
Appendix~\ref{App:DirectLikelihood} describes the \texttt{AstroXHI} catalog and likelihood and tests the robustness of its default choices: the redshift windows, the smoothing width of the one-sided limits, the shapes of the likelihood terms, and the use of the published constraints at face value, including the influence of the single most model-dependent constraint.
Appendix~\ref{App:kSZCalibration} calibrates the kSZ scaling and tests its dependence on the simulation- and modeling-based calibration parameters.

\section{Reionization history with Principal Components} \label{Sec:ReionizationHistoryWithPrincipalComponents}

To measure how much optical depth comes from each epoch without assuming a functional form, we describe the history by the principal components that the CMB can determine.
Principal component analysis (PCA) is a linear dimensionality reduction technique commonly used in data analysis~\cite{2016RSPTA.37450202J}.
Applied to reionization~\cite{Hu:2003gh}, it describes the ionization history $\xe(z)$ through the amplitudes of a small set of PCs.
This compression can be made observationally complete with respect to the CMB $E$-mode polarization~\cite{Hu:2003gh}.
We build the PCs on the redshift interval $z \in [z_{\min}=5,\,\,\, z_{\max}=30]$ sampled with grid spacing $\delta z=0.25$, around a constant fiducial history $\xe^{\rm fid}=0.15$ that is joined linearly to \texttt{CAMB}'s default history at the two ends of the interval, as in Ref.~\cite{Heinrich:2021ufa}.
Explicitly, we define the fiducial reionization history $\xe^{\rm fid}(z)$ as
\begin{align}
    \xe^{\rm fid}(z) =
    \begin{cases}
        1+\fHe & z=5,\\
        0.15 & 5+\delta z\leq z\leq30-\delta z,\\
        0 & z=30,
    \end{cases}
\end{align}
with linear transitions between these values.
Here $\fHe$ is the ratio of the helium to hydrogen number densities, so that at $z_{\min}$ hydrogen is fully ionized and helium singly ionized.
We specify a reionization history by its values at the nodes of the redshift grid, which we smooth with a Gaussian of width $0.015$ in $\ln(1+z)$.
We perturb only the interior nodes, not the two endpoints of the interval.
Relative to the earlier \texttt{RELIKE} analysis on $6<z<30$~\cite{Heinrich:2021ufa}, we lower $z_{\min}$ to $5$.
On this interval, we expand a reionization history as~\cite{Hu:2003gh,Mortonson:2007hq}
\begin{align} \label{Eq:bullet-pc-expansion}
    \xe(z) = \xe^{\rm fid}(z) + \sum_{a=1}^{N_{\rm PC}} m_a S_a(z).
\end{align}
Here $N_{\rm PC}$ is the number of PCs retained in the expansion, $S_a(z)$ is the $a$-th PC and $m_a$ its amplitude, the projection onto $S_a(z)$ of the deviation of the history from the fiducial one.

\begin{figure}[tbp]
    \centering
    \includegraphics[width=\columnwidth]{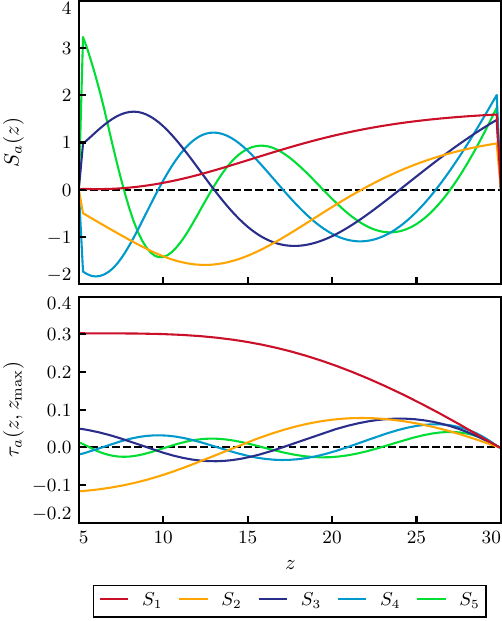}
    \caption{ \label{Fig:eigenfunctions}
        Reionization principal-component basis used in this work. \textit{Upper panel:} The first five Fisher eigenfunctions $S_a(z)$, ordered by increasing Fisher variance. \textit{Lower panel:} The cumulative optical-depth contribution between $z$ and $z_{\max}=30$ from each unit-amplitude mode.
    }
\end{figure}

The PC functions $S_a(z)$ are the eigenvectors of the Fisher matrix~\cite{Tegmark:1996bz} for perturbations of $\xe(z)$ at the interior nodes $z_i$, measured through cosmic-variance-limited $E$-mode polarization~\cite{Hu:2003gh,Mortonson:2007hq}:
\begin{align} \label{Eq:bullet-fisher}
    F_{ij} ={}& \sum_{\ell=2}^{100} \frac{2\ell+1}{2}
    \frac{\partial\ln C_\ell^{EE}}{\partial \xe(z_i)}
    \frac{\partial\ln C_\ell^{EE}}{\partial \xe(z_j)}\nonumber\\
    ={}& \sum_a \frac{S_a(z_i)S_a(z_j)}{\sigma_a^2}.
\end{align}
Here $C_\ell^{EE}$ is the $E$-mode angular power spectrum at multipole $\ell$ and $\sigma_a^2$ is the Fisher variance of the $a$-th mode.
We compute the Fisher matrix around the fiducial history $\xe^{\rm fid}(z)$, using Planck-2018 best-fit cosmological parameters~\cite{Planck:2018vyg} and our modified version of \texttt{CAMB}~\cite{Lewis:2026mif}.
We take derivatives at constant $A_s e^{-2 \tau}$ and truncate the sum at $\ell=100$, as in Ref.~\cite{Heinrich:2021ufa}.
Both choices isolate the Fisher information in the low-$\ell$ $E$ modes generated by reionization.
The PCs are defined up to a sign, which we fix by requiring
\begin{align} \label{eq:sign_conv}
    S_a(z_{\max}-\delta z)>0.
\end{align}
The diagonalization of the Fisher matrix returns eigenvectors of unit norm, $v_i v^i =1$, but since we interpret them as continuous functions of redshift, we rescale them to the normalization of Refs.~\cite{Mortonson:2007hq,Heinrich:2021ufa},
\begin{align}
    \int_{z_{\min}}^{z_{\max}} \, S_a(z)S_b(z)\,
     \mathrm{d}z &=(z_{\max}-z_{\min})\delta_{ab},
\end{align}
with linear interpolation between the nodes. Here $\delta_{ab}$ is Kronecker's delta.
With this normalization, we can derive the PC amplitudes of a given reionization history $\xe(z)$ from the projection~\cite{Mortonson:2007hq,Heinrich:2021ufa}
\begin{align} \label{Eq:bullet-project}
    m_a&=
    \int_{z_{\min}}^{z_{\max}}
    \frac{\left[\xe(z)-\xe^{\rm fid}(z)\right]S_a(z)}{z_{\max}-z_{\min}}\,\mathrm{d}z.
\end{align}
We rank-order the PCs by increasing Fisher variance $\sigma_a^2=1/\lambda_a$, where $\lambda_a$ is the eigenvalue of the Fisher matrix associated with the eigenvector $S_a(z)$.
The first two, $S_1(z)$ and $S_2(z)$, still carry most of the information on the balance between the low- and high-redshift contributions to the optical depth, with the same interpretation as in Ref.~\cite{Heinrich:2021ufa}, while higher modes describe finer and more local features of $\xe(z)$.
We retain the first $N_{\rm PC}=5$ modes, illustrated in Fig.~\ref{Fig:eigenfunctions}.
Completeness tests, discussed in App.~\ref{App:CompletenessTests}, support this choice for the observables considered here.

When the projection of a physical reionization history is truncated to the first $N_{\rm PC}$ modes, the projected history can appear unphysical, i.e.\ it can lie outside the range $0\leq\xe\leq\xe^{\max}$, where $\xe^{\max}$ is the largest ionization fraction allowed on the PC interval, $1+f_{\rm He}$ in this work.
We do not reject the model for this reason but interpret its reconstructed $x_e(z)$ as an effective reionization history.
This is intrinsic to the dimensionality reduction that the PCA is meant to achieve, and it prevents us from imposing strict physicality priors on the projected history.
We therefore adopt two broad physicality conditions, which are necessary, although not sufficient, for a physical history, following Refs.~\cite{Mortonson:2007hq,Heinrich:2016ojb,Heinrich:2021ufa}.
The first condition bounds each amplitude individually,
\begin{align} \label{Eq:bullet-hh-individual}
    m_a^-&\leq m_a\leq m_a^+,
\end{align}
where
\begin{align} \label{Eq:bullet-hh-individual-bounds}
    m_a^{\pm}&=
        \int_{z_{\min}}^{z_{\max}} \frac{S_a(z)\left[\xe^{\max}-2\xe^{\rm fid}(z)\right]
    \pm\xe^{\max}|S_a(z)|}{2(z_{\max}-z_{\min})}
\,\mathrm{d}z.
\end{align}
The second condition bounds the amplitudes jointly,
\begin{align} \label{Eq:bullet-hh-radius}
    \sum_{a=1}^{N_{\rm PC}}m_a^2
    &\leq\left(\xe^{\max}-\xe^{\rm fid}\right)^2.
\end{align}
For our $N_{\rm PC}=5$, $z_{\min}=5$ basis this constrains the amplitudes to lie within a sphere of radius $\xe^{\max}-\xe^{\rm fid}\simeq0.93186$.

\section{CMB Datasets and cosmological model} \label{Sec:CMBDatasetsAndCosmologicalModel}

We now constrain the PC amplitudes with available CMB data.
Our baseline CMB likelihood combines Planck PR3~\cite{Planck:2019nip}, ACT DR6~\cite{AtacamaCosmologyTelescope:2025blo}, and SPT-3G D1~\cite{SPT-3G:2025bzu}.
On large angular scales we use the Planck PR3 Commander $TT$ likelihood at $2\leq\ell\leq29$~\cite{Planck:2019nip} and the Planck SRoll2 $EE$ likelihood over the same multipoles~\cite{Delouis:2019bub,Pagano:2019tci}, where $TT$ and $EE$ denote the temperature and $E$-mode polarization power spectra.
We also tested PR4~\cite{Planck:2020olo} in combination with SRoll2 and found no significant difference.

On small angular scales we use the foreground-marginalized lite likelihoods of the three experiments.
For Planck we use PR3 Plik-lite, with $TT$ through $\ell=1000$ and $TE$ and $EE$ through $\ell=600$~\cite{Planck:2019nip}.
For ACT we use the DR6 CMB-only likelihood.
We remove the first eight $TT$ bandpowers, which leaves 37 $TT$ bins with effective multipoles $1000.5\leq\ell_{\rm eff}\leq6125.5$, and retain all 45 $TE$ and 45 $EE$ bins with $600.5\leq\ell_{\rm eff}\leq6125.5$~\cite{AtacamaCosmologyTelescope:2025blo}.
For SPT we use the SPT-3G D1 lite likelihood, retaining all 52 $TT$ bins over $400\leq\ell\leq3000$ and all 72 $TE$ and 72 $EE$ bins over $400\leq\ell\leq4000$~\cite{SPT-3G:2025bzu}.
We evaluate the ACT and SPT likelihoods with \texttt{candlv2.2.0}~\cite{Balkenhol:2024sbv} and use Cobaya's native likelihoods for Planck~\cite{Torrado:2020dgo}.
We remove the optical-depth priors internal to the ACT and SPT likelihoods, to avoid double counting the information from large-scale polarization.

We neglect the cross-covariances between the CMB experiments and add the individual log-likelihoods, since the scale cuts above remove most of the covariance between them.
The Planck cuts are those of the P-ACT combination of Ref.~\cite{AtacamaCosmologyTelescope:2025blo}.
For ACT we are more conservative than P-ACT, which keeps the $TT$ bandpowers from $\ell=600$: we also remove those below $\ell=1000$, where they overlap with the Planck $TT$ data.

We tie the Planck and ACT temperature calibrations, $A_{\rm Planck}=A_{\rm ACT}$, with broad bounds $0.5<A_{\rm ACT}<1.5$ and a single dipole-calibration prior $\text{Gaussian}(1,0.003^2)$~\cite{AtacamaCosmologyTelescope:2025blo}.
The remaining calibration priors are $P_{\rm ACT}\propto\text{Uniform}(0.9,1.1)$ for the ACT polarization calibration~\cite{AtacamaCosmologyTelescope:2025blo}, $T_{\rm cal}^{\rm SPT}\propto\text{Uniform}(0.9,1.1)$ together with the D1-lite internal $\text{Gaussian}(1,0.0036^2)$ prior for the SPT temperature calibration~\cite{SPT-3G:2025bzu}, and $E_{\rm cal}^{\rm SPT}\propto\text{Uniform}(0.8,1.2)$ for the SPT polarization calibration~\cite{SPT-3G:2025bzu}.

We compute theoretical power spectra with our modified version of \texttt{CAMBv2.0}, using the accuracy setting \texttt{AccuracyTarget=1}~\cite{Lewis:2026mif}.
We verified that this setting is sufficient for our data combination by benchmarking it against \texttt{CAMBv1.6.6}~\cite{Lewis:1999bs} + CosmoRec~\cite{Chluba:2010ca} run with highly conservative accuracy settings~\cite{Hill:2021yec, AtacamaCosmologyTelescope:2025nti, McCarthy:2021lfp, SPT-3G:2022hvq}.
The numerical differences are negligible, while the computation is substantially faster.

Our baseline model is flat-$\Lambda$CDM with one massive neutrino of total mass $0.06\,\mathrm{eV}$ and an effective number of relativistic species $N_{\rm eff}=3.044$.
We vary five standard cosmological parameters: the physical baryon and cold dark matter densities, $\Omega_b h^2$ and $\Omega_c h^2$; the approximate angular size of the sound horizon at recombination, $\theta_{\rm MC}$; and the logarithmic amplitude, $\ln(10^{10}A_s)$, and spectral index, $n_s$, of the primordial scalar power spectrum.
We sample them with the uniform priors listed in Table~\ref{Tab:cosmological-priors}.
The optical depth is not an independent parameter but is derived from the PC amplitudes $m_a$ that describe the reionization history.
We sample the amplitudes uniformly within the intervals of Table~\ref{Tab:pc-sampling-boxes}.
To test the impact of the phenomenological parameter $A_L$ on the reionization constraints, we either fix $A_L=1$ or vary it with a uniform prior in $[0,10]$.

We sample the posterior with Cobaya's adaptive Metropolis Markov chain Monte Carlo (MCMC) sampler~\cite{Torrado:2020dgo,Lewis:2002ah,Lewis:2013hha}, requiring a Gelman--Rubin statistic $R-1<0.01$ for all chains~\cite{Gelman:1992zz} and removing the first 30\% of the samples as burn-in.
We obtain best fits with a dedicated Cobaya minimization, run after the chains have converged.

\begin{table}[t]
    \caption{\label{Tab:cosmological-priors}
        Uniform sampling priors on the five standard cosmological parameters varied in the baseline flat-$\Lambda$CDM analysis.
    }
    \centering
    \begin{tabular*}{\columnwidth}{@{\extracolsep{\fill}}lrr@{}}
        \toprule
        Parameter & Lower bound & Upper bound \\
        \midrule
        $\Omega_b h^2$       & $0.005$ & $0.1$  \\
        $\Omega_c h^2$       & $0.001$ & $0.99$ \\
        $100\theta_{\rm MC}$ & $0.5$   & $10$   \\
        $\ln(10^{10}A_s)$    & $1.61$  & $3.91$ \\
        $n_s$                & $0.8$   & $1.2$  \\
        \bottomrule
    \end{tabular*}
\end{table}
\begin{table}[t]
    \caption{\label{Tab:pc-sampling-boxes}
        Uniform sampling intervals for the reionization PC amplitudes.
        The stated bounds include their endpoints; modes with $a\geq5$ share the same interval.
    }
    \centering
    \begin{tabular*}{\columnwidth}{@{\extracolsep{\fill}}lrr@{}}
        \toprule
        Amplitude & Lower bound & Upper bound \\
        \midrule
        $m_1$        & $-0.6$ & $0.6$ \\
        $m_2$        & $-0.8$ & $0.8$ \\
        $m_3$        & $-1.0$ & $1.0$ \\
        $m_4$        & $-1.0$ & $1.0$ \\
        $m_{a\geq5}$ & $-1.0$ & $1.0$ \\
        \bottomrule
    \end{tabular*}
\end{table}

\section{Principal-Component Constraints} \label{Sec:PrincipalComponentConstraints}

\begin{figure}[tbp]
    \centering
    \includegraphics[width=\columnwidth]{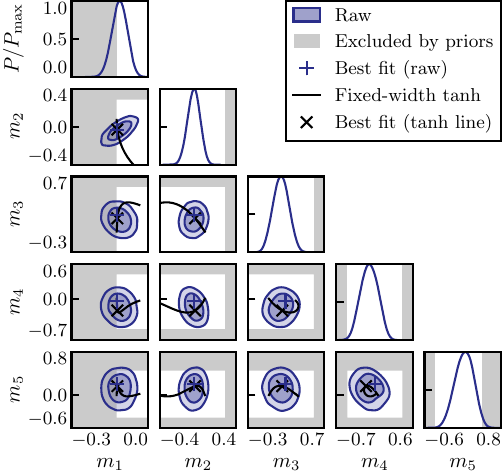}
    \caption{ \label{Fig:pc_amplitudes_cmb_only_raw}
        Marginalized one- and two-dimensional CMB-only posteriors for the first five PC amplitudes, with $A_L=1$ and before imposing physicality conditions. Contours enclose the $68\%$ and $95\%$ credible regions. Regions excluded by at least one of the physicality conditions are shaded.
        The $+$ marks the best fit. The solid line is the fixed-width tanh model projected onto the PCs for reionization redshifts $5.1\leq z_{\rm re}\leq15$, and the $\times$ is its best fit.
    }
\end{figure}

The CMB constrains the broad shape of reionization through a few correlated PC amplitudes.
In Fig.~\ref{Fig:pc_amplitudes_cmb_only_raw} we show the CMB-only constraints on the first five PC amplitudes for fixed $A_L=1$.
These are the raw posteriors, obtained before imposing the physicality conditions of Eqs.~(\ref{Eq:bullet-hh-individual}) and~(\ref{Eq:bullet-hh-radius}), whose excluded regions are shaded in the figure.
As we can see, the PC amplitudes are correlated with each other.
By construction, they are uncorrelated only for a cosmic-variance-limited measurement of the fiducial $EE$ spectrum alone.
The real data are neither cosmic-variance limited nor drawn from the fiducial model, and they also include $TT$ and $TE$.
We discuss the stability of the PC expansion and the correlation of the higher modes in Apps.~\ref{App:CompletenessTests} and~\ref{App:StabilityOfThePCBasis}.
Overall, we find that the results are stable when we increase the number of PCs in the analysis.

\begin{figure}[tbp]
    \centering
    \includegraphics[width=\columnwidth]{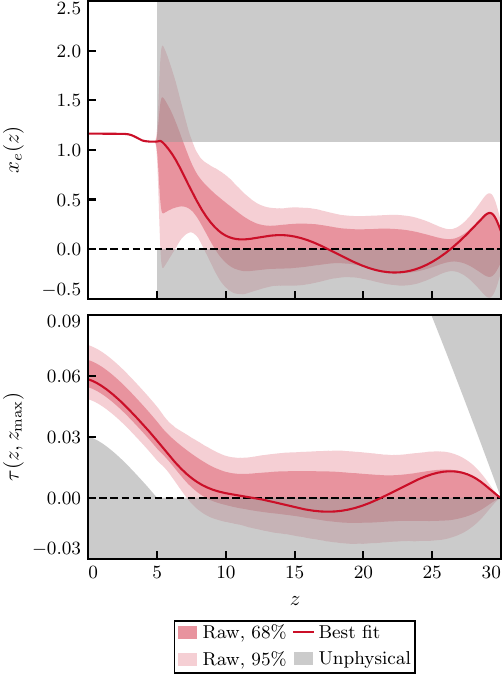}
    \caption{ \label{fig:pc_history_and_tau_cmb_only}
        \textit{Upper panel:} Posterior constraints on the effective reionization history from the CMB without the physicality priors. \textit{Lower panel:} The resulting cumulative optical-depth posteriors.
        In both panels the shaded regions are strictly unphysical and the solid lines show the best fit.
    }
\end{figure}

Figure~\ref{fig:pc_history_and_tau_cmb_only} shows the corresponding constraints on the effective reionization history and on the cumulative optical depth $\tau(z,z_{\max})$, the Thomson optical depth contributed by redshifts between $z$ and $z_{\max}$.
As expected, the CMB is sensitive only to the broad shape of reionization and cannot resolve its finer details.

\subsection{Effect of physicality priors} \label{Sec:EffectOfPhysicalityPriors}

Imposing the physicality conditions, which all reionization models must satisfy, changes the allowed range of the PC amplitudes, particularly for the lowest-order modes.
Once they are imposed, the CMB gives $\tau=0.063\pm0.006$, of which $\tau_8=0.013\pm0.008$ comes from $z>8$.

\begin{figure}[tbp]
    \centering
    \includegraphics[width=\columnwidth]{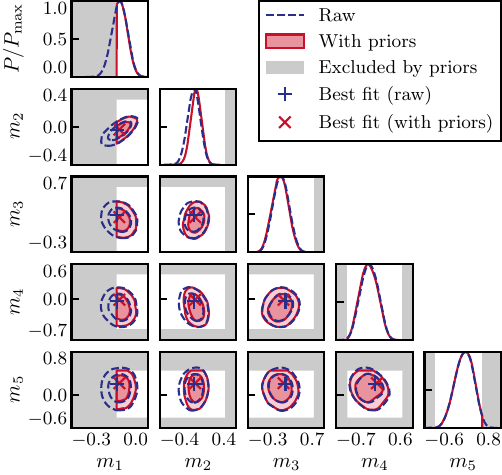}
\caption{ \label{Fig:pc_amplitudes_physicality_effect}
    Effect of physicality conditions on the marginalized CMB-only posteriors for the five PC amplitudes. Dashed contours represent the original posterior while solid contours represent the posterior after applying the bounds in Eqs.~\eqref{Eq:bullet-hh-individual} and \eqref{Eq:bullet-hh-radius}. Best-fit points are marked as crosses.
    The shaded region is excluded by the physicality conditions. Best-fit points do not change significantly when applying the physicality priors.
}
\end{figure}

Figure~\ref{Fig:pc_amplitudes_physicality_effect} compares the marginalized CMB-only posteriors of the first five PC amplitudes before and after imposing the physicality conditions.
The best fit lies within the allowed region and therefore does not change when the physicality priors are applied.
The first physicality prior in Eq.~(\ref{Eq:bullet-hh-individual}) removes about $36\%$ of the posterior mass.
The main effect is on $m_1$, where the most negative third of the posterior is discarded ($35\%$ of the raw posterior lies below $m_1^-$).
Through its correlation with $m_1$, the negative part of the $m_2$ posterior is also suppressed and the distribution shifts slightly toward positive values.
The contours of the higher PCs are only slightly clipped, and some of them change because of the correlation with the clipped parameters.
For $N_{\rm PC}=5$, the second physicality prior removes no region allowed by the first one.

\begin{figure}
    \centering
    \includegraphics[width=\columnwidth]{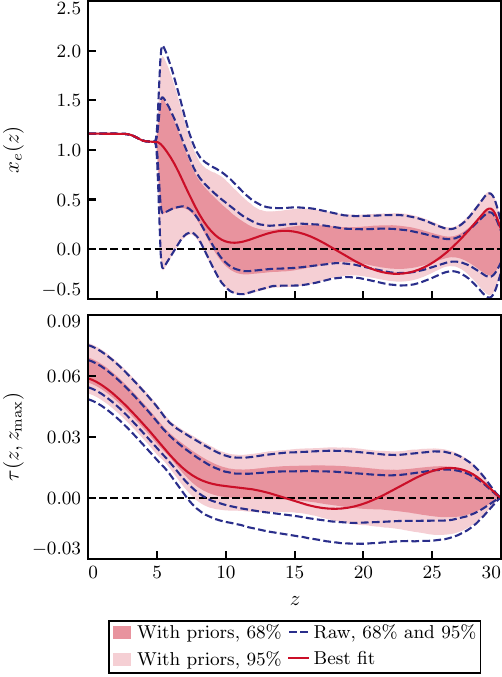}
    \caption{ \label{fig:raw_vs_cleansed_history}
        \textit{Upper panel:} Posterior constraints on the effective reionization history from CMB with (filled bands) and without (dashed lines) physicality priors. \textit{Lower panel:} The resulting cumulative optical-depth posteriors.
    }
\end{figure}

Figure~\ref{fig:raw_vs_cleansed_history} compares the effective reionization histories and cumulative optical-depth posteriors before and after these cuts.
The cuts mainly reduce the extent of negative values of $\tau(z,z_{\max})$, especially at $10 \lesssim z \lesssim 25$.

\begin{figure}[tbp]
    \centering
    \includegraphics[width=\columnwidth]{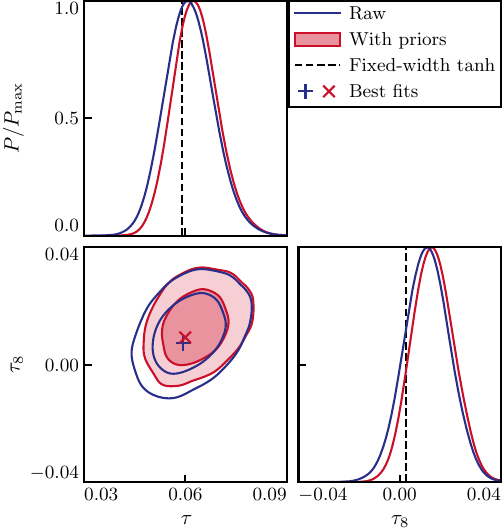}
\caption{\label{Fig:cleansed_vs_raw_tau_tau_8}
    Effect of the physicality conditions on the joint CMB-only posterior of the total optical depth $\tau$ and the contribution $\tau_8$ from $z>8$. The comparison shows the distributions before and after applying both conditions in Eqs.~\eqref{Eq:bullet-hh-individual} and~\eqref{Eq:bullet-hh-radius}. The cuts suppress the low-optical-depth tails, more in $\tau_8$ than in the contribution $\tau-\tau_8$ from $5<z<8$.
    The crosses are the best fits without ($+$) and with ($\times$) the conditions; the dashed lines mark the fixed-width tanh best fit.
}
\end{figure}

\begin{figure}[tbp]
    \centering
    \includegraphics[width=\columnwidth]{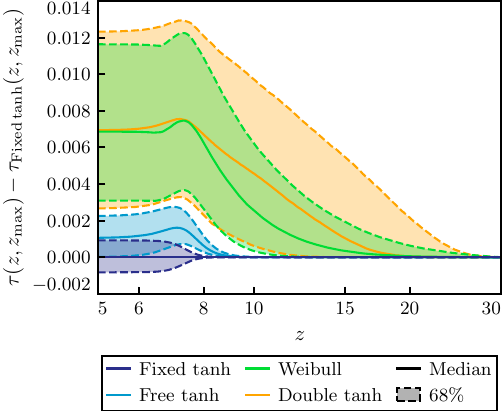}
    \caption{ \label{Fig:tau_history_models}
        Optical depth integrated between $z$ and $z_{\max}=30$, $\tau(z,z_{\max})$, in the four models constrained by CMB + $\xHI$ + kSZ, minus the posterior median of the fixed-width tanh at the same redshift. Solid lines are the posterior medians and the bands, with dashed edges, the $68\%$ intervals. Every history is complete below $z=5$, so the value at the left edge is the difference in total optical depth.
    }
\end{figure}

This is more easily seen in Fig.~\ref{Fig:cleansed_vs_raw_tau_tau_8}, where the physicality conditions suppress the low-optical-depth tails of the posteriors for $\tau$ and for $\tau_8$, which counts the electrons of hydrogen and singly ionized helium as $\tau$ does. 
Earlier analyses quantified ionization at high redshift with the contribution from $z>15$~\cite{Heinrich:2018btc,Millea:2018bko,Planck:2018vyg}. We instead use $\tau_8$ because it distinguishes models that allow a high-redshift tail of ionization from those that do not. Once constrained by the astrophysical data, the fixed- and free-width tanh models have $\tau_8\lesssim10^{-3}$, whereas the double tanh and modified-Weibull models retain $\tau_8\simeq0.006$--$0.008$ (Sec.~\ref{Sec:ExampleCases}, Fig.~\ref{Fig:tau_history_models}).
The mean and standard deviation move from $\tau=0.061\pm0.007$ to $0.063\pm0.006$ and from $\tau_8=0.011\pm0.009$ to $0.013\pm0.008$; the one-sided $95\%$ lower limit of $\tau_8$ moves from $-0.003$ to a more physical $0.000$, and the fraction of the posterior with $\tau_8<0$ from $10\%$ to $5\%$.
The one-sided $95\%$ upper limits are $\tau<0.074$ and $\tau_8<0.026$ ($0.073$ and $0.025$ without the physicality priors).
Recall that we allow this apparent unphysicality because physical models truncated to our PC basis do not necessarily remain within the physical bounds.
When we use the PC posteriors to constrain physical models, these priors are uninformative and no information is lost.
The best fit of the fixed-width tanh model to the same data has $\tau_8=0.0025$, $1.3\sigma$ below the mean of the posterior with the physicality priors.
For comparison with the earlier analyses, the contribution from $z>15$ is $\tau(15,z_{\max})=0.007\pm0.008$ with the physicality priors, with a one-sided $95\%$ upper limit of $0.021$.
The CMB alone thus leaves room for a high-redshift tail, when the reionization model itself permits it.

\subsection{Effect of varying $A_L$} \label{Sec:EffectOfLensingCalibration}

\begin{figure}[tbp]
\centering
\includegraphics[width=\columnwidth]{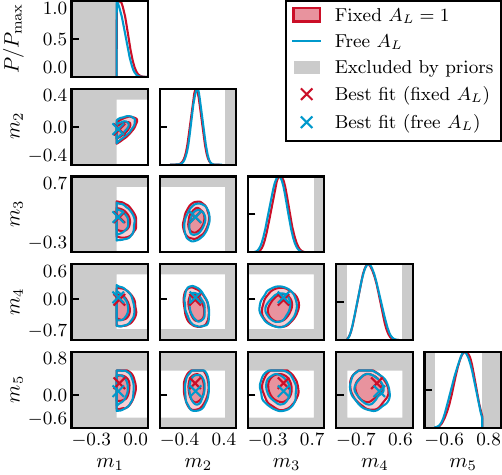}
\caption{ \label{Fig:Alens}
    Sensitivity of the marginalized PC-amplitude posteriors to $A_L$. The CMB-only results after the physicality cuts are compared for fixed $A_L=1$ and for $A_L$ varied within its sampling prior.
    Filled contours: fixed $A_L=1$; empty ones: free $A_L$. Contours enclose the $68\%$ and $95\%$ credible regions, the shaded region is excluded by the physicality priors, and the crosses are the best fits.
}
\end{figure}

The lensing smoothing of the acoustic peaks grows with $A_s$ and therefore, at fixed $A_s e^{-2\tau}$, with the optical depth.
The preference of the Planck data for excess smoothing~\cite{Calabrese:2008rt,Planck:2018vyg} can therefore affect the reionization constraints.
To quantify this effect, we run a set of CMB chains with exactly the same settings but with free $A_L$.
These chains also provide ionization history constraints that rely more exclusively on the low-$\ell$ $EE$ polarization and are less sensitive to changes in the $\Lambda$CDM cosmology.
With the physicality priors we find $A_L=1.064\pm0.038$, so that $A_L=1$ lies $1.7\sigma$ below the mean.
Freeing $A_L$ moves every $m_a$ by less than $0.26\sigma$ and changes their widths by at most $8\%$, as we can see in Fig.~\ref{Fig:Alens}.

\begin{figure}[tbp]
    \centering
    \includegraphics[width=\columnwidth]{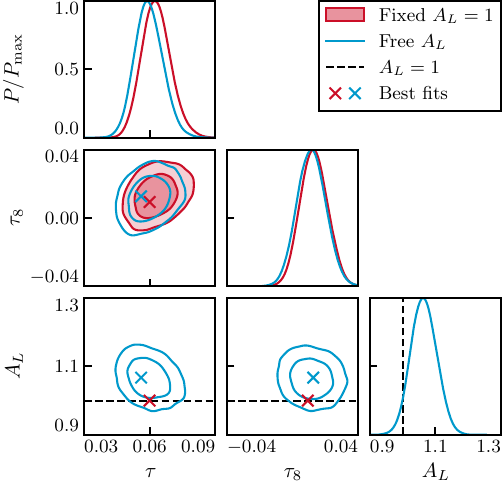}
    \caption{ \label{Fig:fix_vs_free_alens_tau_tau8}
        Effect of varying $A_L$ on the CMB-only constraints on $\tau$ and $\tau_8$. The fixed-$A_L=1$ and free-$A_L$ posteriors are shown after imposing the physicality conditions.
        The $A_L$ row shows the free-$A_L$ posterior while the dashed line marks $A_L=1$, where the fixed-$A_L$ best fit sits.
    }
\end{figure}

Together, these small shifts in the $m_a$ posteriors have a slightly larger effect on the optical depth.
We compare the corresponding constraints on $\tau$ and $\tau_8$ in Fig.~\ref{Fig:fix_vs_free_alens_tau_tau8}.
Freeing $A_L$ lowers $\tau$ from $0.063\pm0.006$ to $0.060\pm0.006$, about half a standard deviation, and $\tau_8$ from $0.013\pm0.008$ to $0.012\pm0.008$.
The means move by $0.0034$ and $0.0015$, so that a little less than half of the reduction in $\tau$ comes from $z>8$.
The lensing anomaly moves $\tau$ by half a standard deviation, which is relevant for the CMB--BAO tension.

\section{Principal-Component Normalizing-Flow Likelihood} \label{Sec:PrincipalComponentNormalizingFlowLikelihood}

The PC constraints that we obtained in Sec.~\ref{Sec:PrincipalComponentConstraints} can constrain any reionization history on the PC interval, provided that the posterior of the PC amplitudes $\boldsymbol{m}=\{m_1, \dots, m_5\}$ is available as a smooth function that is fast to evaluate.
Reference~\cite{Heinrich:2021ufa} obtained it from a KDE.
Here we instead use \texttt{Tensiometer}~\cite{Raveri:2021wfz,Raveri:2024dph} to build an NF model of this posterior.
An NF is a neural network that learns an invertible and differentiable map between a simple base distribution, Gaussian in this work, and a more complicated target distribution, here that of the PC posterior samples~\cite{Rezende:2015ocs,Papamakarios:2019fms}.
Once trained, the NF allows us both to sample efficiently from the posterior and to evaluate its log density rapidly.

The PC chains sample $\boldsymbol{m}$ together with the $\Lambda$CDM and nuisance parameters, with a prior that is uniform inside the sampling boxes of Table~\ref{Tab:pc-sampling-boxes} and zero outside.
The flow learns the marginal distribution of $\boldsymbol{m}$ and is therefore a fast approximation to the marginalized posterior $P(\boldsymbol{m}\mid\cmb)$, where $\cmb$ denotes the CMB data.

We train two five-dimensional flows for $\boldsymbol{m}$: one on the chains with fixed $A_L=1$ and one on the chains with free $A_L$, marginalized over $A_L$.
We do not impose the physicality conditions of Eqs.~(\ref{Eq:bullet-hh-individual}) and~(\ref{Eq:bullet-hh-radius}) during training, because the uncut posteriors are easier to model.
If needed, the physicality priors, which act as sharp cuts, can easily be added in post-processing or when sampling the NF posterior.
Since the PC posterior without physicality priors has a simple shape, we use Masked Autoregressive Flows (MAF)~\cite{Papamakarios:2017tec} with the default \texttt{Tensiometer} settings.
We build the released effective PC likelihood as a validation-weighted ensemble of three flows.

\begin{figure}[tbp]
    \centering
    \includegraphics[width=\columnwidth]{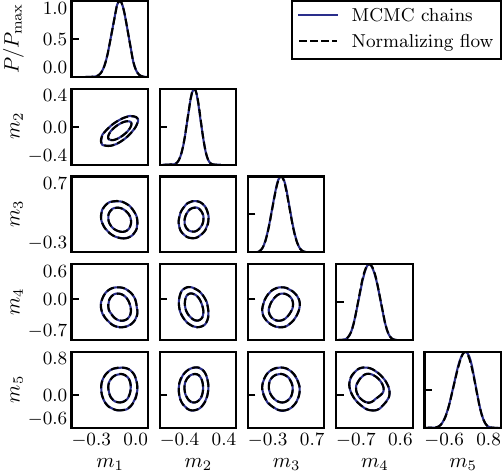}
    \caption{ \label{Fig:nf_mcmc}
        Validation of the normalizing-flow approximation for fixed $A_L=1$. Marginalized posteriors of the first five PC amplitudes obtained from the original CMB MCMC chains are compared with those reconstructed from the trained normalizing flow. Training is performed before physicality cuts.
    }
\end{figure}

In Fig.~\ref{Fig:nf_mcmc} we compare the marginalized PC-amplitude posteriors reconstructed from the NF with those measured directly in the CMB chains.
We show both before applying the physicality conditions, as in the training of the flow.
As we can clearly see, the flow reproduces the posteriors of the chains.

We can now use the effective likelihood to constrain any reionization model without running new CMB chains.
A reionization model with parameters $\boldsymbol{\theta}$ and prior $\pi(\boldsymbol{\theta})$ predicts a history $\xe(z;\boldsymbol{\theta})$, which Eq.~(\ref{Eq:bullet-project}) projects onto the amplitudes $\boldsymbol{m}(\boldsymbol{\theta})$.
The CMB posterior of the model then needs only the effective likelihood $\Leff$ given by the flow:
\begin{align}
    P(\boldsymbol{\theta}\mid\cmb)
    &\propto
    \pi(\boldsymbol{\theta})\,
    \Leff\big(\cmb\mid\boldsymbol{m}(\boldsymbol{\theta})\big)
    \nonumber\\
    &\propto
    \pi(\boldsymbol{\theta})\,
    P\big(\boldsymbol{m}(\boldsymbol{\theta})\mid\cmb\big),
    \label{Eq:bullet-model-posterior}
\end{align}
which we set to zero when $\boldsymbol{m}(\boldsymbol{\theta})$ falls outside the sampling boxes, where the flow was not trained.
The NF architecture is vectorized over samples, so the evaluation of $\Leff$ is orders of magnitude faster than that of the original CMB likelihood.
The flow can also be used with any sampler. We advise using the Nautilus sampler~\cite{Lange:2023ydq} as it allows the use of a vectorized likelihood, making it much faster than any other sampler in practice.
Any model of the reionization history on $5<z<30$ can now be tested against the full CMB data in under two CPU-minutes per model.
On one core of an Intel Xeon Gold 6248R, the CMB-only runs of the four models of Sec.~\ref{Sec:ExampleCases} take $41$--$71$ CPU-seconds each, from the start of the process to the posterior and the evidence with Nautilus, while the full CMB chain of the fixed-width tanh in Sec.~\ref{Sec:ProjectionToStandardTanh} took $380$ CPU-hours, more than $10^4$ times longer.

\section{Astrophysical Constraints on the Hydrogen Neutral Fraction} \label{Sec:DirectMeasurementsLikelihood}

The CMB constrains reionization through quantities integrated over redshift, and is naturally complemented by astrophysical observations that probe the neutral hydrogen content of the IGM directly at specific redshifts~\cite{Fan:2022fhc}.
Compilations of such measurements have recently been used, alone or together with the CMB, to constrain the reionization history~\cite{Elbers:2025xvk,Kageura:2026ryq,Lopez:2026zdm}.

The mean free path of ionizing photons~\cite{Zhu:2023ogg,Tohfa:2026crk} and the hydrogen photoionization rate~\cite{Davies:2023gin,Cain:2026tob} also constrain the end of reionization. We do not include them, because predicting them requires a model of the ionizing radiation field and of the intergalactic absorption, in addition to the mean neutral fraction. From the Ly$\alpha$ absorption stacked at the edges of the Ly$\beta$ dark gaps of Ref.~\cite{Zhu:2022rkx}, Ref.~\cite{Zhu:2024huz} infers a lower limit on the volume-weighted neutral fraction, calibrated on simulations, $\langle\xHI\rangle\geq0.061\pm0.039$ at $z=5.8$. This stack and the dark-pixel limits of Ref.~\cite{Davies:2025zbl} use overlapping quasar sightlines, and we keep only the dark-pixel limits in the catalog (App.~\ref{App:CatalogueSelection}).
Our catalog has several improvements over existing ones, described below: 
we use the posterior curve published by each source where there is one; we calibrate the bounds published at a confidence level; the catalog contains no duplicate measurements; we take into account the redshift distribution of each measurement.

\subsection{Astrophysical constraints}
We build a catalog of published astrophysical constraints on the hydrogen neutral fraction $\xHI(z)$ over $4.875\leq z\leq11$.
The catalog includes Ly$\alpha$ damping wings~\cite{Miralda-Escude:1997ham} in spectra of GRB afterglows~\cite{Totani:2005ng,Fausey:2024xwt}, quasars (quasi-stellar objects, QSOs)~\cite{Durovcikova:2024nzi,Greig:2021hpl}, and Lyman-break galaxies (LBGs)~\cite{Umeda:2025kwj}.
We also use Ly$\alpha$ LFs~\cite{2025ApJS..277...37U,2022ApJ...927...36W}, distributions of Ly$\alpha$ EWs~\cite{Whitler:2019nul,2022MNRAS.517.3263B,2025ApJS..278...33K,Mason:2019ixe}, Ly$\alpha$ visibility~\cite{Zhu:2026auu}, and dark pixels in quasar Lyman-series forests~\cite{Davies:2025zbl}.
We currently use 36 constraints from 13 papers: 16 detections, 16 upper limits, 3 lower limits and one $\Delta\chi^2$ curve (see Table~\ref{Tab:term_types} and Table~\ref{Tab:catalogue}).
Covariance matrices between different measurements, or within the same measurement, have not been published, and we therefore treat each constraint as independent.
Several published constraints, however, rely on the same galaxies or quasar spectra, and we keep one source per observable, so that each set of objects enters once; we list the sources that we leave out in App.~\ref{App:CatalogueSelection}.

\begin{table}[tbp]
\centering
\caption{\label{Tab:term_types}
    Forms of the 36 terms of the $x_{\rm HI}$ likelihood, with the equations of App.~\ref{App:LikelihoodTerms} that define them. The calibrated step is for a bound published at $95\%$ or higher and the boundary normal for a bound at $68\%$. Table~\ref{Tab:catalogue} gives the form of each term.
}
\begin{tabular*}{\columnwidth}{@{\extracolsep{\fill}}lccc@{}}
\toprule
Form & Terms & Refs. & Eq. \\
\midrule
Published posterior & 16 & \cite{Greig:2021hpl,Whitler:2019nul,2022MNRAS.517.3263B,2025ApJS..278...33K} & (\ref{Eq:posterior-term}) \\
 & & \cite{Umeda:2025kwj,Fausey:2024xwt,Mason:2019ixe} & \\
Skew normal & 6 & \cite{2025ApJS..277...37U,Durovcikova:2024nzi} & (\ref{Eq:skew-normal}) \\
Measured limit & 11 & \cite{Davies:2025zbl,Zhu:2026auu} & (\ref{Eq:measured-limit}) \\
Calibrated step & 1 & \cite{2025ApJS..277...37U} & (\ref{Eq:bound-calibration}) \\
Boundary normal & 1 & \cite{2022ApJ...927...36W} & (\ref{Eq:bound-68}) \\
Published $\Delta\chi^2$ curve & 1 & \cite{Totani:2005ng} & (\ref{Eq:delta-chi2-term}) \\
\bottomrule
\end{tabular*}
\end{table}

Where the source shows the posterior of $\xHI$ behind its constraint we use that curve as the likelihood term, and otherwise a term built from the published numbers, a skew normal for a detection (App.~\ref{App:LikelihoodTerms}).

Two of our choices are not standard: we read the 16 published posteriors from the figures of the sources, and for a bound published at a confidence level $c_i\geq95\%$ we place the step so that, for a flat prior on $0\leq\xHI\leq1$, a fraction $c_i$ of the probability lies inside it (App.~\ref{App:LikelihoodTerms}).
We test the skew normal on the ten detections that have both a published posterior and a central value with two errors (App.~\ref{App:PosteriorShape}).

Most constraints average over a range of redshifts: the galaxies of a bin, the quasars of a stack, the IGM in front of a GRB.
We apply the same window function to the model predictions when comparing them to the data, $t_i=\int w_i(z)\,\xHI(z)\,\mathrm{d}z$ with $\int w_i(z)\,\mathrm{d}z=1$ (App.~\ref{App:RedshiftWindows}).
In the figures we place each constraint at its quoted redshift, or at the mean of its window for the two GRBs.

There are common systematic shifts that apply to many individual data points, due to the use of simulations to interpret the raw observables in terms of $\xHI$ (App.~\ref{App:FaceValue}). While we take the quoted errors at face value, we correct for a systematic shift in the model predictions, which are mass weighted, when comparing them to the catalog values that report volume-weighted fractions, all but the two GRB measurements.
For the 34 volume-weighted constraints we convert the prediction with an analytic correction calibrated on the THESAN-1 simulation~\cite{Kannan:2021xoz}, applied at every redshift of the window before averaging (App.~\ref{App:MassVsVolume}).

\begin{figure}[tbp]
     \centering
     \includegraphics[width=\columnwidth]{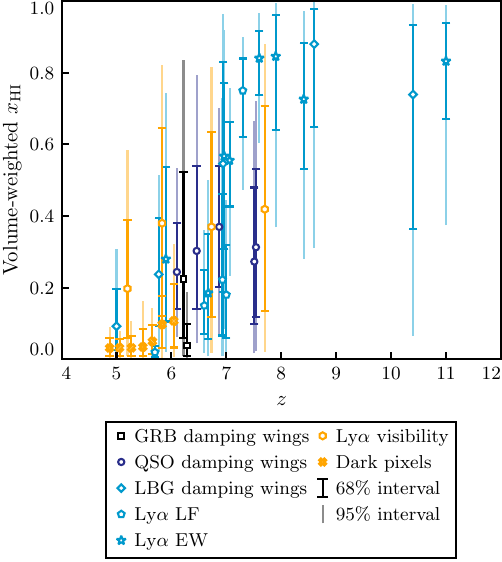}
     \caption{ \label{Fig:direct_datapoints}
         Compilation of astrophysical constraints on the volume-weighted hydrogen neutral fraction $\xHI(z)$. 
         The two GRB constraints, which are mass-weighted and enter the likelihood as such, are converted for display only (App.~\ref{App:MassVsVolume}). Every constraint, detection or limit, is shown through the median and the $68\%$ and $95\%$ intervals of its likelihood term, for a flat prior on $0\leq\xHI\leq1$.
     }
 \end{figure}

Figure~\ref{Fig:direct_datapoints} shows these constraints as volume-weighted neutral fractions. The two GRB measurements, which are mass weighted and enter the likelihood without correction, are mapped for display only with the correction of App.~\ref{App:MassVsVolume} at its nominal amplitude, $A_{\rm MV}=1$.

We take each published constraint at face value and we do not reanalyze the data behind it.
We implement the likelihood in the \texttt{AstroXHI} package as an external \texttt{Cobaya} component.
It can receive $\xHI(z)$ directly from a theory provider, or obtain it from the \texttt{CAMB} $\xe(z)$~\cite{Lewis:2026mif} through the hydrogen--helium conversion of App.~\ref{App:XeToXHI}.
The catalog pins $x_{\rm HI}$ at $5<z<8$ but leaves $z>8$ weakly constrained.

\subsection{Patchy kSZ amplitude} \label{Sec:kSZ}

As a second, independent astrophysical constraint we use the kSZ effect~\cite{Sunyaev:1980nv}, the temperature anisotropy generated by the scattering of CMB photons off free electrons with bulk velocities.
Its patchy component, sourced by the ionized regions that grow during reionization, increases with the duration of reionization and can therefore constrain it~\cite{Gruzinov:1998un,Knox:1998fp,Zahn:2011vp,Battaglia:2012im}. Once the end of reionization is fixed by the Ly$\alpha$ forest, the optical depth also constrains the duration of its main transition~(e.g.~\cite{Cain:2025usc}), and the cross-correlation of the kSZ with CMB lensing, which in the AMBER simulations is sensitive to both the duration and the midpoint, can constrain them with future data~\cite{MacCrann:2026iyx}. 
We add the SPT-3G total kSZ bandpower at $\ell=3000$, $D^{\rm kSZ}_{3000}=1.98\pm0.87\,\mu{\rm K}^2$~\cite{SPT-3G:2026mcr}.
SPT-3G fit their spectra with three foreground models, which we name as in Ref.~\cite{SPT-3G:2026mcr}: ``free CIB, $\ell^\alpha$ G15 SZ'', with a flexible cosmic infrared background (CIB) model and free tilts of the Sunyaev--Zel'dovich (SZ) templates, which gives the adopted amplitude; ``free CIB+SZ'', which also frees the shape of the SZ spectra; and ``Agora templates'', with fixed templates from the Agora simulations. 
We adopt the first because the Agora-templates fit describes the data poorly, with a probability to exceed of $0.6\%$ against $8.8\%$ for the adopted one, and because independent measurements of the thermal SZ (tSZ) power favor its SZ templates.
With the kSZ power of the free CIB+SZ and Agora-templates fits, $2.5\pm1.1$ and $3.96\pm0.82\,\mu{\rm K}^2$, our main conclusions do not change (App.~\ref{App:kSZForeground}).
Treating the foreground model as a discrete choice is our own decision. Its uncertainty could instead enter as a systematic error: on the model side, as an additional term with a prior on its amplitude, or on the data side, as in Ref.~\cite{Thornton:2026bwk}, which convolves the ACT DR6 kSZ posterior with the spread of the foreground models of that measurement; we test the latter in App.~\ref{App:kSZForeground}.
SPT-3G measure the temperature spectra more precisely than ACT DR6 near and above $\ell=3000$~\cite{SPT-3G:2026mcr}, and the adopted amplitude agrees with both ACT DR6 estimates: $1.42^{+0.69}_{-1.00}\,\mu{\rm K}^2$ from ACT alone~\cite{Beringue:2025bur}, which Ref.~\cite{Thornton:2026bwk} uses with its foreground systematic (statistical errors only; the nominal ACT fit of Ref.~\cite{AtacamaCosmologyTelescope:2025blo} gives $1.5^{+0.7}_{-1.1}\,\mu{\rm K}^2$), and $2.0\pm0.9\,\mu{\rm K}^2$ from the combination with Planck~\cite{AtacamaCosmologyTelescope:2025blo}. 
We use a single kSZ constraint because a joint analysis would need to account for correlated foreground-model uncertainties (see also Ref.~\cite{Tristram:2025you}) and marginalize over a common homogeneous kSZ contribution when inferring the patchy power.
The ACT kSZ estimate also shares multifrequency spectra with the foreground-marginalized ACT likelihood in Sec.~\ref{Sec:CMBDatasetsAndCosmologicalModel}~\cite{AtacamaCosmologyTelescope:2025blo}.
The SPT-3G kSZ and primary CMB analyses use temperature measurements from the same observations over some of the same angular scales.
We neglect the resulting covariance between the two in our combined likelihood.
We model the kSZ power as the sum of a homogeneous (post-reionization) term and a patchy term,
\begin{align}
    D_{3000}&=A_{\rm kSZ}\,D^{\rm homo}_{3000}+B_{\rm kSZ}\,D^{\rm patchy}_{3000},\\
    D^{\rm patchy}_{3000}&=\,2.05
    \left(\frac{z_{50}}{8}\right)^{1.4}
    \left(\frac{\Delta z_{\rm HPDR}}{4}\right)^{0.75}\mu{\rm K}^2,
    \label{Eq:bullet-ksz-scaling}
\end{align}
where $z_{50}$ is the redshift of $50\%$ mass-weighted ionization, $\Delta z_{\rm HPDR}$ is the duration of reionization, defined below, and $A_{\rm kSZ}$ and $B_{\rm kSZ}$ are calibration factors.
For the homogeneous term we follow Ref.~\cite{SPT-3G:2026mcr} and use its Eq.~\href{https://arxiv.org/html/2601.20551v2\#S8.E18}{18}, taken from Ref.~\cite{Calabrese:2014gwa}, $D^{\rm homo}_{3000}=1.65\,(\sigma_8/0.8)^{4.46}\,\mu{\rm K}^2$, computed at $\sigma_8=0.812$, where $\sigma_8$ is the amplitude of matter fluctuations: $D^{\rm homo}_{3000}=1.76\,\mu{\rm K}^2$.
For the patchy scaling we use Eq.~\href{https://arxiv.org/html/2601.20551v2\#S8.E20}{20} of Ref.~\cite{SPT-3G:2026mcr}, the fit of Ref.~\cite{Kramer:2025uwv} to the AMBER simulations~\cite{Trac:2021qbn}.
We raise its coefficient from $1.75$ to $2.05\,\mu{\rm K}^2$, which calibrates the relation to our definition of the duration, as explained below.

The factor $A_{\rm kSZ}$ rescales the homogeneous term and carries its two uncertainties, that of $\sigma_8$ and that of the gas physics, which we add in quadrature.
For the first, $A_{\rm kSZ}=(\sigma_8/0.812)^{4.46}$: the five-PC CMB chains of Sec.~\ref{Sec:PrincipalComponentConstraints} give $\sigma_8=0.818\pm0.006$, i.e.\ $A_{\rm kSZ}=1.03\pm0.035$.
For the second, Ref.~\cite{Thornton:2026bwk} takes the post-reionization kSZ power to lie between the linear Ostriker--Vishniac signal, $0.89\,\mu{\rm K}^2$, and $2.13\,\mu{\rm K}^2$, with a flat prior centered on the value of the Agora simulations extended to $z=5$, $1.51\,\mu{\rm K}^2$.
We take from that work only the fractional range, $\pm41\%$ about its center, which does not depend on the $\sigma_8$ that those amplitudes refer to, and we use its root mean square, $41\%/\sqrt{3}=24\%$.
The prior is then Gaussian, $A_{\rm kSZ}=1.03\pm0.25$, i.e.\ $A_{\rm kSZ}\,D^{\rm homo}_{3000}=1.82\pm0.44\,\mu{\rm K}^2$.
Since $A_{\rm kSZ}$ enters linearly, marginalizing over it adds this width in quadrature to the SPT-3G error, which becomes $0.97$ instead of $0.87\,\mu{\rm K}^2$.
When we use the flow trained on the free-$A_L$ chains, we take $\sigma_8$ from those chains instead: $\sigma_8=0.808\pm0.008$, which gives $A_{\rm kSZ}=0.98\pm0.24$, i.e.\ $A_{\rm kSZ}\,D^{\rm homo}_{3000}=1.73\pm0.42\,\mu{\rm K}^2$.
In App.~\ref{App:kSZForeground} we compare this Gaussian prior with the flat prior of Ref.~\cite{Thornton:2026bwk} itself, together with the systematic error for the foreground model.
The factor $B_{\rm kSZ}$ rescales the patchy prediction, to account for the uncertainty of the simulation-based fit. Its prior can be adapted to specific source models (App.~\ref{App:kSZPatchyCalibration}).
For our fiducial choice we take a log-normal prior, $\ln B_{\rm kSZ}\propto\text{Gaussian}\!\left(0,\sigma_B^2\right)$ with $\sigma_B=1/3$: its median is $B_{\rm kSZ}=1$, and $68\%$ ($95\%$) of it lies in $0.72<B_{\rm kSZ}<1.40$ ($0.52<B_{\rm kSZ}<1.92$). We motivate its form and width in App.~\ref{App:kSZPatchyCalibration}.

For every model we define the duration $\Delta z_{\rm HPDR}$ as the length of the $90\%$ highest-probability-density region (HPDR) of the ionization rate $-\mathrm{d}x_{\rm HII}/\mathrm{d}z$, where $x_{\rm HII}=1-\xHI$ is the mass-weighted ionized fraction.

We discretize the history in intervals of redshift of width $\delta z=0.1$ and sort them in order of decreasing positive ionization rate and select them in that order until their integrated contribution adds up to $90\%$ of the net increase in $x_{\rm HII}$, given by its final value minus its initial value.
The duration is the sum of the widths of the selected intervals, which can be disjoint.
For a history that starts neutral and ends fully ionized, the target remains $0.9$ even if recombination occurs between several episodes of ionization.
When the history is symmetric with respect to its midpoint, this gives exactly the same result as the length of the region between the $5\%$ and $95\%$ percentiles of ionization used by Ref.~\cite{Trac:2021qbn}.
Unlike that commonly used definition, which depends on where $\xe$ crosses two fixed thresholds, our duration is not stretched by low tails, where little ionization takes place and ionization patches are physically smaller and contribute less to $\ell =3000$.

The simulation of Ref.~\cite{Bansal:2026rwr} provides a demanding test of the threshold-based duration at high optical depth, where a flash of early ionization from supermassive Pop~III stars raises $\tau$ from $0.060$ to $0.096$, close to the value $\tau=0.091\pm0.011$ preferred by small-scale CMB, CMB lensing and BAO data~\cite{Jhaveri:2025neg}.
The residual ionization persists above $5\%$ until the main transition, so a duration defined by fixed thresholds can span the long interval between the two episodes. Radiative feedback on metal-free star formation in minihalos can give an extended phase of partial ionization~\cite{Ahn:2012sb}.
The Planck 2015 LFI polarization data allowed a self-regulated model with about $20\%$ of the volume ionized by $z\simeq20$~\cite{Miranda:2016trf}.
In the simulations of Ref.~\cite{Park:2013mv}, the small ionized regions around minihalos give a larger fractional enhancement of the patchy kSZ power at $\ell=10^4$ than at $\ell=3000$.
For self-regulated reionization with minihalo sources, the patchy kSZ power at $\ell=3000$ changes by only about $10\%$ while threshold-based durations more than double~\cite{Park:2013mv}.
In the transient flash of Ref.~\cite{Bansal:2026rwr}, the small ionized relics likewise produce a kSZ excess at high multipoles, peaking near $\ell=1.7\times10^4$.
After the flash the residual ionization stretches the $5\%$--$95\%$ duration of that history from $6.6$ to $21.6$, and the fit with its original duration and coefficient would go from $2.3$ to $5.6\,\mu{\rm K}^2$, a factor of $2.6$ above the simulation.
Our duration instead goes from $5.4$ to $5.6$, and Eq.~(\ref{Eq:bullet-ksz-scaling}) from $2.28$ to $2.38\,\mu{\rm K}^2$, $12\%$ above the simulation with the flash.

\begin{figure}[tbp]
    \centering
    \includegraphics[width=\columnwidth]{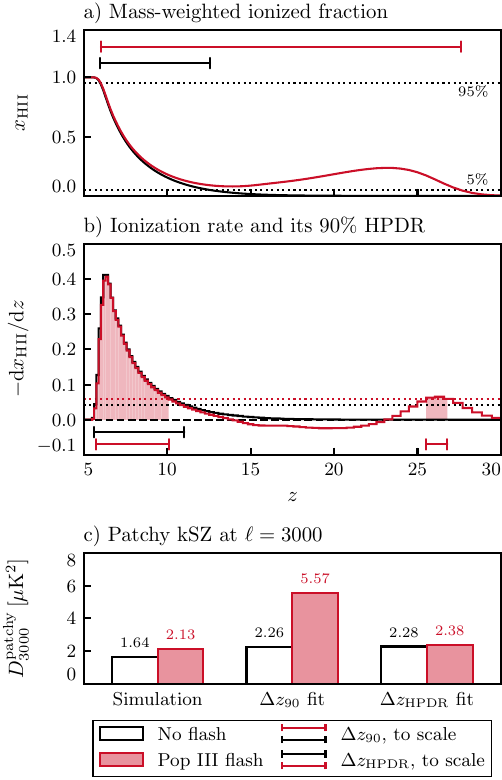}
    \caption{\label{Fig:hpdr_flash}
        Reionization in the simulations of Ref.~\cite{Bansal:2026rwr} with a supermassive Pop~III flash (red, $\tau=0.096$) and without it (black, $\tau=0.060$).
        \textit{a)}~Mass-weighted ionized fraction. The dotted lines mark the $5\%$ and $95\%$ levels, and the bars above the curves show the corresponding redshift intervals. With the flash, $x_{\rm HII}$ stays above $5\%$ from $z\simeq27.6$ onward, increasing the $5\%$--$95\%$ duration from $6.6$ to $21.6$.
        \textit{b)}~Ionization rate $-\mathrm{d}x_{\rm HII}/\mathrm{d}z$. The dotted lines give the positive rate thresholds for the $90\%$ HPDR, and the bars below the curves mark the selected intervals, which supply $90\%$ of the net ionization. Pink shading highlights the selected bins for the flash. Recombination appears as an unshaded negative rate. The HPDR duration grows from $5.4$ to $5.6$, with $4.3$ from the main transition and $1.3$ from the rise of the flash.
        \textit{c)}~Patchy kSZ power at $\ell=3000$ from the simulations and from the fits with each duration at $B_{\rm kSZ}=1$. Both fits exceed the no-flash simulation by about $40\%$, an offset covered by the prior on $B_{\rm kSZ}$ ($B_{\rm kSZ}\simeq0.7$, App.~\ref{App:kSZPatchyCalibration}). The flash raises the simulated power by a factor of $1.30$, compared with $2.5$ for the $5\%$--$95\%$ fit and $1.04$ for the HPDR fit.
    }
\end{figure}

Figure~\ref{Fig:hpdr_flash} illustrates the two definitions on this history.
For an asymmetric history the HPDR is instead shorter than the $5\%$--$95\%$ interval, and we calibrate the coefficient of Eq.~(\ref{Eq:bullet-ksz-scaling}) accordingly, on the modified-Weibull histories of AMBER (Sec.~\ref{Sec:WeibullHistory}) at their fiducial asymmetry, $A_z=3$, where $A_z$ is the ratio of the redshift interval between $5\%$ and $50\%$ ionization to that between $50\%$ and $95\%$.
We show the effect of this calibration in App.~\ref{App:kSZPatchyCalibration}.  More generally, given any simulation-based model for patchy reionization, one can calibrate a rescaled distribution for $B_{\rm kSZ}$ whose median need not be $B_{\rm kSZ}=1$.

For example, the fiducial Pop~III flash of Ref.~\cite{Aggarwal:2026ogm} adds more patchy kSZ power at $\ell=3000$ per unit added optical depth than the flash of Ref.~\cite{Bansal:2026rwr}, whose ionized relics are weakly clustered by the flash peak.
This sensitivity to the clustering of the ionized regions motivates calibrating the prior on $B_{\rm kSZ}$ for specific source models.

The kSZ amplitude penalizes long-duration histories with substantial partial ionization, but allows small amounts of early ionization at small scales.

\section{Example Cases} \label{Sec:ExampleCases}

We now apply our likelihoods to specific reionization models.
Once the astrophysical data fix the main transition, the models differ mainly in how much optical depth they collect at $z>8$.
Each example follows the same workflow.
The model parameters define a reionization history $\xe(z)$, which Eq.~(\ref{Eq:bullet-project}) then projects onto the PC basis, giving the amplitudes $\boldsymbol{m}$.
We then evaluate the effective likelihood at these amplitudes and sample the posterior with Nautilus~\cite{Lange:2023ydq}:
\begin{align}
    \text{model parameters}
    &\rightarrow\xe(z)\rightarrow \boldsymbol{m}
    \nonumber\\
    &\rightarrow
    \pi_{\rm sup}\,\Leff({\boldsymbol{m}})\,\mathcal{L}_{\xHI}\,\mathcal{L}_{\rm kSZ}
    \nonumber\\
    &\rightarrow\text{Constraints (Nautilus)},
\end{align}
where $\mathcal{L}_{\xHI}$ and $\mathcal{L}_{\rm kSZ}$ depend directly on the model parameters, not on the PCs.

Here the support prior $\pi_{\rm sup}$ restricts the model to the redshift range in which the effective likelihood is valid.
The effective likelihood describes the history on $5<z<30$ only. At lower redshift the fiducial history of the PC basis is fully ionized, and at higher redshift it is neutral.
A model can depart from this, for example when its transition is so wide that reionization is not complete at $z=5$; the CMB spectra of its PC projection are then not those of the model, and the effective likelihood does not apply.
We therefore exclude the parameter values for which $\xe$ differs from the fiducial history by more than $5\%$ of $\xe^{\max}$ at $z\leq5$ or $z\geq30$.  
For $z\leq 5$, these parameters are already excluded by astrophysical data, and for $z\geq 30$ by astrophysical modeling of reionization.
The prior $\pi_{\rm sup}$ is uniform on the remaining region and zero outside, and we apply it to every data combination.
We do not apply the physicality conditions of Eqs.~(\ref{Eq:bullet-hh-individual}) and~(\ref{Eq:bullet-hh-radius}) to a model: they are necessary conditions for $0\leq\xe\leq\xe^{\max}$, which a model satisfies by construction.
The effective likelihood $\Leff$ is the five-PC flow trained on the fixed-$A_L=1$ chains (Sec.~\ref{Sec:PrincipalComponentNormalizingFlowLikelihood}), with the exception of the free-$A_L$ runs of Secs.~\ref{Sec:DoubleTanh} and~\ref{Sec:ModelComparison}, which use the flow trained on the free-$A_L$ chains and the corresponding $\sigma_8$ prior in the kSZ term (Sec.~\ref{Sec:kSZ}).

\begin{figure}[tbp]
    \centering

    \subfloat[Fixed-width tanh model: posterior constraints.
        \label{Fig:standard_tanh_triangular}]{%
        \includegraphics[width=\columnwidth]{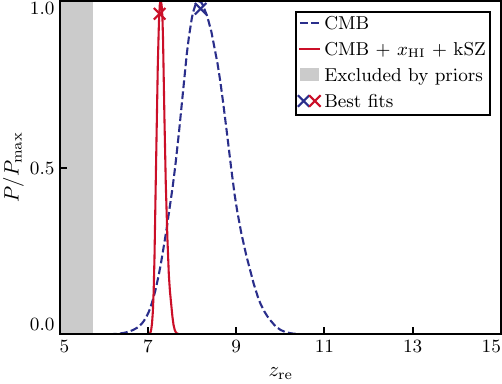}%
    }

    \vspace{0.5em}

    \subfloat[Fixed-width tanh model: best-fit reionization history.
        \label{Fig:standard_tanh_best_fit}]{%
        \includegraphics[width=\columnwidth]{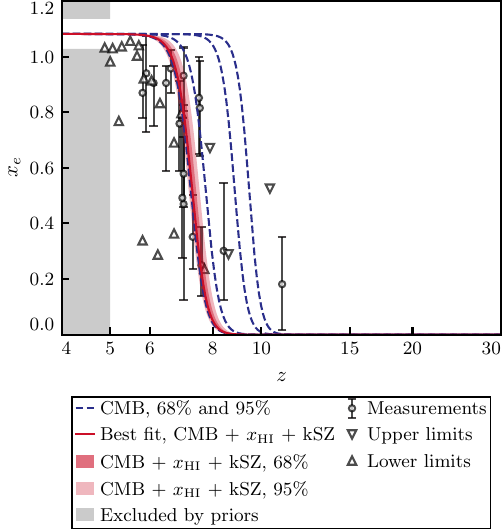}%
    }
    \caption{ \label{Fig:standard_tanh_comparison}
        Fixed-width tanh model. \textit{Upper panel:} Posterior of the reionization redshift $z_{\rm re}$ from the CMB alone and from CMB + $\xHI$ + kSZ; the shaded region is excluded by the priors (Sec.~\ref{Sec:ExampleCases}), and the crosses are the best fits. \textit{Lower panel:} Reionization history for the same two cases, with the CMB + $\xHI$ + kSZ best fit, compared with the astrophysical constraints, converted to $\xe$. 
        Here and in Figs.~\ref{Fig:spread_tanh_comparison}--\ref{Fig:weibull}, circles show the published central values and $68\%$ intervals, while triangles indicate one-sided limits.
        We convert the published $\xHI$ values to mass-weighted $\xe$ for display only.
    }
\end{figure}

We sample every model against three target dataset combinations: CMB only; CMB + $\xHI$; CMB + $\xHI$ + kSZ.
We evaluate the astrophysical part on the model's original $\xe(z)$, which is exact and mass weighted, not on its PC projection, with the default likelihood choices of Sec.~\ref{Sec:DirectMeasurementsLikelihood}.
In the figures of the model parameters, the gray regions labeled ``Excluded by priors'' are of two kinds: the values outside the uniform priors of the model, and those excluded by $\pi_{\rm sup}$.
This prior removes $6.6\%$ of the prior volume of the fixed-width tanh, $42.5\%$ of that of the free-width tanh, $10.3\%$ of that of the Weibull history and $47.4\%$ of that of the double tanh, and we compute the Bayesian evidence of each model with its prior normalized on the allowed region.
This normalization alone changes the evidence ratio of two models by the difference of their $-\ln(1-f_{\rm sup})$, where $f_{\rm sup}$ is the removed fraction: against the free-width tanh, by $-0.49$ for the fixed-width tanh, $-0.44$ for the Weibull history and $+0.09$ for the double tanh.

The posteriors that include the $\xHI$ constraints have no mass in the excluded regions, which the astrophysical data exclude on their own.

For each model we also quote the derived optical depth $\tau$ and its part from $z>8$, $\tau_8$ (Sec.~\ref{Sec:EffectOfPhysicalityPriors}), computed from the model's $\xe(z)$ up to $z_{\max}$ at the fiducial cosmology of the PC basis. For both we give the posterior median and the $68\%$ interval.
Figure~\ref{Fig:tau_history_models} compares the four models that we consider, the fixed-width tanh, the free-width tanh, the double tanh and the modified-Weibull history, through the optical depth accumulated between $z$ and $z_{\max}$, $\tau(z,z_{\max})$, with CMB + $\xHI$ + kSZ.
It shows where along the history each model collects more optical depth than the fixed-width tanh: the median of the free-width tanh ends about $0.001$ higher, collected at $6<z<10$, and those of the Weibull history and of the double tanh about $0.007$ higher, most of it collected at $z>8$.
Table~\ref{Tab:tau_tau8} shows $\tau$ and $\tau_8$ for every model and data combination. With the $\xHI$ constraints the total optical depths of the four models differ by less than $0.01$, while $\tau_8$ separates them: it is below $10^{-3}$ for both tanh models, which ionize mostly at $z<8$, and $\simeq0.006$--$0.008$ for the double tanh and the Weibull history, which allow ionization at higher redshift.

\begin{table}[tbp]
\caption{\label{Tab:tau_tau8}
  Total optical depth $\tau$ and its part from $z>8$, $\tau_8$, in percent, for each model and data combination: posterior median and $68\%$ interval (Sec.~\ref{Sec:ExampleCases}). For comparison, the model-independent PC constraints from the CMB alone are $10^2\tau=6.3\pm0.6$ and $10^2\tau_8=1.3\pm0.8$ (mean and standard deviation with the physicality priors, Sec.~\ref{Sec:EffectOfPhysicalityPriors}), and $6.0\pm0.6$ and $1.2\pm0.8$ with free $A_L$ (Sec.~\ref{Sec:EffectOfLensingCalibration}).
}
\begin{tabular*}{\columnwidth}{@{\extracolsep{\fill}}llcc@{}}
\toprule
Model & Data & $10^2\,\tau$ & $10^2\,\tau_8$ \\
\midrule
Fixed tanh & CMB & $6.00^{+0.60}_{-0.52}$ & $0.33^{+0.53}_{-0.26}$ \\
 & + $\xHI$ & $5.06^{+0.09}_{-0.08}$ & $0.013^{+0.006}_{-0.004}$ \\
 & + $\xHI$ + kSZ & $5.06^{+0.09}_{-0.08}$ & $0.013^{+0.006}_{-0.004}$ \\
\midrule
Free tanh & CMB & $6.09^{+0.62}_{-0.54}$ & $0.61^{+0.55}_{-0.40}$ \\
 & + $\xHI$ & $5.18^{+0.12}_{-0.11}$ & $0.08^{+0.06}_{-0.04}$ \\
 & + $\xHI$ + kSZ & $5.16^{+0.12}_{-0.10}$ & $0.08^{+0.05}_{-0.03}$ \\
\midrule
Double tanh & CMB & $6.18^{+0.60}_{-0.55}$ & $0.99^{+0.56}_{-0.47}$ \\
 & + $\xHI$ & $5.89^{+0.55}_{-0.48}$ & $0.81^{+0.54}_{-0.49}$ \\
 & + $\xHI$ + kSZ & $5.75^{+0.54}_{-0.43}$ & $0.68^{+0.54}_{-0.44}$ \\
\midrule
Double tanh, & CMB & $5.91^{+0.64}_{-0.56}$ & $0.80^{+0.57}_{-0.44}$ \\
\quad free $A_L$ & + $\xHI$ & $5.64^{+0.52}_{-0.37}$ & $0.57^{+0.53}_{-0.36}$ \\
 & + $\xHI$ + kSZ & $5.54^{+0.48}_{-0.32}$ & $0.48^{+0.48}_{-0.32}$ \\
\midrule
Weibull & CMB & $6.08^{+0.61}_{-0.55}$ & $0.92^{+0.61}_{-0.54}$ \\
 & + $\xHI$ & $5.96^{+0.52}_{-0.46}$ & $0.85^{+0.51}_{-0.44}$ \\
 & + $\xHI$ + kSZ & $5.74^{+0.48}_{-0.38}$ & $0.64^{+0.46}_{-0.36}$ \\
\bottomrule
\end{tabular*}
\end{table}

\subsection{Fixed-width tanh} \label{Sec:ProjectionToStandardTanh}

As a first example, and as a validation of the effective likelihood of Sec.~\ref{Sec:PrincipalComponentNormalizingFlowLikelihood}, we consider the fiducial fixed-width tanh model, the default reionization history of \texttt{CAMB} that is adopted in most CMB analyses~\cite{Lewis:2008wr,Planck:2018vyg}.
In this model hydrogen reionization and the first reionization of helium follow
\begin{align} \label{Eq:standard-tanh}
    \xe(z) &= \frac{1+\fHe}{2}\left[1+\tanh\!\left(\frac{y(z_{\rm re})-y(z)}{\Delta y}\right)\right],
\end{align}
where $y(z)=(1+z)^{3/2}$ and $\Delta y=\frac{3}{2}(1+z_{\rm re})^{1/2}\Delta z$, with the width fixed to $\Delta z=0.5$.
We vary only the reionization redshift $z_{\rm re}$.
Table~\ref{Tab:fixed_tanh_params} compares the CMB constraint from the PC effective likelihood with that from a full CMB chain.
The effective likelihood reproduces both the midpoint and the uncertainty from the full chain.
It also reproduces the full posterior results, in the range where it is valid.
The $\xHI$ measurements favor a later transition and narrow the allowed range of $z_{\rm re}$.
Adding kSZ leaves this constraint unchanged.
We show these results in Fig.~\ref{Fig:standard_tanh_comparison}: Fig.~\ref{Fig:standard_tanh_triangular} shows the posterior of $z_{\rm re}$ from the CMB alone and from CMB + $\xHI$ + kSZ, while Fig.~\ref{Fig:standard_tanh_best_fit} shows the corresponding reionization histories alongside the astrophysical constraints.
\begin{table}[!htbp]
\caption{\label{Tab:fixed_tanh_params}Fixed-width tanh ($\Delta z=0.5$): prior and posteriors of $z_{\rm re}$, median and $68\%$ interval.}
\setlength{\tabcolsep}{2pt}
\begin{tabular*}{\columnwidth}{@{\extracolsep{\fill}}lc@{}}
\toprule
Prior or data & $z_{\rm re}$ \\
\midrule
Uniform prior & $[5.1,15]$ \\
CMB (full chain) & $8.23^{+0.59}_{-0.57}$ \\
CMB (PC likelihood) & $8.25^{+0.58}_{-0.52}$ \\
CMB + $\xHI$ & $7.30^{+0.10}_{-0.08}$\\
CMB + $\xHI$ + kSZ & $7.30^{+0.10}_{-0.08}$ \\
\bottomrule
\end{tabular*}
\end{table}

Adding the $\xHI$ constraints lowers $\tau$ (Table~\ref{Tab:tau_tau8}) because the form of the fixed-width tanh is very restrictive. 
To match the partial ionization at $z\simeq6$--$7$, the model must have negligible ionization at $z\gtrsim8$, so that $\tau_8$ falls to about $10^{-4}$. The data themselves do not require it, as we will discuss in Secs.~\ref{Sec:DoubleTanh} and~\ref{Sec:WeibullHistory}.

\subsection{Free-width tanh} \label{Sec:SpreadTanh}

\begin{figure}[tbp]
    \centering

    \subfloat[Free-width tanh model: posterior constraints.
        \label{Fig:spread_tanh_triangular}]{%
        \includegraphics[width=\columnwidth]{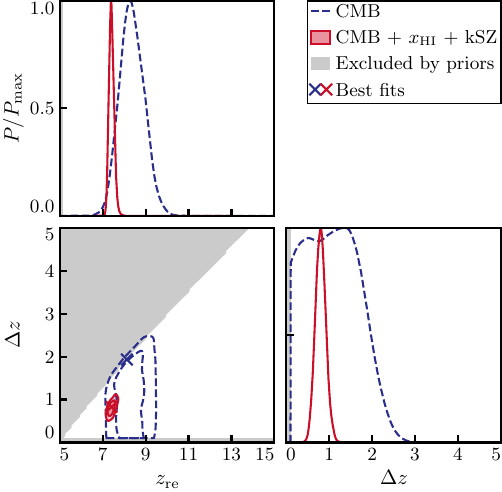}%
    }

    \vspace{0.5em}

    \subfloat[Free-width tanh model: best-fit reionization history.
        \label{Fig:spread_tanh_best_fit}]{%
        \includegraphics[width=\columnwidth]{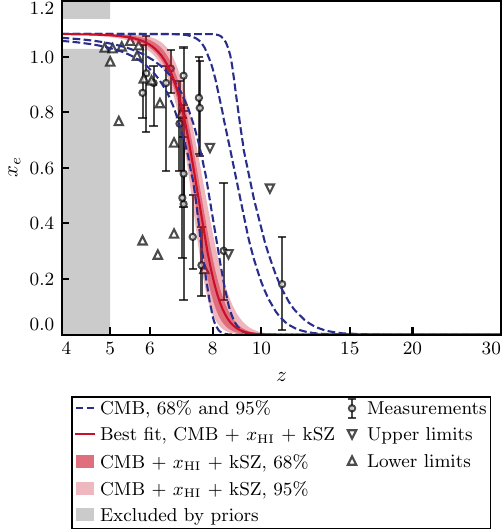}%
    }

    \caption{ \label{Fig:spread_tanh_comparison}
        Free-width tanh reconstruction. \textit{Upper panel:} Joint constraints on the midpoint $z_{\rm re}$ and transition width $\Delta z$ from the CMB alone and from CMB + $\xHI$ + kSZ; the shaded region is excluded by the priors (Sec.~\ref{Sec:ExampleCases}), and the crosses are the best fits. \textit{Lower panel:} Reionization history for the same two cases, with the CMB + $\xHI$ + kSZ best fit, compared with the astrophysical constraints, converted to $\xe$.
    }
\end{figure}

Freeing the width of the tanh model tests whether a slower single transition can reconcile the CMB and $x_{\rm HI}$ data.
Here we sample the width parameter $\Delta z$ of Eq.~(\ref{Eq:standard-tanh}) together with $z_{\rm re}$.
Table~\ref{Tab:free_tanh_params} gives the priors and posterior constraints on both parameters.
The CMB alone constrains the midpoint, while the width is limited by $\pi_{\rm sup}$ rather than by the CMB: at $z_{\rm re}\simeq8.3$, a transition wider than $\Delta z\simeq2$ would not complete reionization by $z=5$.
The $\xHI$ measurements favor a later midpoint and a broader transition than we assumed in the fixed-width model.
Adding kSZ changes neither constraint appreciably.
\begin{table}[!htbp]
\caption{\label{Tab:free_tanh_params} Free-width tanh: priors and posteriors of the parameters, median and $68\%$ interval. With the CMB alone, $\Delta z<2.1$ at $95\%$, a limit set by $\pi_{\rm sup}$ (see text).}
\setlength{\tabcolsep}{2pt}
\begin{tabular*}{\columnwidth}{@{\extracolsep{\fill}}lcc@{}}
\toprule
Prior or data & $z_{\rm re}$ & $\Delta z$ \\
\midrule
Uniform prior & $[5.1,15]$ & $[0.1,5]$ \\
CMB & $8.34^{+0.60}_{-0.54}$ & $\pi_{\rm sup}$ limited \\
CMB + $\xHI$ & $7.42^{+0.13}_{-0.11}$ & $0.82\pm0.12$ \\
CMB + $\xHI$ + kSZ & $7.41^{+0.12}_{-0.11}$ & $0.80\pm0.12$ \\
\bottomrule
\end{tabular*}
\end{table}

Figure~\ref{Fig:spread_tanh_comparison} summarizes the free-width tanh results.
We show the joint posterior in $z_{\rm re}$ and $\Delta z$ in Fig.~\ref{Fig:spread_tanh_triangular} and the associated best-fit reionization history in Fig.~\ref{Fig:spread_tanh_best_fit}.
While not as restricted as the fixed-width case, the free-width tanh must still compromise between the CMB and $\xHI$ preferences since there is again little freedom in changing the ionization at $z\gtrsim 8$ due to its functional form.  Next we turn to cases where the high- and low-redshift ends of reionization can vary more freely.

\subsection{Double tanh} \label{Sec:DoubleTanh}

\begin{figure}[tbp]
    \centering

    \subfloat[Double-tanh model: reionization history.
        \label{Fig:double_tanh_best_fit}]{%
        \includegraphics[width=\columnwidth]{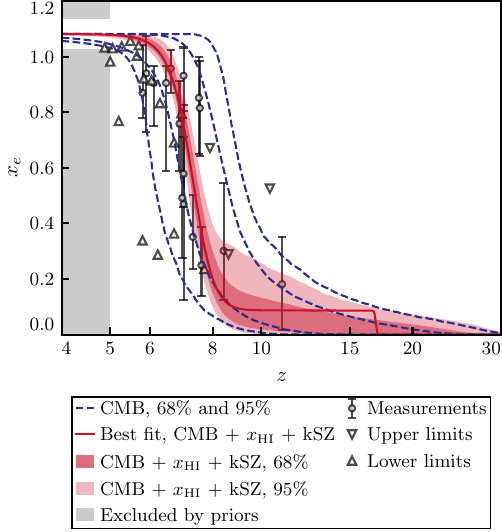}%
    }

    \vspace{0.5em}

    \subfloat[Double-tanh model: posterior constraints.
        \label{Fig:double_tanh_triangular}]{%
        \includegraphics[width=\columnwidth]{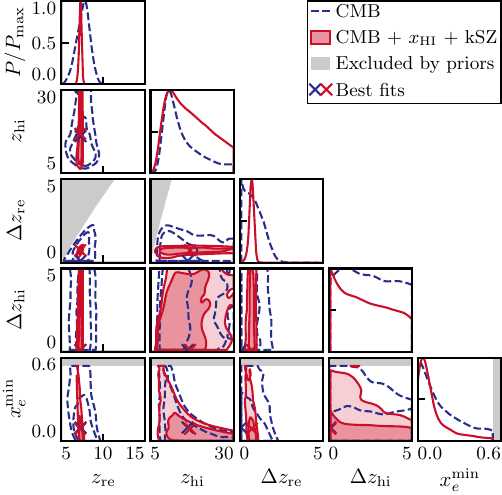}%
    }

    \caption{ \label{Fig:double_tanh_comparison}
        Double-tanh reconstruction. \textit{Upper panel:} Reionization history from the CMB alone and from CMB + $\xHI$ + kSZ, with the CMB + $\xHI$ + kSZ best fit, compared with the astrophysical constraints, converted to $\xe$. \textit{Lower panel:} Posterior constraints on the parameters of the double-tanh model for the same two cases; the shaded region is excluded by the priors (Sec.~\ref{Sec:ExampleCases}), and the crosses are the best fits.
    }
\end{figure}

A partially ionized plateau before the main transition lets the CMB keep its higher $\tau$ while the transition at $z\simeq7.3$ satisfies the $x_{\rm HI}$ data.
We then consider a simple model with two steps, the double tanh, with five shape parameters:
\begin{align}
    &\{z_{\rm re},z_{\rm hi},\Delta z_{\rm re},
    \Delta z_{\rm hi},\xe^{\min}\}.
\end{align}
This is the two-step history of Ref.~\cite{Heinrich:2021ufa}, with a partially ionized plateau $\xe^{\min}$ before the main transition:
\begin{align}
    \xe(z)&=\left(\xe^{\max}-\xe^{\min}\right)T_{\rm lo}(z)+\xe^{\min}\,T_{\rm hi}(z),
\end{align}
where $T_{\rm lo}$ and $T_{\rm hi}$ are tanh steps centered at $z_{\rm re}$ and $z_{\rm hi}$ with widths $\Delta z_{\rm re}$ and $\Delta z_{\rm hi}$.
Table~\ref{Tab:double_tanh_params} gives the priors and posterior constraints for the two steps.
The $\xHI$ measurements pin down the midpoint and width of the main transition but leave a broad range of early histories.
Adding kSZ shifts the posterior toward a lower plateau and an earlier first step.
Both shifts are small compared with the uncertainties, and the width of the early step remains prior limited.
 With the $\xHI$ constraints the double tanh keeps $10^2\tau_8=0.81^{+0.54}_{-0.49}$, and $0.68^{+0.54}_{-0.44}$ with the kSZ amplitude, against $0.08$ for the free-width tanh (Table~\ref{Tab:tau_tau8}): the data mildly favor an early partial ionization, with a posterior probability, within this model and its priors, of only $1.7\%$ ($2.5\%$ with the kSZ amplitude) that $\tau_8$ lies below the free-width-tanh value.
\begin{table}[!htbp]
\caption{\label{Tab:double_tanh_params} Double tanh: priors and posteriors of the parameters, median and $68\%$ interval. ``$\pi_{\rm sup}$ limited'' and ``Prior limited'' mark posteriors set by $\pi_{\rm sup}$ (Sec.~\ref{Sec:ExampleCases}) and by the uniform prior, respectively.}
\setlength{\tabcolsep}{2pt}
\begin{tabular*}{\columnwidth}{@{\extracolsep{\fill}}lcccc@{}}
\toprule
Parameter & Prior & CMB & $+\xHI$ & $+$ kSZ \\
\midrule
$z_{\rm re}$ & $[5.1,15]$ & $7.7^{+0.7}_{-0.9}$ & $7.27^{+0.15}_{-0.17}$ & $7.28^{+0.14}_{-0.16}$ \\
$\Delta z_{\rm re}$ & $[0.1,5]$ & $\pi_{\rm sup}$ limited & $0.73^{+0.14}_{-0.16}$ & $0.72\pm0.14$ \\
$\xe^{\min}$ & $[0,\xe^{\max}/2]$ & $0.13^{+0.21}_{-0.10}$ & $0.11^{+0.16}_{-0.07}$ & $0.07^{+0.14}_{-0.05}$ \\
$z_{\rm hi}$ & $[z_{\rm re},30]$ & $12.5^{+7.6}_{-3.1}$ & $14.3^{+7.8}_{-4.1}$ & $15.7^{+8.1}_{-5.8}$ \\
$\Delta z_{\rm hi}$ & $[0.1,5]$ & \multicolumn{3}{c}{Prior limited} \\
\bottomrule
\end{tabular*}
\end{table}

We illustrate the double-tanh reconstruction in Fig.~\ref{Fig:double_tanh_comparison}.
Figure~\ref{Fig:double_tanh_best_fit} presents the reionization history for CMB + $\xHI$ + kSZ and the astrophysical data, while Fig.~\ref{Fig:double_tanh_triangular} shows the posterior constraints on the model parameters.
Notice that the shifts between the datasets are much smaller than in the single-tanh cases, due largely to the double-tanh form allowing optical depth contributions at $z \gtrsim 8$.

\begin{figure}[tbp]
    \centering

    \subfloat[Double-tanh model: reionization for fixed and free $A_L$.
        \label{Fig:double_tanh_free_alens_history}]{%
        \includegraphics[width=\columnwidth]{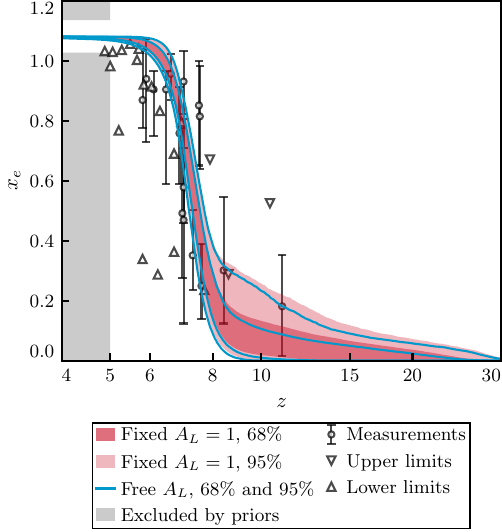}%
    }

    \vspace{0.5em}

    \subfloat[Double-tanh model: posterior constraints for fixed and free $A_L$.
        \label{Fig:double_tanh_free_alens_triangular}]{%
        \includegraphics[width=\columnwidth]{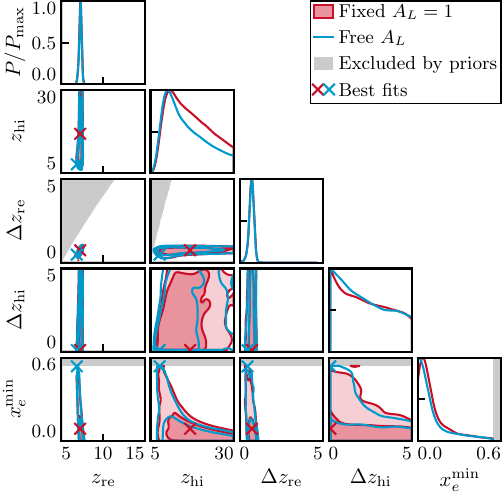}%
    }

    \caption{ \label{Fig:double_tanh_free_alens}
        Effect of $A_L$ on the double-tanh model constrained by CMB + $\xHI$ + kSZ. Filled: fixed $A_L=1$; lines: free $A_L$, marginalized, with $\sigma_8$ in the kSZ term taken from the free-$A_L$ chains. \textit{Upper panel:} $68\%$ and $95\%$ bands of the reionization history, compared with the astrophysical constraints, converted to $\xe$. \textit{Lower panel:} Posterior constraints on the parameters of the double-tanh model; contours enclose the $68\%$ and $95\%$ credible regions, the shaded region is excluded by the priors (Sec.~\ref{Sec:ExampleCases}), and the crosses are the best fits.
    }
\end{figure}

We also test the effect of freeing $A_L$.
We repeat the three runs with $\Leff$ replaced by the five-PC flow trained on the free-$A_L$ chains, which is marginalized over $A_L$ (Sec.~\ref{Sec:PrincipalComponentNormalizingFlowLikelihood}).
With the CMB alone, freeing $A_L$ moves the main transition to lower redshift by about $0.3\sigma$ (from $z_{\rm re}=7.7^{+0.7}_{-0.9}$ to $7.5\pm0.8$), in line with the lower $\tau$ of Sec.~\ref{Sec:EffectOfLensingCalibration}.

Once the $\xHI$ data are included, freeing $A_L$ moves every parameter by $0.3\sigma$ or less.
 Freeing $A_L$ lowers $10^2\tau_8$ to $0.57^{+0.53}_{-0.36}$, and to $0.48^{+0.48}_{-0.32}$ with the kSZ amplitude, so that the preference for early ionization weakens: the posterior probability of $\tau_8$ below the value of the free-width tanh with free $A_L$, $10^2\tau_8=0.08$ ($0.07$ with the kSZ amplitude), rises to $3.2\%$ ($3.9\%$ with the kSZ amplitude; Table~\ref{Tab:tau_tau8}).
We discuss its effect on the comparison with the other models in Sec.~\ref{Sec:ModelComparison}.
Figure~\ref{Fig:double_tanh_free_alens} compares the CMB + $\xHI$ + kSZ constraints for fixed and free $A_L$.
As we can see, the two posteriors are almost indistinguishable.

\subsection{Weibull history} \label{Sec:WeibullHistory}

\begin{figure}[tbp]
    \centering

    \subfloat[Modified-Weibull model: posterior constraints.
        \label{Fig:weibull_triangular}]{%
        \includegraphics[width=\columnwidth]{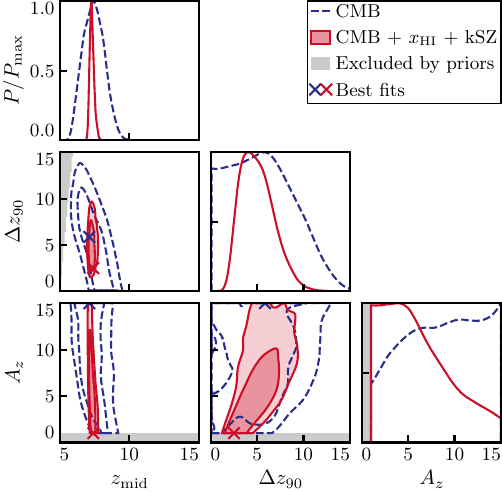}%
    }

    \vspace{0.5em}

    \subfloat[Modified-Weibull model: reionization history contours.
        \label{Fig:weibull_best_fit}]{%
        \includegraphics[width=\columnwidth]{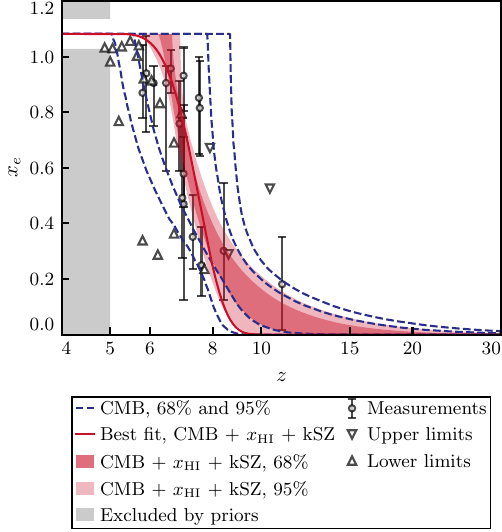}%
    }

    \caption{ \label{Fig:weibull}
        Modified-Weibull reconstruction. \textit{Upper panel:} Posterior constraints on the reionization midpoint, duration, and asymmetry parameters from the CMB alone and from CMB + $\xHI$ + kSZ; the shaded region is excluded by the priors (Sec.~\ref{Sec:ExampleCases}), and the crosses are the best fits. \textit{Lower panel:} Reionization history for the same two cases, with the CMB + $\xHI$ + kSZ best fit, compared with the astrophysical constraints, converted to $\xe$.
    }
\end{figure}

The AMBER modified-Weibull history~\cite{Trac:2021qbn} provides another alternative to allow more freedom at high redshift by introducing an asymmetry in its single transition. 
Its functional form is
\begin{align}
    \xe(z)&=\xe^{\max}\exp\!\left[-\max\!\left(\frac{z-a_{\rm w}}{b_{\rm w}},0\right)^{c_{\rm w}}\right],
    \label{Eq:weibull}
\end{align}
which we parameterize by the midpoint $z_{\rm mid}$, where $\xe=\xe^{\max}/2$, the $5\%$--$95\%$ duration $\Delta z_{90}=z_{0.05}-z_{0.95}$, and the asymmetry $A_z=(z_{0.05}-z_{\rm mid})/(z_{\rm mid}-z_{0.95})$, where $z_x$ is the redshift at which $\xe=x\,\xe^{\max}$.
With $L_x\equiv|\ln x|$ and $s\equiv1/c_{\rm w}$, the exponent follows from the asymmetry alone, $A_z=(L_{0.05}^{s}-L_{0.5}^{s})/(L_{0.5}^{s}-L_{0.95}^{s})$, which we solve numerically ($c_{\rm w}=1.12$ at $A_z=3$), and then $b_{\rm w}=\Delta z_{90}/(L_{0.05}^{s}-L_{0.95}^{s})$ and $a_{\rm w}=z_{\rm mid}-b_{\rm w}L_{0.5}^{s}$, the redshift at which reionization completes.
For $A_z>3.59$, $c_{\rm w}<1$ and the ionization rate rises without bound toward $a_{\rm w}$.
Table~\ref{Tab:weibull_params} summarizes the priors and posterior constraints on the modified-Weibull history.
The kSZ amplitude constrains a combination of $\Delta z_{90}$ and $A_z$.
\begin{table}[!htbp]
\caption{\label{Tab:weibull_params}Modified-Weibull history: priors and posteriors of the parameters, median and $68\%$ interval. With the CMB alone, $A_z$ follows its uniform prior as restricted by $\pi_{\rm sup}$ (Sec.~\ref{Sec:ExampleCases}), which removes the long symmetric histories that do not complete reionization by $z=5$.
The last column shows the probability that $\Delta z_{90}<7.0$.}
\setlength{\tabcolsep}{2pt}
\begin{tabular*}{\columnwidth}{@{\extracolsep{\fill}}lcccc@{}}
\toprule
Input & $z_{\rm mid}$ & $\Delta z_{90}$ & $A_z$ & $P(<7.0)$ \\
\midrule
Uniform prior & $[5.1,15]$ & $[0.1,15]$ & $[1,15]$ & --- \\
CMB & $7.4\pm0.8$ & $5.5^{+3.8}_{-3.6}$ & Prior limited & $66\%$ \\
+ $\xHI$ & $7.33^{+0.19}_{-0.14}$ & $5.7^{+2.2}_{-1.9}$ & $6.1^{+4.3}_{-3.1}$ & $72\%$ \\
+ kSZ & $7.30^{+0.17}_{-0.14}$ & $4.8^{+2.0}_{-1.6}$ & $5.4^{+4.5}_{-3.0}$ & $86\%$ \\
\bottomrule
\end{tabular*}
\end{table}

With the CMB alone, the optical depth constrains the midpoint, the duration is limited by the CMB together with $\pi_{\rm sup}$, and $A_z$ follows its priors.
The $\xHI$ measurements narrow the range of midpoints and constrain both the duration and the asymmetry.
Adding kSZ favors a shorter duration with little change in the midpoint.
Consequently, more of our posterior falls below the SPT-3G upper limit of $\Delta z_{90}<7.0$ ($95\%$ C.L.)~\cite{SPT-3G:2026mcr}.
Our results are consistent with those of Ref.~\cite{Lopez:2026zdm}.

Figure~\ref{Fig:weibull} presents the modified-Weibull reconstruction.
Notice that the asymmetry allows a longer tail at $z\gtrsim 8$, which again makes $\tau$ and $\tau_8$ shift less with the inclusion of $\xHI$ and kSZ.
Figure~\ref{Fig:weibull_triangular} displays the constraints on midpoint, duration, and asymmetry, while Fig.~\ref{Fig:weibull_best_fit} shows the reconstructed history against the astrophysical measurements.

In summary, the models that allow ionization before the main transition fit at least as well as the free-width tanh, and their total optical depth is higher than that of the tanh models by up to $0.009$, or $0.007$ with the kSZ amplitude, almost all of it from $z>8$, as one can see in Fig.~\ref{Fig:tau_history_models}.

\section{Model comparison} \label{Sec:ModelComparison}

We compare the four models of Sec.~\ref{Sec:ExampleCases} with the free-width tanh as our reference (Table~\ref{Tab:model_comparison_chisq}) for each combination of the datasets: CMB alone, CMB + $\xHI$, and CMB + $\xHI$ + kSZ.
To do so we use both the best-fit $\chi^2$ and the Bayesian evidence for each model.
The minimum $\chi^2$ measures how well each model can fit the data, while the evidence averages the likelihood over the histories allowed by its prior.
Computing the evidence typically requires many more likelihood evaluations than sampling the posterior alone.
With our effective CMB likelihood, we avoid running a computationally expensive Einstein--Boltzmann solver for each trial history. Using Nautilus, we obtain both the posterior and the evidence with negligible computational cost, in under two CPU-minutes.

\begin{table*}[tbp]
\centering
\caption{ \label{Tab:model_comparison_chisq}
    Minimum $\chi^2$ and Bayesian evidence for the reionization models. The effective CMB contribution, $\chi^2_{\rm CMB}\equiv-2\ln[\mathcal{L}_{\rm CMB}(\boldsymbol{m})/\mathcal{L}_{\rm CMB}(\hat{\boldsymbol{m}})]$, is normalized to its maximum at $\hat{\boldsymbol{m}}$; $\chi^2_{\rm kSZ}\equiv-2\ln\mathcal{L}_{\rm kSZ}$ is Eq.~\eqref{Eq:bullet-ksz-likelihood}, normalization term included; the combined value is $\chi^2_{\rm tot}=\chi^2_{\rm CMB}+\chi^2_{x_{\rm HI}}+\chi^2_{\rm kSZ}$.
    The column $10^2\,\tau$ gives the total optical depth in percent, integrated over the full best-fit $\xe(z)$ at the fiducial cosmology of the PC basis.
    The remaining comparison statistics use the free-width tanh as the reference model: $\Delta\chi^2=\chi^2_{\rm tot}-\chi^2_{{\rm tot},\,{\rm Free\,tanh}}$; the $p$-value of $|\Delta\chi^2|$ for the nominal $\chi^2$ distribution with as many degrees of freedom as the two models differ in parameters, and its Gaussian-equivalent significance $n_\sigma=\sqrt{2}\,\operatorname{erf}^{-1}(1-p)$; and the evidence $\Delta\ln\mathcal{Z}\equiv\ln(\mathcal{Z}/\mathcal{Z}_{\rm Free\,tanh})$, so that $\ln(\mathcal{Z}_i/\mathcal{Z}_j)=\Delta\ln\mathcal{Z}_i-\Delta\ln\mathcal{Z}_j$; positive values favor the model. ``Fixed tanh'' and ``Free tanh'' denote the fixed-width and free-width tanh models. Estimated uncertainties in $\ln\mathcal{Z}$ are $\simeq0.01$.
} 
\begin{tabular*}{\textwidth}{@{\extracolsep{\fill}}l c rrrr rrrr r@{}}
\toprule
Model & d.o.f. & $\chi^2_{\rm CMB}$ & $\chi^2_{\xHI}$ & $\chi^2_{\rm kSZ}$ & $\chi^2_{\rm tot}$ & $\Delta\chi^2$ & $p$ & $n_\sigma$ & $10^2\,\tau$ &
$\Delta\ln\mathcal{Z}$ \\
\midrule
\multicolumn{11}{@{}l}{\textit{CMB}} \\
Free tanh & 2 & $1.29$ & --- & --- & $1.29$ & $0$ & --- & --- & $5.88$ & $0$ \\
Fixed tanh & 1 & $1.51$ & --- & --- & $1.51$ & $+0.21$ & $0.64$ & $0.46$ & $5.94$ & $+0.41$ \\
Weibull & 3 & $1.11$ & --- & --- & $1.11$ & $-0.18$ & $0.67$ & $0.43$ & $5.99$ & $+0.23$ \\
Double tanh & 5 & $1.03$ & --- & --- & $1.03$ & $-0.26$ & $0.97$ & $0.04$ & $5.99$ & $-0.78$ \\
\midrule
\multicolumn{11}{@{}l}{\textit{CMB + $\xHI$}} \\
Free tanh & 2 & $3.60$ & $36.03$ & --- & $39.63$ & $0$ & --- & --- & $5.18$ & $0$ \\
Fixed tanh & 1 & $4.68$ & $41.95$ & --- & $46.63$ & $+7.00$ & $0.008$ & $2.65$ & $5.03$ & $-1.19$ \\
Weibull & 3 & $3.57$ & $35.54$ & --- & $39.12$ & $-0.51$ & $0.47$ & $0.71$ & $5.19$ & $+0.19$ \\
Double tanh & 5 & $1.07$ & $35.89$ & --- & $36.96$ & $-2.67$ & $0.44$ & $0.76$ & $5.97$ & $+0.06$ \\
\midrule
\multicolumn{11}{@{}l}{\textit{CMB + $\xHI$ + kSZ}} \\
Free tanh & 2 & $3.65$ & $36.00$ & $1.37$ & $41.03$ & $0$ & --- & --- & $5.17$ & $0$ \\
Fixed tanh & 1 & $4.68$ & $41.95$ & $0.60$ & $47.23$ & $+6.20$ & $0.01$ & $2.49$ & $5.03$ & $-0.81$ \\
Weibull & 3 & $3.57$ & $35.57$ & $1.42$ & $40.56$ & $-0.47$ & $0.49$ & $0.68$ & $5.19$ & $-0.41$ \\
Double tanh & 5 & $1.08$ & $35.98$ & $1.35$ & $38.41$ & $-2.62$ & $0.45$ & $0.75$ & $5.95$ & $-0.37$ \\
\bottomrule
\end{tabular*}
\end{table*}
The CMB alone gives us little preference for one model over another by either measure.
A distinction between the models emerges when we add the $\xHI$ measurements, mainly because of the width of the main transition.
The catalog favors a broader transition than the fixed-width tanh allows (Sec.~\ref{Sec:SpreadTanh}).
We can trace most of the improvement in fit from freeing the width to the two quasars at $z\simeq7.5$.
At that redshift the best-fit fixed-width tanh leaves most of the hydrogen neutral, whereas the quasar spectra favor a largely ionized medium.
Allowing a broader transition brings more of the ionization to earlier times and improves the agreement with these measurements.

Once we allow the width to vary, the data do little to distinguish the three remaining models.
The double tanh gives the best fit to CMB + $\xHI$, but the improvement over the free-width tanh is modest given the additional parameters.
Almost all of the improvement comes from the CMB.
The early plateau raises the optical depth toward the value preferred by the CMB while leaving the fit to the neutral fraction nearly unchanged.

The Weibull history has the highest evidence with CMB + $\xHI$, although its lead is small enough to depend on a single measurement.
If we omit the model-dependent constraint at $z=7.3$ from Ref.~\cite{2025ApJS..277...37U}, the free-width tanh overtakes the Weibull history (App.~\ref{App:FaceValue}).
In either case the evidence gives no clear preference among the three models.

Adding the kSZ amplitude changes the relative quality of the best fits very little.
Its main effect is to reduce the range of extended histories that fit the data well.
This lowers the evidence for the double tanh and the Weibull history relative to the free-width tanh.
The fixed-width tanh has the shortest transition, so its evidence suffers least.
Even so, its fit to the full dataset remains worse than that of the free-width tanh at a nominal $2.5\sigma$, while the evidence distinguishes the two only weakly.

We find the same pattern when we marginalize over $A_L$ (Sec.~\ref{Sec:DoubleTanh}).
With free $A_L$, the fixed-width tanh still gives the poorest fit to the combined data, with $\Delta\chi^2=+5.8$ ($2.4\sigma$) against the free-width tanh. The CMB prefers a lower optical depth (Sec.~\ref{Sec:EffectOfLensingCalibration}) and so less ionization at $z>8$: the double tanh keeps $10^2\tau_8=0.48^{+0.48}_{-0.32}$ instead of $0.68^{+0.54}_{-0.44}$ (Table~\ref{Tab:tau_tau8}). The CMB then no longer rewards its early ionization: the CMB part of its fit against the free-width tanh goes from $\Delta\chi^2_{\rm CMB}=-2.6$ to $+0.4$, and its overall improvement, $\Delta\chi^2=-3.2$ instead of $-2.6$, now comes from the $\xHI$ and kSZ terms. The Weibull history fits as before, with $\Delta\chi^2=-0.4$. The evidence ratios of the Weibull history and of the double tanh fall from $-0.41$ and $-0.37$ to $-1.06$ and $-1.04$, a preference for the free-width tanh that remains weak.

Despite their similar fits, the models differ in the optical depth accumulated at $z\gtrsim8$.
Even within a single model, histories that fit almost equally well can give quite different answers.
For CMB + $\xHI$ the best-fit Weibull history lies at the symmetric limit and gives nearly the same $\tau$ as the free-width tanh.
An asymmetric history fits almost as well and accumulates more optical depth in its high-redshift tail.
The double tanh illustrates the same ambiguity even after we include kSZ.
Measurements of the neutral fraction at higher redshift could distinguish these histories directly.

\section{Conclusions} \label{Sec:Conclusions}
In this paper we investigated the constraints that current CMB and astrophysical data place on the ionization history of the Universe.
We find that, while the combined data disfavor the step-like transition of the fixed-width tanh, they constrain the extent of partial ionization preceding the main transition only weakly.
In particular, we have shown that models which fit the data nearly equally well can differ substantially in the optical depth $\tau_8$ accumulated at $z>8$.

We first used a principal-component decomposition of the ionization history to determine the extent to which the CMB constraint on the optical depth depends on the assumed functional form of $\xe(z)$.
Allowing for a general history on $5<z<30$ gives $\tau=0.063\pm0.006$, of which $\tau_8=0.013\pm0.008$ comes from $z>8$, against $\tau=0.059\pm0.006$ for the fixed-width tanh with the same large-scale data.
Consequently, this freedom in the ionization history, which still gives $\tau<0.074$ at $95\%$ C.L., only mildly
 alleviates the tension with the higher optical depth inferred from the combination of small-scale CMB, CMB lensing and BAO measurements in the absence of large-scale polarization~\cite{Elbers:2025xvk,Jhaveri:2025neg}.

We then considered the implications of the astrophysical measurements of the neutral hydrogen fraction for a set of reionization models which the CMB alone does not distinguish.
Given the redshift of reionization inferred from these measurements, the fixed-width tanh predicts that hydrogen is predominantly neutral shortly before the midpoint of the transition.
The damping wings of two quasars at these redshifts indicate that a substantial fraction of the hydrogen was already ionized.
We can in fact attribute most of the improvement in fit obtained by varying the width of the transition to these two measurements.
The fixed-width tanh fits the combined data worse than the free-width tanh by $\Delta\chi^2=+6.2$, a nominal $2.5\sigma$.
The evidence prefers the free width only mildly, $\ln(\mathcal{Z}_{\rm Fixed}/\mathcal{Z}_{\rm Free})=-0.81$ ($-1.19$ without the kSZ amplitude), because the free width pays for its wider prior, and the kSZ amplitude penalizes the longer histories that it allows.

An interesting consequence of restricting the ionization history to a single tanh is that the astrophysical determination of the midpoint and width of reionization also implies a negligible $\tau_8$.
To assess how much of this constraint follows from the assumed form of the transition, we considered both the double tanh, which allows for an early period of partial ionization, and a modified-Weibull history, which allows for an asymmetry in the transition itself.
In either case we find that an appreciable contribution to the optical depth can arise at high redshift with little change in the fit to the neutral fraction measurements: with all the data, $\tau_8\simeq0.006$--$0.007$, against $\tau_8\lesssim0.001$ for the two single tanh models.
This additional contribution brings the total optical depth into better agreement with that preferred by the CMB.
Within the double tanh and its priors, the posterior probability that $\tau_8$ lies below the value of the free-width tanh is only $2.5\%$. When we marginalize over the lensing amplitude $A_L$, the CMB favors a lower optical depth and this mild preference for early partial ionization correspondingly weakens, to $3.9\%$.

To facilitate the application of these constraints to other models we developed an effective CMB likelihood, \texttt{CosmoXe}\footnote{\url{https://github.com/gtolomelli/CosmoXe}}, and a likelihood for the neutral fraction measurements and the kSZ amplitude, \texttt{AstroXHI}\footnote{\url{https://github.com/gtolomelli/AstroXHI}}.
By modeling the joint posterior of the principal-component amplitudes with a normalizing flow we can marginalize over the cosmological and nuisance parameters once, for all the reionization models under consideration.
For the fixed-width tanh we verified that this procedure accurately reproduces the constraints obtained from a full CMB analysis.
The kSZ component predicts the patchy amplitude from the midpoint and a duration, the width of the highest-probability-density region of the ionization rate, that low tails of ionization do not stretch.  This new definition of duration is especially important for multimodal histories, for example the transient Pop~III flash of Ref.~\cite{Bansal:2026rwr}.  We parameterize common modeling assumptions with flexible calibration parameters:  $A_{\rm MV}$, for the mass-to-volume neutral fraction conversion, an additive kSZ bias parameter $A_{\rm kSZ}$, for the homogeneous kSZ term and foreground modeling, and a multiplicative bias parameter $B_{\rm kSZ}$, for the patchy kSZ scaling. Their priors can be recalibrated as these improve, as we discuss for $B_{\rm kSZ}$ with the Pop~III flash and its dependence on source clustering.
We release both likelihoods with this paper as \texttt{Cobaya} components~\cite{Torrado:2020dgo}.
They allow efficient evaluation of the posterior and Bayesian evidence of any reionization model with negligible computational cost.
The computational savings are particularly relevant for model comparison since the evaluation of the Bayesian evidence typically requires many more likelihood evaluations than the determination of the posterior alone.

With \texttt{AstroXHI} we can isolate the contribution of individual astrophysical measurements to the model comparison, as we illustrated in the case of the quasar damping wings.
While our conclusions are robust to the variations in the redshift windows and likelihood shapes we considered, the absence of a joint covariance limits our ability to account for correlations between the published constraints.
Moreover, the uncertainty in relating the patchy kSZ amplitude to the duration of reionization is already comparable to the observational uncertainty. 
Given even the minimal information from the $x_{\rm HI}$ constraints of \texttt{AstroXHI} that reionization ends at least by $z=5$, the effective likelihood describes any ionization history for $z<30$.

Our results indicate that measurements of the neutral fraction at $z\gtrsim8$ would be particularly useful in distinguishing models that are nearly degenerate over the main reionization transition.
Improved measurements of large-scale CMB polarization would independently constrain the integrated contribution of these redshifts to the optical depth.
In combination these observations would allow us to determine both the extent and the redshift dependence of early partial ionization.
We will investigate the cosmological implications of allowing for general reionization histories in a companion paper.

\section*{Acknowledgments}
We thank Tom Crawford, Harley Katz, and Blake Sherwin  for useful discussions.

W.H. was supported by U.S.\ Department of Energy contract DE-SC0009924 and the Simons Foundation.

M.R. acknowledges financial support from the INFN InDark initiative, and support from Anthropic through the Claude Team plan for scientists, which provided Claude access to his research group.

This work was completed in large part with resources provided by the University of Chicago's Research Computing Center. 
Additional computing resources were provided by the National Energy Research Scientific Computing Center (NERSC), a U.S. Department of Energy Office of Science User Facility, and by the Leonardo supercomputer at CINECA, through the INFN--CINECA agreement.

\section*{AI Use Disclosure}
We used Claude (Anthropic; models Claude \texttt{Opus 5.5} and Claude \texttt{Fable 5.2}), through Claude Code and the Claude desktop application between May and December 2026, and Codex (OpenAI; model \texttt{gpt-5.6-sol}), through its command-line interface between July and October 2026.
These tools wrote and tested the analysis and likelihood code and ran the numerical and statistical analyses with it.
They wrote the scripts that extract the published posterior curves and redshift distributions from the figure files of the sources, and they organized and audited the literature behind the catalog of astrophysical constraints.
They wrote the plotting scripts that produce the figures from the numerical results; no figure is a generated image.
They drafted and revised the text of the manuscript, and they proposed tests and explanations of intermediate results.
The authors specified each task, evaluated what the tools proposed, and checked and revised every output used here.
The extracted curves are calibrated on the tick marks of each figure and agree between independent extractions.
All numerical results can be reproduced from the code and catalog released with this paper.
All scientific judgments, the interpretation of the results, and the responsibility for the manuscript remain with the authors.

\appendix

\section{Completeness of the PC basis} \label{App:CompletenessTests}

Here we test whether five PCs are enough: whether the constraints on $\tau$ and $\tau_8$ change when more modes are added, and how well a truncated basis reproduces the $EE$ and $TT$ spectra of a given history.
As the main completeness test, we repeat the same CMB analysis on the same $5<z<30$ basis with $N_{\rm PC}=5$, $6$, $8$, $10$, and $20$.
After burn-in removal and application of the physicality conditions of Eqs.~(\ref{Eq:bullet-hh-individual}) and~(\ref{Eq:bullet-hh-radius})~\cite{Heinrich:2021ufa}, the median total optical depths are $\tau=0.06272$, $0.06292$, $0.06300$, $0.06319$, and $0.06314$, respectively.
The corresponding medians of $\tau_8$ are $0.01291$, $0.01263$, $0.01326$, $0.01362$, and $0.01321$.
The medians of $\tau$ change by less than $5\times10^{-4}$ from five through ten modes, and the medians of $\tau_8$ change by less than $1\times10^{-3}$.

The twenty-mode run is a stress test, and it shows a mild but unusual narrowing of the lower-order PC posteriors when the higher ones are marginalized over.
A second-order forecast performed with DALI~\cite{Sellentin:2014zta} accurately predicts this behavior using first and second derivatives of the spectral response to changes in the PC amplitudes.
We therefore conclude that this is a nonlinear effect that reflects non-Gaussian posteriors.

\begin{figure}[tbp]
    \centering
    \includegraphics[width=\columnwidth]{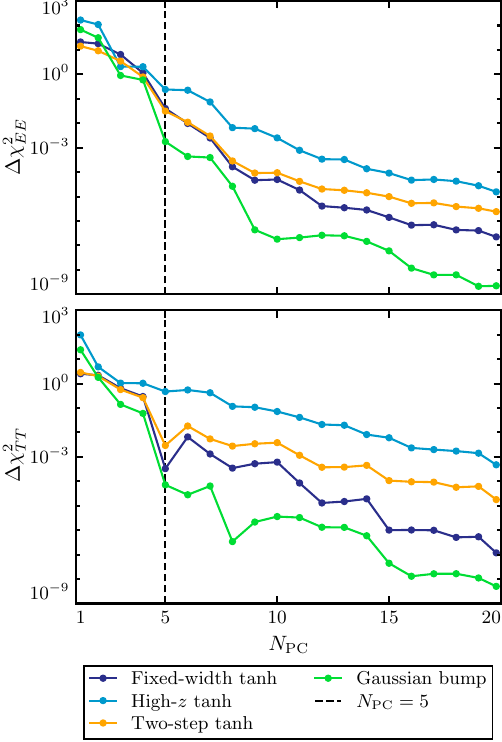}
    \caption{ \label{Fig:pc_completeness_ee_tt}
        \textit{Upper panel:} Completeness of the truncated PC basis for CMB $EE$ polarization, quantified by the discrepancy $\Delta\chi^2_{EE}(C_\ell^{\rm in}, C_\ell^{N_{\rm PC}})$ between the spectra generated by an input reionization history and its projection onto the first $N_{\rm PC}$ principal components. Four representative histories are considered: Fixed-width tanh, CAMB's default reionization model; High-z tanh, the same model with the transition shifted to $z\simeq 17.5$; Two-step tanh, a superposition of a dominant low-redshift transition and a smaller, earlier transition at high redshift (see Fig.~6 of Ref.~\cite{Heinrich:2021ufa} for details); and Gaussian bump, a constant fiducial ionization fraction supplemented by a Gaussian perturbation centered at $z=10$ with width $\sigma=3$.
        \textit{Lower panel:} Analogous completeness test for CMB $TT$ anisotropies, using $\Delta\chi^2_{TT}$.
    }
\end{figure}

As an independent spectral completeness check, we compare in Fig.~\ref{Fig:pc_completeness_ee_tt} the $EE$ and $TT$ power spectra from input reionization histories with those from their truncated $N_{\rm PC}$ reconstructions, using the discrepancies $\Delta\chi^2_{EE}$ and $\Delta\chi^2_{TT}$.

\section{Statistical Orthogonality of the PC Amplitudes} \label{App:StabilityOfThePCBasis}

\begin{figure}[tbp]
    \centering
    \includegraphics[width=\columnwidth]{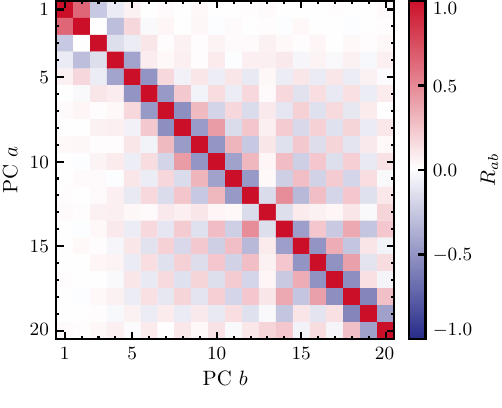}

    \caption{ \label{Fig:pc_basis_correlation_20}
        Correlation matrix for the first twenty PCs. Each cell is $R_{ab}=C_{ab}/\sqrt{C_{aa}C_{bb}}$, with $C$ the posterior covariance of $m_1,\dots,m_{20}$ from the twenty-mode CMB run (Sec.~\ref{Sec:CMBDatasetsAndCosmologicalModel}, $A_L=1$); all cosmological and nuisance parameters are marginalized and no physicality conditions are applied. The first four modes are nearly uncorrelated with modes $a\geq6$ ($|R_{ab}|\leq0.10$). Modes $a\geq5$ form a chessboard, with $R_{ab}$ of the sign of $(-1)^{a+b}$ and decreasing in size away from the diagonal, with only $m_{13}$ making an exception due to its particular shape.
    }
\end{figure}

\begin{figure}[tbp]
    \centering
    \includegraphics[width=\columnwidth]{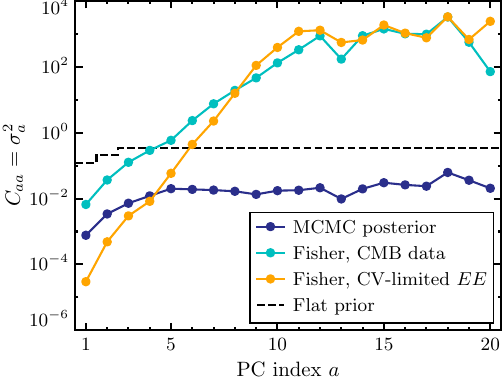}
    \caption{ \label{fig:pc_cov_diag}
        Variances $C_{aa}=\sigma_a^2$ of the first $20$ PC amplitudes $m_a$. MCMC posterior: Planck 2018, ACT DR6 and SPT-3G chains with $A_L=1$, without the physicality priors. Fisher, CMB data: linear forecast for the same likelihoods, expanded around the five-mode best fit with $m_6=\dots=m_{20}=0$. Fisher, CV-limited $EE$: full-sky, cosmic-variance-limited $EE$ for $2\leq\ell\leq100$ at the fiducial history of the basis, with cosmology held fixed; this is the Fisher matrix that defines the PCs. In the first two cases cosmological and nuisance parameters are marginalized. The dashed line is the variance of the uniform sampling interval of each amplitude (Table~\ref{Tab:pc-sampling-boxes}).
    }
\end{figure}

The PCs are orthogonal by construction for the Fisher matrix of cosmic-variance-limited $EE$ at the fiducial history, but their amplitudes need not be independent in the posterior of the real data, which includes other spectra and noise and is marginalized over the cosmological and nuisance parameters. Here we test how correlated the amplitudes are, and how their variances compare with Fisher forecasts.
Figure~\ref{Fig:pc_basis_correlation_20} shows the posterior correlations $R_{ab}=C_{ab}/\sqrt{C_{aa}C_{bb}}$ of the twenty-mode run, where $C_{ab}$ is the posterior covariance of $m_a$ and $m_b$.
A large $|R_{ab}|$ means that the data of Sec.~\ref{Sec:CMBDatasetsAndCosmologicalModel} constrain a combination of $m_a$ and $m_b$ better than either amplitude alone, i.e.\ the two modes are easy to confuse with one another: $R_{ab}<0$ when they have similar effects on the spectra, $R_{ab}>0$ when their effects are opposite.
The first five modes are correlated among themselves, but $m_1$--$m_4$ are nearly uncorrelated with $m_6$--$m_{20}$ ($|R_{ab}|\leq0.10$): they are the best-constrained amplitudes and their modes are small near $z_{\min}$.
The amplitude $m_5$ marks the transition ($R_{56}=R_{65}=-0.51$).
Above the fifth mode the PCs oscillate faster and with larger amplitude at low redshift than at high redshift.
Each $S_a$ changes sign $a-1$ times, so with the sign convention of Eq.~(\ref{eq:sign_conv}) the sign at the lowest node alternates, $\operatorname{sgn}\!\left(S_a(z=5.25)\right)=(-1)^{a+1}$.
The data constrain $\xe$ near $z_{\min}$ only weakly (see Fig.~\ref{fig:pc_history_and_tau_cmb_only}).
Neighboring modes are orthogonal but have opposite signs there, so they overlap with the same sign where the data are sensitive and can be traded for each other.
Nearest neighbors are therefore anticorrelated ($R_{a,a+1}\simeq-0.5$), second neighbors, which share their sign at $z_{\min}$, are correlated ($R_{a,a+2}\simeq+0.3$), and so on, with $|R_{ab}|$ decreasing away from the diagonal.
The exception is $m_{13}$: its mode $S_{13}$ is small near $z_{\min}$ and has the largest amplitude of all twenty modes at $z_{\max}$.
Since it resembles neither neighbor, it is degenerate with no other mode: its correlations are weak ($|R_{12,13}|,|R_{13,14}|\leq0.17$) and it is better measured than its neighbors.
We compare the corresponding amplitude variances in Fig.~\ref{fig:pc_cov_diag} with Fisher forecasts for the same CMB data, cosmic-variance-limited $EE$ forecasts, and the variances implied by the sampling boxes.

\section{Comparison with RELIKE} \label{App:UsvsRELIKE}

\begin{figure}[htbp]
    \centering
    \includegraphics[width=\columnwidth]{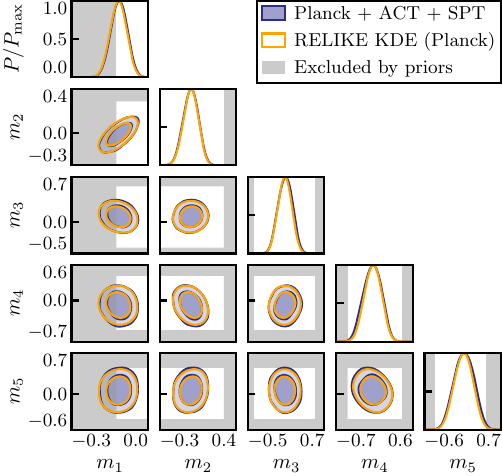}
    \caption{ \label{Fig:pc_amplitudes_vs_relike}
        Comparison of the PC-amplitude constraints from our pipeline and CMB likelihoods with those of \texttt{RELIKE}~\cite{Heinrich:2021ufa}. Both use the \texttt{RELIKE} PC basis, and our raw posteriors are smoothed with the same kernel as the \texttt{RELIKE} KDE.
    }
\end{figure}

We ran a validation chain to quantify the shift in the PC amplitude posteriors due to the addition of the ACT and SPT datasets to Planck 2018 alone, which was used by Ref.~\cite{Heinrich:2021ufa}.
For consistency we used the exact same PC basis as Ref.~\cite{Heinrich:2021ufa}, with support over $z \in [6,30]$.
As we show in Fig.~\ref{Fig:pc_amplitudes_vs_relike}, the difference is very small.
We find no significant shift between our posteriors and those of Ref.~\cite{Heinrich:2021ufa}.
The limit on the contribution from $z>15$ does not change either: on the basis of Ref.~\cite{Heinrich:2021ufa} our chain gives $\tau(15,30)<0.021$, against $\tau(15,30)<0.020$ for Ref.~\cite{Heinrich:2021ufa}; both are one-sided $95\%$ upper limits with the physicality priors on the same basis, ours with ACT DR6 and SPT-3G D1 added to the Planck data. Our own basis on $5<z<30$ gives the same limit, $\tau(15,30)<0.021$.

\section{The \texttt{AstroXHI} likelihood and catalog} \label{App:DirectLikelihood}

\texttt{AstroXHI} is a stand-alone Python package that provides the astrophysical $\xHI$ and kSZ terms as external Cobaya likelihood components~\cite{Torrado:2020dgo}.
The catalog is a \texttt{.csv} table with one row per constraint.
Each row gives the redshift, the central value, the lower and upper uncertainties, the measurement kind (symmetric or asymmetric Gaussian, upper or lower limit, or $\Delta\chi^2$ curve), and a \texttt{weighting} column recording the averaging convention stated by the source, or inferred from it (\texttt{volume} or \texttt{mass}).
A \texttt{window} column gives the redshift window of the row: a point, a uniform interval, or a list of redshifts and weights in a second table.
A \texttt{posterior} column marks the 16 rows that enter through the posterior published by their source, whose points are listed in a third table.
The table holds the $36$ constraints of Sec.~\ref{Sec:DirectMeasurementsLikelihood} (Table~\ref{Tab:catalogue} and Fig.~\ref{Fig:direct_datapoints}).
For an asymmetric detection the table also records what the source quotes (mode or median, highest-density interval or percentiles) and the fitted skew normal, which enters the likelihood when the row has no published posterior (App.~\ref{App:LikelihoodTerms}).
For a one-sided row it records whether it is a measured limit or a bound at a confidence level (Table~\ref{Tab:one_sided}).
The $\xHI$ component evaluates the per-row terms of App.~\ref{App:LikelihoodTerms}, or a Gaussian with the full covariance matrix when one is supplied, which is never the case in this work.
It takes the history either as CAMB's $\xe(z)$~\cite{Lewis:2026mif}, converted using the hydrogen--helium prescription described below, or directly as $\xHI(z)$ from any theory provider on the redshifts of the windows.

The kSZ component (Sec.~\ref{Sec:kSZ}) shares the same theory interface and computes $\Delta z_{\rm HPDR}$ from the same history.
It marginalizes over the Gaussian prior on $A_{\rm kSZ}$ analytically and over the log-normal prior on $B_{\rm kSZ}$ by quadrature, as in Eq.~(\ref{Eq:bullet-ksz-likelihood}), and reports $z_{50}$, the duration, and $D^{\rm patchy}_{3000}$ as derived parameters.

\subsection{Catalog and selection} \label{App:CatalogueSelection}
Table~\ref{Tab:catalogue} lists the 36 constraints of the catalog: the published numbers and their convention, the form of the likelihood term (App.~\ref{App:LikelihoodTerms}) and the redshift window (App.~\ref{App:RedshiftWindows}).
Above $z=6.5$ most of the galaxies of Ref.~\cite{2024ApJ...975..208T} are also in Ref.~\cite{2025ApJS..278...33K}, which measures the same Ly$\alpha$ equivalent widths; we keep Ref.~\cite{2025ApJS..278...33K}, which shows the posteriors behind its constraints.
For the same reason we do not use the damping wings of Ref.~\cite{Mason:2025xae}, whose galaxies are those of Ref.~\cite{2024ApJ...975..208T}, or the clustering of Ly$\alpha$ emitters (LAEs) from Ref.~\cite{2025ApJS..277...37U}, which uses the same sample as its Ly$\alpha$ LF.
We also omit the dark-gap constraints of Ref.~\cite{Zhu:2022rkx}, whose quasars' lines of sight overlap those used for the dark-pixel limits of Ref.~\cite{Davies:2025zbl}.
For Ref.~\cite{Greig:2021hpl} we use the two quasars that are in no other constraint, J1007 at $z=7.51$ and J1342 at $z=7.54$, instead of the combined value of four quasars, two of which are also in Ref.~\cite{Durovcikova:2024nzi}.
The stacked damping wings of Ref.~\cite{Umeda:2025kwj} use the galaxies of Ref.~\cite{2025ApJS..278...33K}, but through a different signature, and we keep both.

\begin{table*}[tbp]
\centering
\caption{\label{Tab:catalogue}
    The 36 constraints of the catalog. The fourth column is the constraint as published, with its confidence level for a bound, and the fifth says what the published numbers are: the median with the 16th and 84th percentiles, the mode with the $68\%$ highest-density interval (HDI), a best-fit point with the 16th and 84th percentiles, a limit measured with its own error, a bound at a confidence level, or a $\Delta\chi^2$ curve. The last two columns give the form of the likelihood term (Table~\ref{Tab:term_types}) and the redshift window (Table~\ref{Tab:windows}). All the constraints are volume weighted, except the two from GRBs, which are mass weighted.
}
\setlength{\tabcolsep}{2pt}
\begin{tabular*}{\textwidth}{@{\extracolsep{\fill}}llcllll@{}}
\toprule
Ref. & Observable & $z$ & Published $x_{\rm HI}$ & Convention & Term & Window \\
\midrule
\cite{Totani:2005ng} & GRB damping wing & $6.22$ & $<0.17$ ($68\%$), $<0.60$ ($95\%$) & $\Delta\chi^2$ curve & $\Delta\chi^2$ curve & kernel \\
\cite{Fausey:2024xwt} & GRB damping wing & $6.28$ & $<0.23$ ($3\sigma$) & bound & posterior & kernel \\
\cite{Durovcikova:2024nzi} & QSO damping wing & $6.10$ & $0.21^{+0.17}_{-0.07}$ & best fit, 16--84 pct. & skew normal & 5 quasars \\
 &  & $6.46$ & $0.21^{+0.33}_{-0.07}$ & best fit, 16--84 pct. & skew normal & 7 quasars \\
 &  & $6.87$ & $0.37^{+0.17}_{-0.17}$ & best fit, 16--84 pct. & skew normal & 6 quasars \\
\cite{Greig:2021hpl} & QSO damping wing & $7.51$ & $0.27^{+0.21}_{-0.17}$ & median, 16--84 pct. & posterior & point \\
 &  & $7.54$ & $0.31^{+0.18}_{-0.19}$ & median, 16--84 pct. & posterior & point \\
\cite{Umeda:2025kwj} & LBG damping wing & $5.0$ & $<0.12$ ($68\%$) & mode, $68\%$ HDI & posterior & 2 steps \\
 &  & $5.8$ & $0.25^{+0.10}_{-0.20}$ & mode, $68\%$ HDI & posterior & 2 steps \\
 &  & $7.0$ & $0.65^{+0.27}_{-0.35}$ & mode, $68\%$ HDI & posterior & max.\ entropy \\
 &  & $8.6$ & $>0.80$ ($68\%$) & mode, $68\%$ HDI & posterior & max.\ entropy \\
 &  & $10.4$ & $>0.60$ ($68\%$) & mode, $68\%$ HDI & posterior & max.\ entropy \\
\cite{2025ApJS..277...37U} & Ly$\alpha$ LF & $5.7$ & $<0.05$ ($97.5\%$) & bound & calibrated step & point \\
 &  & $6.6$ & $0.15^{+0.10}_{-0.08}$ & median, 16--84 pct. & skew normal & point \\
 &  & $7.0$ & $0.18^{+0.14}_{-0.12}$ & median, 16--84 pct. & skew normal & point \\
 &  & $7.3$ & $0.75^{+0.09}_{-0.13}$ & median, 16--84 pct. & skew normal & point \\
\cite{2022ApJ...927...36W} & Ly$\alpha$ LF & $6.93$ & $<0.33$ ($68\%$) & bound & boundary normal & point \\
\cite{Whitler:2019nul} & Ly$\alpha$ EW & $7.0$ & $0.55^{+0.11}_{-0.13}$ & median, 16--84 pct. & posterior & point \\
\cite{2022MNRAS.517.3263B} & Ly$\alpha$ EW & $6.7$ & $<0.44$ ($95\%$) & bound & posterior & uniform \\
 &  & $7.6$ & $0.83^{+0.08}_{-0.11}$ & median, 16--84 pct. & posterior & uniform \\
\cite{2025ApJS..278...33K} & Ly$\alpha$ EW & $5.90$ & $0.17^{+0.23}_{-0.16}$ & mode, $68\%$ HDI & posterior & 159 galaxies \\
 &  & $6.96$ & $0.63^{+0.18}_{-0.28}$ & mode, $68\%$ HDI & posterior & 128 galaxies \\
 &  & $8.41$ & $0.79^{+0.13}_{-0.21}$ & mode, $68\%$ HDI & posterior & 42 galaxies \\
 &  & $11.00$ & $0.88^{+0.11}_{-0.13}$ & mode, $68\%$ HDI & posterior & 21 galaxies \\
\cite{Mason:2019ixe} & Ly$\alpha$ EW & $7.9$ & $>0.46$ ($95\%$) & bound & posterior & uniform \\
\cite{Zhu:2026auu} & Ly$\alpha$ visibility & $5.2$ & $<0.36^{+0.18}_{-0.36}$ & limit with its error & measured limit & 95th pct. \\
 &  & $5.8$ & $<0.76^{+0.11}_{-0.06}$ & limit with its error & measured limit & 95th pct. \\
 &  & $6.7$ & $<0.74^{+0.12}_{-0.09}$ & limit with its error & measured limit & 95th pct. \\
 &  & $7.7$ & $<0.84^{+0.10}_{-0.03}$ & limit with its error & measured limit & 95th pct. \\
\cite{Davies:2025zbl} & Dark pixels & $4.875$ & $<0.060$ ($+0.023$) & limit with its error & measured limit & point \\
 &  & $5.056$ & $<0.063$ ($+0.017$) & limit with its error & measured limit & point \\
 &  & $5.272$ & $<0.055$ ($+0.031$) & limit with its error & measured limit & point \\
 &  & $5.481$ & $<0.030$ ($+0.048$) & limit with its error & measured limit & point \\
 &  & $5.654$ & $<0.095$ ($+0.037$) & limit with its error & measured limit & point \\
 &  & $5.831$ & $<0.191$ ($+0.056$) & limit with its error & measured limit & point \\
 &  & $6.043$ & $<0.199$ ($+0.087$) & limit with its error & measured limit & point \\
\bottomrule
\end{tabular*}
\end{table*}

\subsection{Likelihood terms} \label{App:LikelihoodTerms}
Each constraint $i$ contributes one term to the likelihood, which compares the data with the model prediction $t_i$ for the neutral fraction (Sec.~\ref{Sec:DirectMeasurementsLikelihood}). Table~\ref{Tab:term_types} lists the forms of the terms, which we define here.

Where the source shows the one-dimensional posterior of $\xHI$ behind its constraint, we use that curve as the likelihood term, instead of a summary of it.
This is the case for 16 constraints: ten detections~\cite{Greig:2021hpl,Whitler:2019nul,2022MNRAS.517.3263B,2025ApJS..278...33K,Umeda:2025kwj} and six one-sided constraints~\cite{Fausey:2024xwt,2022MNRAS.517.3263B,Mason:2019ixe,Umeda:2025kwj}.
We read the posterior $p_i(\xHI)$ from the figure of the source.
For seven constraints~\cite{Greig:2021hpl,Whitler:2019nul,2022MNRAS.517.3263B,Mason:2019ixe,Fausey:2024xwt} the figure is in vector format, which stores the plotted curve itself; for the nine of Refs.~\cite{2025ApJS..278...33K,Umeda:2025kwj}, published as images, we trace the curve on axes calibrated with the tick marks.
We tested the accuracy of these readings: the vector figures give the plotted curve exactly, and for the images we applied our tracing to curves of known shape, drawn at the resolution, line width and colors of each figure.
The term is then
\begin{align}
    \ln\mathcal{L}_i
    &=\ln\frac{p_i(t_i)}{\max p_i},
    \label{Eq:posterior-term}
\end{align}
with $p_i$ interpolated linearly between the points of the curve, and with a floor at $\Delta\chi^2=25$ that keeps the term finite where the curve is drawn at zero.
Each curve can be read, with an error below $0.5$ in $\Delta\chi^2$, to the depth that its source allows, $\Delta\chi^2\approx10$--$25$ for the vector figures and $10$--$11$ for the traced images, or over the whole curve where it stays shallower. Beyond that depth the term still follows the curve as drawn, and it reaches the floor only where the curve falls to zero or can no longer be read. The models stay within these depths: the 99th percentile of each term is below $4$ for the traced curves and below $8.4$ for the vector ones, except for the quasar J1007 with the fixed-width tanh, whose 95th percentile, $9.6$, lies within the depth of about $11$ to which that curve is read, and whose 99th percentile, $11.0$, reaches it.
For a flat prior on $0\leq\xHI\leq1$, the posterior is proportional to the likelihood. We assume this prior for Ref.~\cite{Umeda:2025kwj}. Reference~\cite{Greig:2021hpl} plots the likelihood itself, computed on a grid of simulated values of $\xHI$.
The curves reproduce the published central values, intervals and bounds within $0.02$, with one exception: for the quasar J1342 of Ref.~\cite{Greig:2021hpl} the 84th percentile of the drawn curve is $0.53$, against the quoted $0.49$, and we use the curve.
In App.~\ref{App:PosteriorShape} we compare these terms with the skew and split normals that the published numbers alone would give.

For the other constraints we build the term from the published numbers.
For a measurement $d_i$ with symmetric Gaussian uncertainty $\sigma_i$ this is:
\begin{align}
    \ln\mathcal{L}_i
    &=-\frac{1}{2}\left(\frac{d_i-t_i}{\sigma_i}\right)^2,
\end{align}
up to a parameter-independent normalization.
For an asymmetric result $d_i{}_{-\sigma_{i,-}}^{+\sigma_{i,+}}$ we use a skew-normal density~\cite{JSTOR:4615982} with location $\xi_i$, scale $\omega_i$ and shape $\alpha_i$,
\begin{align}
    \ln\mathcal{L}_i
    &=-\frac{1}{2}\left(\frac{t_i-\xi_i}{\omega_i}\right)^2
    +\ln\Phi\!\left(\alpha_i\,\frac{t_i-\xi_i}{\omega_i}\right),
    \label{Eq:skew-normal}
\end{align}
up to a parameter-independent normalization, where $\Phi$ is the standard-normal cumulative distribution.
Unlike a split normal, whose two halves are joined continuously at the peak, the skew normal is smooth there.
These three parameters are not the published numbers in general, because what the published numbers mean depends on the convention of each source.
For each row we take the skew normal that, restricted to $0\leq\xHI\leq1$, reproduces the three published numbers in the convention of its source.
Six detections enter in this way: the three of Ref.~\cite{2025ApJS..277...37U}, which quote the median and the 16th and 84th percentiles, and the three of Ref.~\cite{Durovcikova:2024nzi}, which quote a best-fit point and the 16th and 84th percentiles.
An exact solution exists for all six.
The published numbers already describe a posterior on $0\leq\xHI\leq1$, so this restriction is the only place where the physical range enters.
Three published numbers fix the core of a likelihood term but not its tails, where the chosen shape decides: the short side of a skew normal falls faster than a Gaussian, while a split normal is Gaussian on both sides. This is why we use the published posterior where there is one. For the six detections without it we test the skew normal in two ways. First, in App.~\ref{App:PosteriorShape} we build it for the ten detections that do have a published posterior, and find that it follows the posterior within $\Delta\chi^2=1.4$ wherever the posterior is within $\Delta\chi^2=4$ of its peak ($3.2$ for the quasar J1342 of Ref.~\cite{Greig:2021hpl}, whose quoted upper error is narrower than its drawn posterior). Second, we repeat the comparison of Sec.~\ref{Sec:ModelComparison} with split normals, two half-Gaussians with the same peak height joined at the mode, which reproduce the published numbers equally well, in place of the six skew normals (Table~\ref{Tab:posterior_shape}).

An upper limit $U_i$ with symmetric uncertainty $\sigma_i$ contributes with
\begin{align}
    \ln\mathcal{L}^{\rm upper}_i
    &=\ln\Phi\!\left(\frac{U_i-t_i}{\sigma_i}\right),
    \label{Eq:measured-limit}
\end{align}
and a lower limit $L_i$ with
\begin{align}
    \ln\mathcal{L}^{\rm lower}_i
    &=\ln\Phi\!\left(\frac{t_i-L_i}{\sigma_i}\right).
\end{align}
These two expressions describe a threshold that is known with a Gaussian error $\sigma_i$, which is the case for the 11 limits measured with their own error~\cite{Davies:2025zbl,Zhu:2026auu}.
For the four limits of Ref.~\cite{Zhu:2026auu}, whose errors are asymmetric, we take $\sigma_i$ to be the upper error, the side on which a model is penalized.

The other eight one-sided constraints are published as bounds at a confidence level $c_i$.
Six of them enter through their published posteriors, Eq.~(\ref{Eq:posterior-term}), and the other two through the published bound.
For such a bound $\sigma_i$ is only a smoothing width, and the step is centered on an effective edge $U^{\rm eff}_i$, so that $\ln\mathcal{L}^{\rm upper}_i=\ln\Phi[(U^{\rm eff}_i-t_i)/\sigma_i]$.
We set $\sigma_i=U_i/(2n_i)$, where $n_i$ is the number of standard deviations whose central interval contains $c_i$, and solve for $U^{\rm eff}_i$ so that, with a flat prior on $0\leq\xHI\leq1$, a fraction $c_i$ of the probability lies below the published bound:
\begin{align}
    \int_0^{U_i}\mathcal{L}^{\rm upper}_i\,\mathrm{d}t
    &=c_i\int_0^1\mathcal{L}^{\rm upper}_i\,\mathrm{d}t.
    \label{Eq:bound-calibration}
\end{align}
We treat lower bounds in the same way, with $1-L_i$ in place of $U_i$.
We use this step for a bound published at $95\%$ or higher, here the $97.5\%$ bound of Ref.~\cite{2025ApJS..277...37U} at $z=5.7$.
For a bound at $68\%$, here that of Ref.~\cite{2022ApJ...927...36W}, the edge would have to lie beyond the bound, and we use instead a Gaussian centered on the physical boundary whose width is the distance to the bound,
\begin{align}
    \ln\mathcal{L}^{\rm upper}_i&=-\frac{t_i^2}{2U_i^2},
    \qquad
    \ln\mathcal{L}^{\rm lower}_i=-\frac{(1-t_i)^2}{2(1-L_i)^2}.
    \label{Eq:bound-68}
\end{align}
For the GRB of Ref.~\cite{Totani:2005ng} we use instead the $\Delta\chi^2$ of $\xHI$ published by the source,
\begin{align}
    \ln\mathcal{L}_i&=-\frac{1}{2}\,\Delta\chi^2(t_i),
    \label{Eq:delta-chi2-term}
\end{align}
with $\Delta\chi^2=0$, $0.99$, $3.84$, $6.63$ and $6.84$ at $\xHI=0$, $0.17$, $0.60$, $0.98$ and $1$, interpolated linearly.
Table~\ref{Tab:one_sided} lists the one-sided constraints and how each of them enters.
In App.~\ref{App:LimitWidth} we show that the choice of smoothing width moves the evidence ratios by $0.25$ or less.

\begin{table}[tbp]
\centering
\caption{\label{Tab:one_sided}
    One-sided constraints of the catalog and how they enter the likelihood (App.~\ref{App:LikelihoodTerms}). A measured limit is a threshold with the error $\sigma_i$ given by its source. For a bound at $95\%$ or higher, $\sigma_i$ is the smoothing width of the step, $U_i/(2n_i)$ for an upper bound and $(1-L_i)/(2n_i)$ for a lower one, and the last column is the solved edge of the step. For a bound at $68\%$, $\sigma_i$ is the width of the Gaussian centered on the physical boundary. The last six bounds enter through the posterior published by their source, Eq.~(\ref{Eq:posterior-term}), and need neither.
}
\begin{tabular*}{\columnwidth}{@{\extracolsep{\fill}}lcccc@{}}
\toprule
Ref. & $z$ & Limit & $\sigma_i$ & Edge \\
\midrule
\multicolumn{5}{@{}l}{\textit{Measured limits}} \\
\cite{Davies:2025zbl} & $4.875$ & $<0.060$ & $0.023$ & --- \\
 & $5.056$ & $<0.063$ & $0.017$ & --- \\
 & $5.272$ & $<0.055$ & $0.031$ & --- \\
 & $5.481$ & $<0.030$ & $0.048$ & --- \\
 & $5.654$ & $<0.095$ & $0.037$ & --- \\
 & $5.831$ & $<0.191$ & $0.056$ & --- \\
 & $6.043$ & $<0.199$ & $0.087$ & --- \\
\cite{Zhu:2026auu} & $5.2$ & $<0.36$ & $0.18$ & --- \\
 & $5.8$ & $<0.76$ & $0.11$ & --- \\
 & $6.7$ & $<0.74$ & $0.12$ & --- \\
 & $7.7$ & $<0.84$ & $0.10$ & --- \\
\midrule
\multicolumn{5}{@{}l}{\textit{Bound at $95\%$ or higher}} \\
\cite{2025ApJS..277...37U} & $5.7$ & $<0.05$ ($97.5\%$) & $0.011$ & $0.039$ \\
\midrule
\multicolumn{5}{@{}l}{\textit{Bound at $68\%$}} \\
\cite{2022ApJ...927...36W} & $6.93$ & $<0.33$ & $0.33$ & --- \\
\midrule
\multicolumn{5}{@{}l}{\textit{Bounds with a published posterior}} \\
\cite{Fausey:2024xwt} & $6.28$ & $<0.23$ ($3\sigma$) & --- & --- \\
\cite{2022MNRAS.517.3263B} & $6.7$ & $<0.44$ ($95\%$) & --- & --- \\
\cite{Mason:2019ixe} & $7.9$ & $>0.46$ ($95\%$) & --- & --- \\
\cite{Umeda:2025kwj} & $5.0$ & $<0.12$ ($68\%$) & --- & --- \\
 & $8.6$ & $>0.80$ ($68\%$) & --- & --- \\
 & $10.4$ & $>0.60$ ($68\%$) & --- & --- \\
\bottomrule
\end{tabular*}
\end{table}

\begin{table}[tbp]
\centering
\caption{\label{Tab:posterior_shape}
    Robustness of the model comparison to the shape of the likelihood terms of the detections, with CMB + $\xHI$. ``Skew'' and ``Split'' replace the ten published posteriors (App.~\ref{App:PosteriorShape}) by the skew normals and the split normals built from their published central values and errors: what the analysis would give had these sources published only summary numbers. ``Split (six)'' keeps the published posteriors and replaces the skew normals of the six detections without a published posterior by split normals (App.~\ref{App:LikelihoodTerms}). $\chi^2_{x_{\rm HI}}$ is at the best fit and $\Delta\chi^2=\chi^2_{\rm tot}-\chi^2_{{\rm tot},\,{\rm Free\,tanh}}$.
}
\begin{tabular*}{\columnwidth}{@{\extracolsep{\fill}}lcccc@{}}
\toprule
 & Baseline & Skew & Split & Split (six) \\
\midrule
\multicolumn{5}{@{}l}{\textit{$\chi^2_{x_{\rm HI}}$}} \\
Free tanh & $36.03$ & $35.66$ & $35.16$ & $35.97$ \\
Fixed tanh & $41.95$ & $43.89$ & $41.88$ & $41.03$ \\
Weibull & $35.54$ & $35.84$ & $35.39$ & $36.77$ \\
Double tanh & $35.89$ & $35.42$ & $35.09$ & $35.77$ \\
\midrule
\multicolumn{5}{@{}l}{\textit{$\Delta\chi^2$ against Free tanh}} \\
Fixed tanh & $+7.00$ & $+8.96$ & $+7.77$ & $+6.06$ \\
Weibull & $-0.51$ & $-1.52$ & $-1.36$ & $-1.50$ \\
Double tanh & $-2.67$ & $-2.62$ & $-2.56$ & $-2.73$ \\
\midrule
\multicolumn{5}{@{}l}{\textit{$\ln(\mathcal{Z}/\mathcal{Z}_{\rm Free\,tanh})$}} \\
Fixed tanh & $-1.19$ & $-2.12$ & $-1.57$ & $-0.76$ \\
Weibull & $+0.19$ & $+0.70$ & $+0.62$ & $+0.80$ \\
Double tanh & $+0.06$ & $-0.01$ & $-0.01$ & $+0.12$ \\
\bottomrule
\end{tabular*}
\end{table}

\subsection{Redshift windows} \label{App:RedshiftWindows}

Each constraint is compared with the model averaged over the redshifts from which it comes, $t_i=\int w_i(z)\,\xHI(z)\,\mathrm{d}z$ (Sec.~\ref{Sec:DirectMeasurementsLikelihood}). We store each window as a list of redshifts $z_k$ and weights $w_{ik}$ that sum to one, so that $t_i=\sum_k w_{ik}\,\xHI(z_k)$, and the likelihood requests the model at the 940 redshifts of all the windows. For the volume-weighted rows we apply the mass-to-volume correction of App.~\ref{App:MassVsVolume} at each $z_k$, before the average.

A source that fits one $\xHI$ to objects at redshifts $z_j$ measures, to first order in the variation of the history across them, the average $\sum_j F_j\,\xHI(z_j)/\sum_j F_j$, where $F_j=-\partial^2\ell_j/\partial\xHI^2$ is the information carried by object $j$, whose log-likelihood is $\ell_j$. About the mean redshift $z_{\rm eff}=\sum_j F_j\,z_j/\sum_j F_j$, at which the linear term vanishes, i.e.\ the usual pivot redshift, a window average is
\begin{align}
    t_i=\xHI(z_{\rm eff})+\tfrac{1}{2}\,\xHI''(z_{\rm eff})\,\sigma_z^2+\dots,
    \label{Eq:window-expansion}
\end{align}
where $\sigma_z^2$ is the variance of the window. Compared with the model at the quoted redshift $z_{\rm q}$, a window changes the prediction in two ways. It moves the comparison to $z_{\rm eff}$ where $z_{\rm q}$ is not the mean of the window (placement), and it adds the curvature term, which is large for windows that are wide compared with the redshift range over which the history bends, near the midpoint of reionization and where $\xHI$ approaches one.

The $F_j$ are not published, and our windows stand in for them. For the two GRBs the damping-wing kernel is close to exact: the damping wing responds linearly to the neutral column along the line of sight, so the kernel is the response of the measurement itself. For samples of galaxies or quasars we give every object the same weight. This is a first-order default: for the equivalent-width and luminosity-function methods the bright, high signal-to-noise objects and the deep limits carry most of the information, and $F_j$ also depends on $\xHI$, because the Ly$\alpha$ transmission is not linear in it.

\begin{figure}[tbp]
    \centering
    \includegraphics[width=\columnwidth]{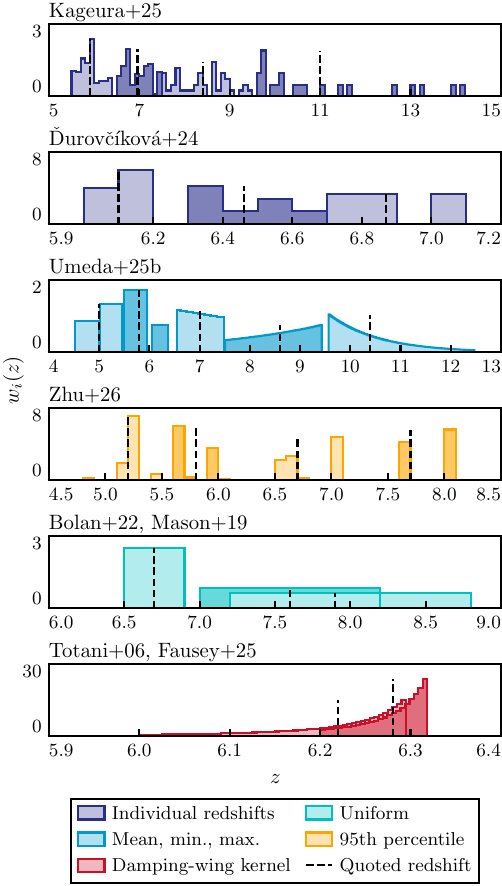}
    \caption{\label{Fig:redshift_windows}
        Redshift windows $w_i(z)$ of the 21 constraints that average over a range of redshifts (Table~\ref{Tab:windows}), normalized to unit area. The color shows how each window is built: from the redshifts of the individual galaxies or quasars, binned in $\Delta z=0.1$; from the number of galaxies and their mean, minimum and maximum redshift; from the damping-wing kernel of the GRBs; from the detections that set a 95th percentile, binned in $\Delta z=0.1$; or uniform over the redshift range of the source. Successive windows of a source alternate between two tints. Dashed lines mark the quoted redshifts, at which the constraints are drawn in the other figures.
    }
\end{figure}

For 18 constraints $w_i$ is the distribution of the redshifts of the galaxies or quasars used by the source, reconstructed from the published information for stacks, weighted toward the galaxies near the reconstructed percentile~\cite{Zhu:2026auu}, or the damping-wing kernel of the two GRBs~\cite{Totani:2005ng,Fausey:2024xwt}; for 3 it is uniform over the redshift range of the source; for the other 15, from narrow-band filters, single quasars and the mean redshifts of the dark-pixel bins, it is the quoted redshift.
We use three kinds of windows, depending on what each source publishes (Table~\ref{Tab:windows} and Fig.~\ref{Fig:redshift_windows}). A point window is the model at the quoted redshift. We use it for the two quasars of Greig+22~\cite{Greig:2021hpl}; for the narrow-band luminosity functions of Umeda+25a~\cite{2025ApJS..277...37U} and Wold+22~\cite{2022ApJ...927...36W}, whose filters span less than $0.2$ in redshift; for Whitler+20~\cite{Whitler:2019nul}, which gives no redshift range; and for the dark-pixel bins of Davies+25~\cite{Davies:2025zbl}, at the mean redshift of the pixels of each bin. A uniform window gives the same weight to every redshift between two limits, sampled at midpoints at most $0.02$ apart. We use it when the source gives only its redshift range~\cite{2022MNRAS.517.3263B,Mason:2019ixe}. A tabulated window lists the redshifts and weights explicitly. We build it from the most detailed information that the source gives, in four ways:

\begin{itemize}
    \item \textit{Individual redshifts}. Kageura+25~\cite{2025ApJS..278...33K} and \v{D}urov\v{c}\'{\i}kov\'a+24~\cite{Durovcikova:2024nzi} list the redshift of every galaxy or quasar of each bin: $159$, $128$, $42$ and $21$ galaxies, and $5$, $7$ and $6$ quasars. Each object is a node of equal weight, and the quoted redshift is their mean.
    \item 
    \textit{Percentile weights}. The four upper limits of Zhu+26~\cite{Zhu:2026auu} come from the 95th percentile of the effective Ly$\alpha$ escape fraction of the detections in each bin. Zhu+26 use one detection per galaxy, taking the grating detection when available and the PRISM detection otherwise. Their Fig.~2b) shows $106$ detections across the two observing modes, and their percentiles use $86$ distinct galaxies. The figure lacks galaxy identifiers, so we cannot reliably match the grating and PRISM detections of the same galaxy. We approximate the redshift windows by resampling the plotted detections extracted from the vector figure within each bin. In each resampling we give the two detections that bracket the 95th percentile their interpolation weights. See Figure~\ref{Fig:redshift_windows}. The reconstructed percentile agrees with the published value to the quoted precision in the highest bin and differs by $0.01$--$0.08$ in the lower three bins.
    \item \textit{Summary numbers}. For the stacks of Umeda+25b~\cite{Umeda:2025kwj} only the number of galaxies and their mean, minimum and maximum redshifts are published. The stacks at $z=5.0$ and $5.8$ each join two sub-stacks, which we enter as two uniform steps weighted by their numbers of galaxies. For the stacks at $z=7.0$, $8.6$ and $10.4$ we use the maximum-entropy density between the minimum and the maximum redshift with the published mean, an exponential in $z$. These two shapes are reconstructions from the published numbers, not distributions given by the source.
    \item \textit{Damping-wing kernels}. For the GRB of Totani+06~\cite{Totani:2005ng} the neutral gas lies in a slab between $z=6.0$ and $6.295$. We weight each redshift by its contribution to the damping-wing optical depth at the observed wavelength of $8970\,\text{\AA}$, which is proportional to $x^{9/2}/(1-x)^2$ with $x=(1+z)/(1+z_{\rm obs})$ and $1+z_{\rm obs}=8970\,\text{\AA}/1215.67\,\text{\AA}$~\cite{Miralda-Escude:1997ham}. The mean redshift of this window is $6.22$. The bound of Fausey+25~\cite{Fausey:2024xwt} that we use comes from a model with an ionized bubble of free radius around the host galaxy, which has no slab edges; the fit of the same source in redshift shells gives the same bound for the shell $6.2\leq z\leq6.3186$. We use the kernel of this shell at the same observed wavelength. Its mean redshift is $6.28$; observed wavelengths between $8925$ and $9600\,\text{\AA}$ would give $6.26$ to $6.29$.
\end{itemize}

Some of these choices cannot be checked against the sources: whether Kageura+25~\cite{2025ApJS..278...33K} evaluates its model at the redshift of each galaxy or at one redshift per bin; the shapes of the stacks of Umeda+25b~\cite{Umeda:2025kwj} beyond their mean, minimum and maximum; which plotted PRISM detections in Zhu+26~\cite{Zhu:2026auu} are excluded from the percentile calculation because the same galaxies have grating detections; and the observed wavelengths that dominate the two GRB constraints.

All the results of Secs.~\ref{Sec:ExampleCases} and~\ref{Sec:ModelComparison} use these windows. In Table~\ref{Tab:catalogue_variants} we compare them with every constraint evaluated at its quoted redshift and with every constraint evaluated at the mean redshift of its window, as a point, which separates the two terms of Eq.~(\ref{Eq:window-expansion}).   Here and in the other tests of this appendix and of App.~\ref{App:kSZCalibration}, we importance-reweight the stored posteriors with the ratio of the likelihoods and re-optimize the best fits; for the windows the effective sample size stays above $75\%$ of that of the sampled posterior. With CMB + $\xHI$, the double tanh has $\Delta\chi^2=-2.76$ ($0.79\sigma$) against the free-width tanh at the quoted redshifts, $-2.77$ ($0.79\sigma$) at the window means and $-2.67$ ($0.76\sigma$) with the windows, and $\ln(\mathcal{Z}/\mathcal{Z}_{\rm Free\,tanh})=+0.03$, $+0.08$ and $+0.06$. The placement changes the comparison little, because the window means are close to the quoted redshifts: the largest differences, $0.15$ and $0.12$ for the bins of Zhu+26~\cite{Zhu:2026auu} at $z=7.7$ and $6.7$, move the predictions of the two best fits by similar amounts. The curvature works against the double tanh. It comes from the wide windows at $7.5\lesssim z\lesssim8.6$~\cite{2025ApJS..278...33K,Umeda:2025kwj,2022MNRAS.517.3263B,Mason:2019ixe}, where both best fits bend toward $\xHI=1$ and the curvature term reaches $-0.05$. The widest window, the bin of Kageura+25~\cite{2025ApJS..278...33K} at $z=11.0$ with $\sigma_z=1.46$, has almost no curvature term, because both histories are flat at $\xHI\simeq1$ there. With the kSZ amplitude the double tanh has $\Delta\chi^2=-2.72$, $-2.74$ and $-2.62$ and $\ln(\mathcal{Z}/\mathcal{Z}_{\rm Free\,tanh})=-0.40$, $-0.36$ and $-0.37$, respectively. The evidence of the Weibull history depends more on the windows: with CMB + $\xHI$ it has $\ln(\mathcal{Z}/\mathcal{Z}_{\rm Free\,tanh})=-0.33$ at the quoted redshifts, $-0.15$ at the window means and $+0.19$ with the windows. The posterior medians move by $0.29\sigma$ or less.

To test the equal weights, we keep in the windows of Kageura+25~\cite{2025ApJS..278...33K} only the galaxies that carry most of the information, those with a detected Ly$\alpha$ line or a $3\sigma$ limit below $25\,\text{\AA}$ on its equivalent width ($40$, $50$, $20$ and $15$ of the $159$, $128$, $42$ and $21$ galaxies). The mean redshifts of the three lower bins move down by $0.04$ to $0.09$, and that of the $z=11.0$ bin up by $0.45$, because the deepest limits belong to the most distant galaxies. The comparison changes little: the double tanh has $\Delta\chi^2=-2.62$ and $\ln(\mathcal{Z}/\mathcal{Z}_{\rm Free\,tanh})=+0.03$.

\begin{table}[tbp]
\centering
\caption{\label{Tab:windows}
    Redshift windows of the constraints that are not evaluated at a single redshift (App.~\ref{App:RedshiftWindows}): the kind of window, its range, its mean $z_{\rm eff}$ and its standard deviation $\sigma_z$. For Zhu+26~\cite{Zhu:2026auu} the window is made of the detections that bracket the 95th percentile of the escape fraction (95th pct.). The other 15 constraints~\cite{Greig:2021hpl,2025ApJS..277...37U,2022ApJ...927...36W,Whitler:2019nul,Davies:2025zbl} are evaluated at their quoted redshift.
}
\begin{tabular*}{\columnwidth}{@{\extracolsep{\fill}}lccccc@{}}
\toprule
Ref. & $z$ & Window & Range & $z_{\rm eff}$ & $\sigma_z$ \\
\midrule
\cite{Totani:2005ng} & $6.22$ & kernel & $6.00$--$6.30$ & $6.22$ & $0.07$ \\
\cite{Fausey:2024xwt} & $6.28$ & kernel & $6.20$--$6.32$ & $6.28$ & $0.03$ \\
\cite{Durovcikova:2024nzi} & $6.10$ & 5 quasars & $6.03$--$6.15$ & $6.10$ & $0.04$ \\
 & $6.46$ & 7 quasars & $6.30$--$6.69$ & $6.46$ & $0.14$ \\
 & $6.87$ & 6 quasars & $6.72$--$7.09$ & $6.87$ & $0.13$ \\
\cite{Umeda:2025kwj} & $5.0$ & 2 steps & $4.51$--$5.45$ & $5.03$ & $0.27$ \\
 & $5.8$ & 2 steps & $5.50$--$6.37$ & $5.84$ & $0.24$ \\
 & $7.0$ & max.\ entropy & $6.55$--$7.48$ & $7.00$ & $0.27$ \\
 & $8.6$ & max.\ entropy & $7.51$--$9.43$ & $8.60$ & $0.55$ \\
 & $10.4$ & max.\ entropy & $9.57$--$12.47$ & $10.40$ & $0.69$ \\
\cite{2025ApJS..278...33K} & $5.90$ & 159 galaxies & $5.50$--$6.39$ & $5.90$ & $0.22$ \\
 & $6.96$ & 128 galaxies & $6.54$--$7.49$ & $6.96$ & $0.29$ \\
 & $8.41$ & 42 galaxies & $7.51$--$9.43$ & $8.41$ & $0.54$ \\
 & $11.00$ & 21 galaxies & $9.62$--$14.18$ & $11.00$ & $1.46$ \\
\cite{2022MNRAS.517.3263B} & $6.7$ & uniform & $6.5$--$6.9$ & $6.70$ & $0.12$ \\
 & $7.6$ & uniform & $7.0$--$8.2$ & $7.60$ & $0.35$ \\
\cite{Mason:2019ixe} & $7.9$ & uniform & $7.2$--$8.8$ & $8.00$ & $0.46$ \\
\cite{Zhu:2026auu} & $5.2$ & 95th pct. & $4.82$--$5.40$ & $5.23$ & $0.08$ \\
 & $5.8$ & 95th pct. & $5.60$--$6.02$ & $5.77$ & $0.17$ \\
 & $6.7$ & 95th pct. & $6.56$--$7.14$ & $6.82$ & $0.19$ \\
 & $7.7$ & 95th pct. & $7.51$--$8.28$ & $7.85$ & $0.20$ \\
\bottomrule
\end{tabular*}
\end{table}

\begin{table}[tbp]
\centering
\caption{\label{Tab:catalogue_variants}
    Robustness of the model comparison to the redshift placement of the $\xHI$ constraints, with CMB + $\xHI$ (App.~\ref{App:RedshiftWindows}). A constraint built from objects spread in redshift measures the history averaged over them. ``Window'' (the baseline) evaluates each constraint as that average over its redshift window; ``Quoted $z$'' evaluates it at the redshift quoted by its source; ``Mean $z$'' evaluates it at the mean redshift $z_{\rm eff}$ of its window, which keeps the shift of the mean but drops the curvature of the history across the window. $\chi^2_{x_{\rm HI}}$ is at the best fit and $\Delta\chi^2=\chi^2_{\rm tot}-\chi^2_{{\rm tot},\,{\rm Free\,tanh}}$.
}

\begin{tabular*}{\columnwidth}{@{\extracolsep{\fill}}lccc@{}}
\toprule
 & Window & Quoted $z$ & Mean $z$ \\
\midrule
\multicolumn{4}{@{}l}{\textit{$\chi^2_{x_{\rm HI}}$}} \\
Free tanh & $36.03$ & $34.94$ & $35.52$ \\
Fixed tanh & $41.95$ & $40.96$ & $41.96$ \\
Weibull & $35.54$ & $35.08$ & $35.18$ \\
Double tanh & $35.89$ & $34.89$ & $35.19$ \\
\midrule
\multicolumn{4}{@{}l}{\textit{$\Delta\chi^2$ against Free tanh}} \\
Fixed tanh & $+7.00$ & $+6.64$ & $+7.42$ \\
Weibull & $-0.51$ & $-0.11$ & $-0.44$ \\
Double tanh & $-2.67$ & $-2.76$ & $-2.77$ \\
\midrule
\multicolumn{4}{@{}l}{\textit{$\ln(\mathcal{Z}/\mathcal{Z}_{\rm Free\,tanh})$}} \\
Fixed tanh & $-1.19$ & $-1.04$ & $-1.41$ \\
Weibull & $+0.19$ & $-0.33$ & $-0.15$ \\
Double tanh & $+0.06$ & $+0.03$ & $+0.08$ \\
\bottomrule
\end{tabular*}
\end{table}

\subsection{Fiducial conversion between $\xe$ and $\xHI$} \label{App:XeToXHI}

Ignoring metals and molecular hydrogen, the free-electron fraction is schematically
\begin{align}
    \xe(z)&=1-\xHI(z)
    +\fHe\left[x_{\rm HeII}(z)+2x_{\rm HeIII}(z)\right],
\end{align}
where $x_{\rm HeII}$ and $x_{\rm HeIII}$ are the fractions of singly and doubly ionized helium.
The conversion is not completely model independent, because the hydrogen and helium contributions are degenerate.
We adopt the following model.
The first ionization of helium tracks exactly the first ionization of hydrogen.
We model the second ionization, HeII $\rightarrow$ HeIII, as an additional tanh with support $0\leq z\leq5.5$, centered at $z_{\rm He}=3.5$ with width $\Delta z_{\rm He}=0.4$.
The inverse relation is then
\begin{align}
    \xHI(z)&=1-
    \frac{
    \xe(z)-
    \dfrac{\fHe}{2}
    \left[1+\tanh\!\left(\dfrac{z_{\rm He}-z}{\Delta z_{\rm He}}\right)\right]
    }{1+\fHe}.
    \label{Eq:bullet-xhi-conversion}
\end{align}
For $z\gtrsim5$ the doubly ionized helium correction is negligible, so results based on astrophysical $\xHI$ constraints are insensitive to the second ionization of helium.
The $\xHI$ obtained in this way is the mass-weighted neutral fraction $1-Q_M$.
We next describe the correction to the volume-weighted fraction.

\subsection{Conversion between $Q_M$ and $Q_V$} \label{App:MassVsVolume}
\begin{figure}[htbp]
    \centering
    \includegraphics[width=\columnwidth]{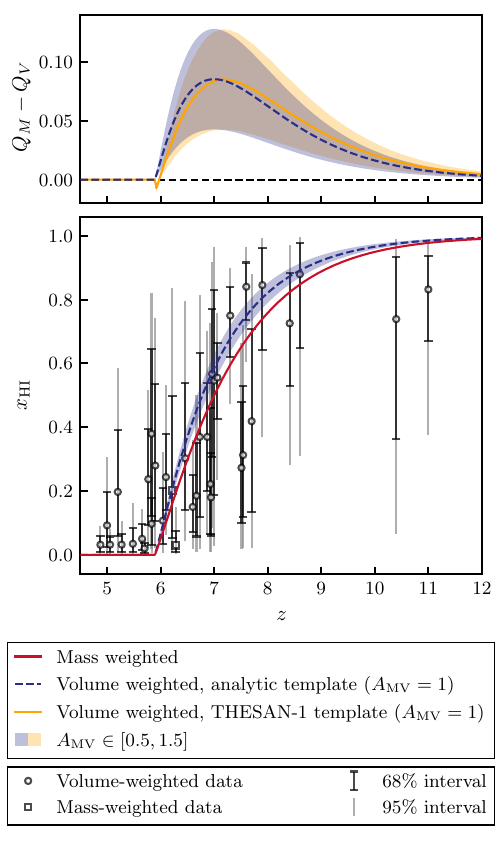}
    \caption{\textit{Upper panel:} $Q_M-Q_V$ as a function of redshift for a toy Weibull history ($z_{\rm mid}=7$, $\Delta z_{90}=4$ and $A_z=3$; Sec.~\ref{Sec:WeibullHistory}), with the THESAN-1 template and with our analytic approximation of it. The bands span $0.5\leq A_{\rm MV}\leq1.5$.
    \textit{Lower panel:} The mass-weighted neutral hydrogen fraction of the same history and its volume-weighted counterpart with the analytic template, compared with the catalog. Every constraint is shown through the median and the $68\%$ and $95\%$ intervals of its likelihood term; squares mark the two mass-weighted constraints.}
    \label{fig:weibull_toy_Q_M_Q_V}
\end{figure}

The CMB polarization generated by reionization measures free electrons, so it is the mass weighted ionized hydrogen fraction $Q_M(z)$ that determines  the $EE$ spectrum, while most catalog rows are volume-weighted fractions $Q_V(z)$ (Sec.~\ref{Sec:DirectMeasurementsLikelihood}). Reionization in realistic models is inside-out from overdense regions, so $Q_M>Q_V$ at fixed $z$, i.e.\ $\xHI^{M}<\xHI^{V}$.
We keep $Q_M$ as the fundamental history and, for the rows flagged as volume weighted, predict
\begin{align}
    Q_V&=Q_M+A_{\rm MV}\,f(Q_M), \qquad \xHI=1-Q_V,
    \label{Eq:bullet-volume-correction}
\end{align}
where $f(Q_M)\equiv Q_V-Q_M$ is a template of the ionization stage. We use the parabola $f(Q_M)=-4\,\Delta Q\,Q_M(1-Q_M)$ with $\Delta Q=0.0855$, the largest $Q_M-Q_V$ of the THESAN-1 history~\cite{Kannan:2021xoz} (reached there at $Q_M=0.44$). The parabola vanishes at $Q_M=0$ and $1$ and is strictly negative in between, reaching $-\Delta Q$ at $Q_M=0.5$, so $Q_V\leq Q_M$ everywhere (Fig.~\ref{fig:weibull_toy_Q_M_Q_V}). In THESAN-1, $Q_M-Q_V$ itself changes sign at the end of reionization: above $Q_M\simeq0.965$, $Q_V$ exceeds $Q_M$, by at most $0.007$, which gives the small dip below zero of the THESAN-1 curve near $z\simeq5.9$ in Fig.~\ref{fig:weibull_toy_Q_M_Q_V}; the parabola neglects it.
We fix the amplitude to its nominal value $A_{\rm MV}=1$. To test this choice, we marginalize over $A_{\rm MV}$ with a Gaussian prior of mean $1$ and width $0.5$, truncated to $A_{\rm MV}>0$, so that the bands of Fig.~\ref{fig:weibull_toy_Q_M_Q_V} span its $\pm1\sigma$ range. The effective sample size stays above $90\%$ of that of the sampled posterior. The evidence ratios of Table~\ref{Tab:model_comparison_chisq} change by at most $0.11$, the pairwise $\Delta\chi^2$ by at most $0.06$, and the posteriors of Sec.~\ref{Sec:ExampleCases} by at most $0.2\sigma$. The data barely constrain the amplitude: its posterior median lies between $0.93$ and $1.14$ for the four models, with a $68\%$ range close to that of the prior. \texttt{AstroXHI} can also sample it, as the parameter $A_{\rm MV}$.

\subsection{Smoothing width of the one-sided limits} \label{App:LimitWidth}
One bound enters as the soft step of App.~\ref{App:LikelihoodTerms}: that of Ref.~\cite{2025ApJS..277...37U} at $z=5.7$, $\xHI<0.05$ at $97.5\%$ (Table~\ref{Tab:one_sided}); the other bounds published at $95\%$ or higher~\cite{Fausey:2024xwt,2022MNRAS.517.3263B,Mason:2019ixe} enter through their published posteriors. The smoothing width of the step is $\sigma_i=U_i/(f_\sigma\,n_i)$ with $f_\sigma=2$.
We solve for the edge $U^{\rm eff}_i$ again for every $f_\sigma$, so that $f_\sigma$ only sets how flat the likelihood is inside the bound.
The bound of Ref.~\cite{2022ApJ...927...36W}, at $68\%$, has no smoothing width; we use instead a Gaussian that gives $\Delta\chi^2=1$ on the bound (App.~\ref{App:LikelihoodTerms}).

We test $f_\sigma=1.5$ (a wider roll-off, less flat inside the bound) and $f_\sigma=3$ (a sharper step). The effective sample size stays above $95\%$ of the baseline one in every case.
The best fits predict $\xHI\leq0.03$ at $z=5.7$, inside the bound, where a sharper step is flatter. With CMB + $\xHI$, going from $f_\sigma=1.5$ to $f_\sigma=3$ lowers $\chi^2_{\rm tot}$ by $0.9$ for the free-width tanh, by $0.7$ for the double tanh, by $0.18$ for the Weibull and by $0.06$ for the fixed-width tanh. Against the free-width tanh, the double tanh has $\Delta\chi^2=-2.79$, $-2.67$ and $-2.55$ and $\ln(\mathcal{Z}/\mathcal{Z}_{\rm Free\,tanh})=+0.09$, $+0.06$ and $+0.04$ for $f_\sigma=1.5$, $2$ and $3$, and the Weibull history $\Delta\chi^2=-0.94$, $-0.51$ and $-0.18$ and $\ln(\mathcal{Z}/\mathcal{Z}_{\rm Free\,tanh})=+0.43$, $+0.19$ and $+0.02$.
The fixed-width tanh has $\ln(\mathcal{Z}/\mathcal{Z}_{\rm Free\,tanh})=-0.95$, $-1.19$ and $-1.36$ for $f_\sigma=1.5$, $2$ and $3$. Its fit is worse than that of the free-width tanh in the three cases, $\Delta\chi^2=+6.5$, $+7.0$ and $+7.4$.
Posterior medians move by $0.14\sigma$ or less. The largest shifts are in the widths of the main transition, $\Delta z=0.80$, $0.82$ and $0.84$ for the free-width tanh and $\Delta z_{\rm re}=0.71$, $0.73$ and $0.74$ for the double tanh, with $f_\sigma=1.5$, $2$ and $3$, respectively. With the kSZ amplitude (Table~\ref{Tab:limit_width}) the evidence ratios change by at most $0.23$ from their baseline values, with $\ln(\mathcal{Z}/\mathcal{Z}_{\rm Free\,tanh})=-0.34$, $-0.37$ and $-0.39$ for the double tanh at the three widths.

\begin{table}[tbp]
\centering
\caption{\label{Tab:limit_width}
    Robustness of the model comparison to the smoothing of the one bound that enters as a soft step, $\xHI<0.05$ at $97.5\%$ at $z=5.7$~\cite{2025ApJS..277...37U}, with CMB + $\xHI$ + kSZ (App.~\ref{App:LimitWidth}). A bound published at a confidence level does not say how fast the probability falls beyond it. The width $\sigma_i=U_i/(f_\sigma\,n_i)$ sets that fall-off: a larger $f_\sigma$ gives a sharper step, flatter inside the bound. $f_\sigma=2$ is the baseline. $\chi^2_{x_{\rm HI}}$ is at the best fit.
}
\setlength{\tabcolsep}{2pt}
\begin{tabular*}{\columnwidth}{@{\extracolsep{\fill}}lcccccc@{}}
\toprule
 & \multicolumn{3}{c}{$\chi^2_{x_{\rm HI}}$} & \multicolumn{3}{c}{$\ln(\mathcal{Z}/\mathcal{Z}_{\rm Free\,tanh})$} \\
$f_\sigma$ & $1.5$ & $2$ & $3$ & $1.5$ & $2$ & $3$ \\
\midrule
Free tanh & $36.6$ & $36.0$ & $35.7$ & $0$ & $0$ & $0$ \\
Fixed tanh & $42.0$ & $42.0$ & $42.0$ & $-0.59$ & $-0.81$ & $-0.96$ \\
Weibull & $35.7$ & $35.6$ & $35.6$ & $-0.19$ & $-0.41$ & $-0.57$ \\
Double tanh & $36.4$ & $36.0$ & $35.8$ & $-0.34$ & $-0.37$ & $-0.39$ \\
\bottomrule
\end{tabular*}
\end{table}

For every width the fixed-width tanh keeps the worst fit, with $\Delta\chi^2$ between $+6.5$ and $+7.4$ for CMB + $\xHI$, and the evidence ratios among the three models with a free width stay below $0.6$ in absolute value, so the smoothing width of the bound does not change the conclusions of Sec.~\ref{Sec:ModelComparison}.

\subsection{Published posteriors, skew normals and split normals} \label{App:PosteriorShape}

Sixteen constraints enter through the posterior of $\xHI$ published by their source, and the six detections without one enter as skew normals built from three published numbers (App.~\ref{App:LikelihoodTerms}). Here we test the skew normal on the ten detections that have both a published posterior and a central value with two errors. For each of them we build the term that we would use without the posterior, and compare it with the posterior itself. We use each source's convention to build the skew normal of Eq.~(\ref{Eq:skew-normal}) and the split normal used for comparison. We use the mode and the $68\%$ highest-density interval for Refs.~\cite{2025ApJS..278...33K,Umeda:2025kwj}, and the median and the 16th and 84th percentiles for Refs.~\cite{Whitler:2019nul,2022MNRAS.517.3263B}. We infer the same median and percentile convention for Ref.~\cite{Greig:2021hpl} from its plotted distributions.

\begin{figure}[tbp]
    \centering
    \includegraphics[width=\columnwidth]{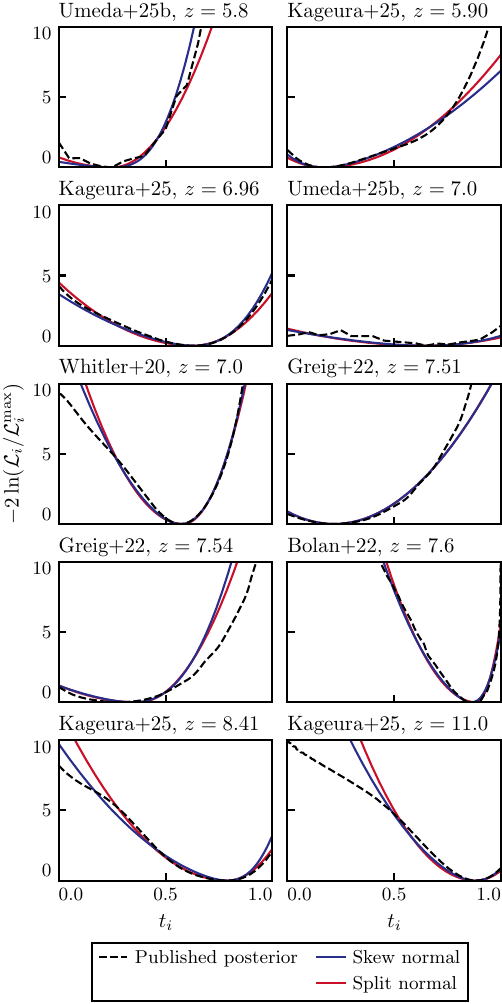}
    \caption{\label{Fig:posterior_shape}
        Test of the skew normal that we use for the six detections without a published posterior (App.~\ref{App:LikelihoodTerms}), on the ten detections that have both a published posterior and a published central value with errors. For these ten, \texttt{AstroXHI} uses the published posterior (dashed). The skew normal and the split normal are the terms we would build from the published central value and errors alone. All terms are shown as a function of the model prediction $t_i$, relative to their maximum. Each panel is headed by its source (Umeda+25b~\cite{Umeda:2025kwj}, Kageura+25~\cite{2025ApJS..278...33K}, Whitler+20~\cite{Whitler:2019nul}, Greig+22~\cite{Greig:2021hpl}, Bolan+22~\cite{2022MNRAS.517.3263B}) and quoted redshift.
    }
\end{figure}

Figure~\ref{Fig:posterior_shape} compares the three terms. The skew normal follows the published posterior: where the posterior is within $\Delta\chi^2=4$ of its peak, the two differ by at most $1.4$ for nine of the ten detections, and by less than $0.75$ for seven of them. The exception is the quasar J1342 of Ref.~\cite{Greig:2021hpl}, where they differ by up to $3.2$, because its quoted upper error, $0.18$, is narrower than that of its drawn posterior, $0.22$ (App.~\ref{App:LikelihoodTerms}). The split normal is as close, within $1.1$, and within $2.6$ for J1342. The terms differ more in the tails. The posteriors from the Ly$\alpha$ equivalent widths that peak at $\xHI>0.5$~\cite{Whitler:2019nul,2022MNRAS.517.3263B,2025ApJS..278...33K} fall more slowly toward $\xHI=0$ than either shape, and the skew normal is the closer of the two: for the bin of Ref.~\cite{2025ApJS..278...33K} at $z=11.0$, the term at $\xHI=0.2$ is $\Delta\chi^2=7.9$ for the published posterior, $13.1$ for the skew normal and $16.1$ for the split normal. Others fall faster: the posteriors of Refs.~\cite{Greig:2021hpl,2022MNRAS.517.3263B} vanish at $\xHI=1$, where the shapes built from their numbers give $\Delta\chi^2=5$ to $23$. For Ref.~\cite{2022MNRAS.517.3263B} this is expected from the framework of Ref.~\cite{Mason:2019ixe}, which it uses: the likelihood at $\xHI=1$ is that of no Ly$\alpha$ flux at all, which the detected lines exclude. The curves of Ref.~\cite{Greig:2021hpl} instead decline smoothly from their peaks and fall below $1\%$ of them above $\xHI\simeq0.85$ and $0.91$. What matters for the results is the range of $\xHI$ that the models predict for each constraint. Over the union of the $95\%$ ranges predicted by the four models of Sec.~\ref{Sec:ExampleCases} with CMB + $\xHI$, the skew normals differ from the published posteriors by at most $1.5$ and the split normals by at most $2.2$, in both cases for Ref.~\cite{Whitler:2019nul}, except for the two quasars of Ref.~\cite{Greig:2021hpl}: both shapes are lower than the posterior by up to $2.5$ for J1007, and higher by up to $6.3$ (skew normal) and $4.3$ (split normal) for J1342.

We then repeat the comparison of Sec.~\ref{Sec:ModelComparison} with the skew normals, and again with the split normals, in place of the ten published posteriors, leaving the other 26 constraints unchanged (Table~\ref{Tab:posterior_shape}). The effective sample size stays above $90\%$ of that of the sampled posterior. With CMB + $\xHI$, the comparison between the double tanh and the free-width tanh changes little. The double tanh has $\Delta\chi^2=-2.67$ ($0.76\sigma$) with the published posteriors, $-2.62$ ($0.75\sigma$) with the skew normals and $-2.56$ ($0.73\sigma$) with the split normals, and $\ln(\mathcal{Z}/\mathcal{Z}_{\rm Free\,tanh})=+0.06$, $-0.01$ and $-0.01$. With the kSZ amplitude it has $\Delta\chi^2=-2.62$, $-4.05$ and $-4.23$ and $\ln(\mathcal{Z}/\mathcal{Z}_{\rm Free\,tanh})=-0.37$, $-0.42$ and $-0.43$. The other two models move more. The Weibull history has $\Delta\chi^2=-0.51$, $-1.52$ and $-1.36$ and $\ln(\mathcal{Z}/\mathcal{Z}_{\rm Free\,tanh})=+0.19$, $+0.70$ and $+0.62$, and its best fit becomes asymmetric, $A_z\simeq2.8$ instead of $1$; the fixed-width tanh has $\Delta\chi^2=+7.00$, $+8.96$ and $+7.77$ and $\ln(\mathcal{Z}/\mathcal{Z}_{\rm Free\,tanh})=-1.19$, $-2.12$ and $-1.57$. The posterior medians move by $0.43\sigma$ or less. The conclusions of Sec.~\ref{Sec:ModelComparison} are the same in the three cases: the fixed-width tanh has the worst fit and the lowest evidence, the double tanh the best fit and the Weibull history the highest evidence, and the evidence ratios among the other three models stay below $0.8$ in absolute value (below $0.2$ with the published posteriors).

The last column of Table~\ref{Tab:posterior_shape} is the second check of App.~\ref{App:LikelihoodTerms}: the baseline with split normals instead of skew normals for the six detections that have no published posterior~\cite{2025ApJS..277...37U,Durovcikova:2024nzi}.

We conclude that the skew normal built from the published numbers is an adequate description of a detection whose posterior is not published: it follows the published posteriors over the values that the models predict, except where the published numbers disagree with the drawn posterior, as for J1342, and using it for all ten detections changes none of the conclusions. What three numbers cannot fix is the tails, which is why the evidence ratios of the Weibull history and of the fixed-width tanh move by up to $0.51$ and $0.94$.

\subsection{Using the published constraints at face value} \label{App:FaceValue}

The published values of $\xHI$ rest on models that each source holds fixed: the intrinsic population of Ly$\alpha$ emitters and its equivalent-width distribution, the transmission of Ly$\alpha$ through the IGM and the sizes of ionized bubbles, often in a single reionization scenario, and simulation-based calibrations. The quoted errors are generally statistical given those models. We do not divide out the assumptions that shape some of the published posteriors: the reionization morphology assumed by Ref.~\cite{Greig:2021hpl} (other morphologies shift $\xHI$ by about $\pm0.05$, according to its authors), the coarse grid of $\xHI$ values of Ref.~\cite{Durovcikova:2024nzi}, and the bound on the radius of the ionized bubble of Ref.~\cite{Fausey:2024xwt}. Where the same data have been analyzed under different assumptions, the results typically differ by $0.05$--$0.15$, comparable to the quoted errors: for the quasar J1007, Refs.~\cite{Greig:2021hpl,2020ApJ...897L..14Y}, which reconstruct its intrinsic emission in different ways, give $0.27$ and $0.39$; Refs.~\cite{2024ApJ...975..208T,2025ApJS..278...33K}, which use largely the same galaxies, differ by $0.15$ at $z\simeq7$, partly because they quote a median and a mode; and the $95\%$ bound of Ref.~\cite{Totani:2005ng} ranges from $0.32$ to $1.36$ over the alternative fits of that work. The model dependence is smallest near $\xHI=0$, where different analyses of the same luminosity functions agree~\cite{2025ApJS..277...37U,2021ApJ...923..229G}, and the dark-pixel bounds~\cite{Davies:2025zbl} do not depend on a model of the IGM.
They do depend on two analysis choices: the pixel scale changes the limits of the two highest-redshift bins, from $0.36$ and $0.44$ to $0.12$ and $0.05$, and each bin quotes the combination of forests that gives the lowest limit, which makes the bounds tight.
We treat the constraints as independent, since their sources publish no covariances between them. Some share assumptions or objects: the equivalent-width distributions of Refs.~\cite{Whitler:2019nul,2022MNRAS.517.3263B,Mason:2019ixe} use the same framework, and those of Refs.~\cite{2022MNRAS.517.3263B,Mason:2019ixe} partly the same lensing fields, while Refs.~\cite{Umeda:2025kwj,2025ApJS..278...33K} use the same galaxies through different signatures, the damping wing of the stacked spectra and the Ly$\alpha$ equivalent width.
Where a source offers alternatives we use the conservative one: the most permissive transmission model of Ref.~\cite{2022ApJ...927...36W} and the fit with an ionized bubble of Ref.~\cite{Fausey:2024xwt}. The two GRBs and the individual quasars~\cite{Totani:2005ng,Fausey:2024xwt,Greig:2021hpl} probe single sightlines, whose neutral fraction can differ from the global value by a few tenths during reionization~\cite{McQuinn:2007gm,Fausey:2024xwt}. The posteriors of Ref.~\cite{Greig:2021hpl} include this scatter, from synthetic damping wings drawn in a single simulation of reionization, but not the dependence on its morphology; the two GRB constraints fit a uniform neutral fraction along their sightlines and their errors do not include it, although Ref.~\cite{Fausey:2024xwt} estimates that about one in ten sightlines at $z\simeq6.3$ would appear fully ionized for $\xHI\simeq0.25$.

Some sources also report choices that their quoted errors do not include. Reference~\cite{Durovcikova:2024nzi} fits two simulations of equal standing, of which we use ATON; the fit of Ref.~\cite{Fausey:2024xwt} has a reduced $\chi^2$ of about $3.5$, which we do not rescale; the errors of Ref.~\cite{Zhu:2026auu} are statistical, with a calibration extrapolated beyond $\xHI=0.82$; and the simulations behind Refs.~\cite{2022MNRAS.517.3263B,Mason:2019ixe} stop at $\xHI=0.95$, so their posteriors between $0.95$ and $1$ are interpolated to a value at $\xHI=1$ that each framework sets by assumption.

The redshifts are spectroscopic for 27 of the 36 constraints, which use the spectra of the objects themselves: the afterglows of the two GRBs~\cite{Totani:2005ng,Fausey:2024xwt}, the quasars~\cite{Greig:2021hpl,Durovcikova:2024nzi,Davies:2025zbl} and the galaxies observed with JWST~\cite{2025ApJS..278...33K,Umeda:2025kwj,Zhu:2026auu}. The other nine use samples selected from photometry, of which only a part is confirmed by spectroscopy. The four luminosity functions of Ref.~\cite{2025ApJS..277...37U} and that of Ref.~\cite{2022ApJ...927...36W} count narrow-band candidates; their sources estimate the foreground contamination of such samples at $8$--$19\%$, and Ref.~\cite{2025ApJS..277...37U} applies no correction for it. The equivalent-width distributions of Refs.~\cite{Whitler:2019nul,2022MNRAS.517.3263B,Mason:2019ixe} use Lyman-break candidates, most of them without detected Ly$\alpha$: 12 of 68 are detected in Ref.~\cite{Whitler:2019nul} and 2 of 68 at $z\simeq7.6$ in Ref.~\cite{2022MNRAS.517.3263B}, and two of the 29 objects of Ref.~\cite{Mason:2019ixe} have a spectroscopic redshift. References~\cite{2022MNRAS.517.3263B,Mason:2019ixe} weight each candidate by its photometric redshift distribution. We use these constraints as published.

Among the detections, the constraint of Ref.~\cite{2025ApJS..277...37U} at $z=7.3$, $\xHI=0.75^{+0.09}_{-0.13}$, is the only one whose alternative analyses of the same data differ by several times its quoted error, and we test it separately. Over the luminosity range used for $\xHI$, the data are the luminosity function of Ref.~\cite{Konno:2014fja}, built from seven photometric candidates of which one was observed spectroscopically, and an upper limit from the sample of Ref.~\cite{2025ApJS..277...37U}. The model luminosity function falls fastest with $\xHI$ between $0.6$ and $0.8$, by $1.6$--$2.2$ in $\log_{10}\phi$ per unit $\xHI$, so the Poisson errors of these few objects translate into the tight quoted error. The model itself carries no uncertainty on the intrinsic population. Analyses of the same luminosity function with other models find $\xHI=0.39^{+0.12}_{-0.08}$~\cite{2021ApJ...923..229G} and $0.83^{+0.06}_{-0.07}$~\cite{Morales:2021fzt}, while the independent Hyper Suprime-Cam data at the same redshift give $\xHI>0.28$~\cite{2021ApJ...923..229G}, while Ref.~\cite{2023ApJS..268...24K} finds that the candidates of Ref.~\cite{2025ApJS..277...37U} at this redshift could be explained by background fluctuations, and Ref.~\cite{Ota:2017bzt} that the selection of Ref.~\cite{Konno:2014fja} behaves similarly to the dropout technique, which could undercount the emitters.
The best fits of all four models predict $\xHI=0.51$--$0.62$ at $z=7.3$, so this constraint adds $1.7$ (fixed-width tanh) to $3.8$ (free-width tanh) to their $\chi^2$. Removing it changes the comparison of the double tanh with the free-width tanh from $\Delta\chi^2=-2.7$ and $\ln(\mathcal{Z}/\mathcal{Z}_{\rm Free\,tanh})=+0.06$ to $-2.7$ and $-0.38$, that of the Weibull history from $-0.5$ and $+0.19$ to $-0.4$ and $-0.67$, and that of the fixed-width tanh from $+7.0$ and $-1.19$ to $+7.9$ and $-1.53$, and it moves the midpoints to higher redshift by $0.12$--$0.15$; the conclusions of Sec.~\ref{Sec:ModelComparison} are unchanged.

\section{\texorpdfstring{The kSZ likelihood and its calibration factor $B_{\rm kSZ}$}{The kSZ likelihood and its calibration factor B\_kSZ}} \label{App:kSZCalibration}
\subsection{Likelihood} \label{App:kSZLikelihood}
The factor $A_{\rm kSZ}$ enters linearly with a Gaussian prior, so we marginalize over it analytically: its width adds in quadrature to the SPT-3G error.
The log-normal prior on $B_{\rm kSZ}$ has no closed-form marginal, so we integrate over $\ln B_{\rm kSZ}$ numerically:
\begin{align}
    \chi^2_{\rm kSZ}&{}=-2\ln\mathcal{L}_{\rm kSZ}
    \nonumber\\
    &{}=-2\ln\int\frac{\mathrm{d}\ln B_{\rm kSZ}}{\sqrt{2\pi}\,\sigma_B}\,
    \exp\!\left[-\frac{(\ln B_{\rm kSZ})^2}{2\sigma_B^2}-\frac{r_B^2}{2\sigma_0^2}\right],
    \nonumber\\
    r_B&{}=D^{\rm kSZ}_{3000}-\bar{A}_{\rm kSZ}\,D^{\rm homo}_{3000}-B_{\rm kSZ}\,D^{\rm patchy}_{3000},
    \label{Eq:bullet-ksz-likelihood}
\end{align}
where $\bar{A}_{\rm kSZ}$ is the mean value of $A_{\rm kSZ}$, so that $\bar{A}_{\rm kSZ}\,D^{\rm homo}_{3000}=1.82\,\mu{\rm K}^2$, $\sigma_0=\sqrt{0.87^2+0.44^2}\,\mu{\rm K}^2=0.97\,\mu{\rm K}^2$ and $\sigma_B=1/3$.
For the free-$A_L$ flow, $\bar{A}_{\rm kSZ}\,D^{\rm homo}_{3000}=1.73\,\mu{\rm K}^2$ and $\sigma_0=0.96\,\mu{\rm K}^2$.
With a Gaussian prior $B_{\rm kSZ}\propto\text{Gaussian}\!\left(1,(1/3)^2\right)$ instead, which lets $B_{\rm kSZ}$ approach zero, the evidence ratios of Sec.~\ref{Sec:ModelComparison} change by at most $0.07$, the pairwise $\Delta\chi^2$ by at most $0.08$, and the posteriors of Sec.~\ref{Sec:ExampleCases} by less than $0.1\sigma$.
The same form can absorb other additive systematics: replacing $A_{\rm kSZ}\,D^{\rm homo}_{3000}$ by $A_{\rm kSZ}\,D^{\rm homo}_{3000}+\Delta D^{\rm sys}_{3000}$, with a Gaussian prior on $\Delta D^{\rm sys}_{3000}$, shifts the residual of Eq.~(\ref{Eq:bullet-ksz-likelihood}) and adds the variance of $\Delta D^{\rm sys}_{3000}$ to $\sigma_0^2$.   

\subsection{\texorpdfstring{Calibration of the patchy term and the prior on $B_{\rm kSZ}$}{Calibration of the patchy term and the prior on B\_kSZ}} \label{App:kSZPatchyCalibration}
Equation~(\ref{Eq:bullet-ksz-scaling}) is the AMBER fit of Refs.~\cite{Kramer:2025uwv,Trac:2021qbn} with $\Delta z_{90}$ replaced by our duration and its coefficient recalibrated. The fit was made on the modified-Weibull histories of AMBER with the $5\%$--$95\%$ duration $\Delta z_{90}$ and the coefficient $1.75\,\mu{\rm K}^2$. SPT-3G take the fit as exact, with the same coefficient and duration~\cite{SPT-3G:2026mcr}. For this family $\Delta z_{\rm HPDR}$ is shorter than $\Delta z_{90}$ by a factor that depends only on the asymmetry, $\Delta z_{\rm HPDR}/\Delta z_{90}=\{1, 0.90, 0.81, 0.77, 0.74\}$ for $A_z=\{1, 2, 3, 4, 5\}$, so substituting $\Delta z_{\rm HPDR}$ alone would lower the prediction by $0$, $8\%$, $14.5\%$, $18\%$ and $20.5\%$. No single coefficient removes this offset for every $A_z$. We match the fit at the fiducial asymmetry of AMBER, $A_z=3$, which raises the coefficient to $1.75\times0.81^{-0.75}=2.05\,\mu{\rm K}^2$. The calibrated relation then equals the fit at $A_z=3$, is $8\%$ above it at $A_z=2$ and $17\%$ above it for a symmetric history ($A_z=1$, or a tanh), and is $7\%$ below it at $A_z=5$. We put this calibration in the coefficient rather than in $B_{\rm kSZ}$, so that $B_{\rm kSZ}=1$ remains the fiducial value, and the prior on $B_{\rm kSZ}$ covers the remaining dependence on $A_z$. Our treatment thus differs from that of SPT-3G in two ways, the calibrated duration and the marginalization over $\ln B_{\rm kSZ}\propto\text{Gaussian}(0,\sigma_B^2)$ with $\sigma_B=1/3$ (Sec.~\ref{Sec:kSZ}), and we show the effect of both on the Weibull history (Sec.~\ref{Sec:WeibullHistory}), where the asymmetry matters most.
We take a log-normal prior because a patchy signal must exist, so $B_{\rm kSZ}>0$, and the error is fractional, so $B_{\rm kSZ}$ and $1/B_{\rm kSZ}$ are equally likely. The median $B_{\rm kSZ}=1$ keeps the calibrated AMBER fit as the central prediction.

At fixed midpoint and duration, the patchy power changes by about $10\%$ with the mean free path within AMBER, and only weakly with the minimum halo mass of the sources~\cite{Chen:2022lhr}. Across other simulations it changes by a factor $1.6$ with the minimum halo mass~\cite{Paul:2020fio}, by $35$--$50\%$ with the clustering of the sources~\cite{Lopez:2025bpg}, and by a factor $0.63$ with the morphology parameter of Ref.~\cite{Gorce:2020pcy} (its Fig.~6). Read as $\pm1\sigma$, these ranges give $\sigma_B\approx0.15$--$0.23$; adding in quadrature the residual of the calibration, about $0.12$, gives $0.19$--$0.26$, and we take the wider $\sigma_B=1/3$. With $\sigma_B=0.2$, the low end of this range, the evidence ratios of Sec.~\ref{Sec:ModelComparison} change by at most $0.10$, the pairwise $\Delta\chi^2$ by at most $0.05$, and the posteriors of Sec.~\ref{Sec:ExampleCases} by less than $0.1\sigma$.
The prior on $B_{\rm kSZ}$ can be adapted to specific source models. In the simulation of transient early reionization by supermassive Pop~III stars of Ref.~\cite{Bansal:2026rwr} (Sec.~\ref{Sec:kSZ}), a flash that raises $\tau$ by $0.037$ adds only $0.48\,\mu{\rm K}^2$ at $\ell=3000$, about $13\,\mu{\rm K}^2$ per unit $\tau$, compared with $34\,\mu{\rm K}^2$ per unit $\tau$ for an extended galaxy-driven history that reaches the same optical depth. The comparison of Sec.~\ref{Sec:kSZ} corresponds to $B_{\rm kSZ}\simeq0.9$ for our relation on the history with the flash and to $B_{\rm kSZ}\simeq0.7$ on the one without it, and to $B_{\rm kSZ}\simeq0.4$ for the original relation with $\Delta z_{90}$ on the history with the flash. Our relation does not follow the increment itself: with it the flash adds $0.10\,\mu{\rm K}^2$ instead of $0.48\,\mu{\rm K}^2$.

\begin{figure}[tbp]
    \centering
    \includegraphics[width=\columnwidth]{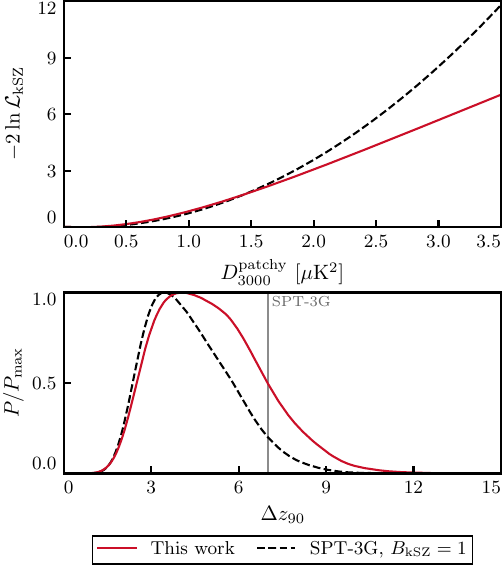}
    \caption{\label{Fig:ksz_calibration}
        Effect of the kSZ calibration on the Weibull history.
        \textit{Upper panel:} kSZ likelihood as a function of the predicted patchy power, with the homogeneous contribution marginalized as in Table~\ref{Tab:model_comparison_chisq}.
        The solid red curve uses our calibrated relation with a log-normal prior on $B_{\rm kSZ}$.
        The dashed black curve uses the SPT-3G relation~\cite{SPT-3G:2026mcr} with coefficient $1.75\,\mu{\rm K}^2$, duration $\Delta z_{90}$ and $B_{\rm kSZ}=1$.
        \textit{Lower panel:} Posterior distributions of $\Delta z_{90}$ for the same two prescriptions with CMB + $\xHI$ + kSZ, each normalized to its maximum.
        The vertical gray line marks the SPT-3G $95\%$ upper limit, $\Delta z_{90}<7.0$~\cite{SPT-3G:2026mcr}.
    }
\end{figure}

Within Ref.~\cite{Aggarwal:2026ogm}, the Biased Exclusion prescription reduces the patchy power at $\ell=3000$ relative to their Biased Poisson prescription.
Relative to its no-flash baseline, their fiducial Biased Exclusion flash adds about $1.9\,\mu{\rm K}^2$ at this multipole for $\Delta\tau\simeq0.03$, about five times as much power per unit added optical depth as the flash of Ref.~\cite{Bansal:2026rwr}.
In the latter simulation, the large-scale bias of the ionized relics falls to $0.6$--$0.7$ by the flash peak at $z\simeq23$, compared with a host-halo bias of $7.7$. The relics become anticorrelated with matter at $z\simeq17$--$19$.
The upper panel of Fig.~\ref{Fig:ksz_calibration} compares the two kSZ likelihoods as a function of the patchy power that each relation predicts. They differ only through the marginalization over $B_{\rm kSZ}$: ours is slightly more constraining below $1.45\,\mu{\rm K}^2$, where the two curves cross, and less constraining above, $-2\ln\mathcal{L}_{\rm kSZ}=4.36$ instead of $5.78$ at $2.5\,\mu{\rm K}^2$. For the same history the two predictions differ by the factor given above, which depends on $A_z$: over the Weibull posterior ours is $0.92^{+0.12}_{-0.07}$ times that of SPT-3G, below one for most of it because the posterior favors $A_z>3$. On the Weibull posterior, the relation of SPT-3G predicts $D^{\rm patchy}_{3000}=1.78^{+0.53}_{-0.48}\,\mu{\rm K}^2$, compared with $1.64^{+0.42}_{-0.35}\,\mu{\rm K}^2$ for ours.
The data pull $B_{\rm kSZ}$ slightly below one, $B_{\rm kSZ}=0.94^{+0.31}_{-0.24}$ against $1.00^{+0.40}_{-0.28}$ for the prior, because the homogeneous term, whose prior is centered on $1.82\,\mu{\rm K}^2$, already accounts for most of the measured $1.98\,\mu{\rm K}^2$.
With the relation of SPT-3G taken as exact, we find $\Delta z_{90}=4.12^{+1.73}_{-1.27}$ instead of $4.82^{+2.02}_{-1.65}$: the $95\%$ upper limit goes from $8.3$ to $7.0$ and the fraction below the SPT-3G bound of $7.0$ from $86\%$ to $95\%$ (Table~\ref{Tab:ksz_calibration}). With their relation the kSZ amplitude constrains $\Delta z_{90}$ alone, while with ours it constrains a combination of $\Delta z_{90}$ and $A_z$: at fixed $\Delta z_{90}$, a more asymmetric history, with a longer tail of slow ionization at high redshift, has a shorter $\Delta z_{\rm HPDR}$ and a smaller predicted power. The duration moves by $0.4\sigma$, $A_z$ by $0.3\sigma$, and the midpoint by less than $0.1\sigma$.
Against the free-width tanh, $\Delta\chi^2=-0.48$ instead of $-0.47$ and $\ln(\mathcal{Z}/\mathcal{Z}_{\rm Free\,tanh})=-0.94$ instead of $-0.41$.
For the double tanh, also asymmetric, the log evidence ratio falls from $-0.37$ to $-0.88$ and $\Delta\chi^2$ goes from $-2.62$ to $-2.38$.
Taking the SPT-3G relation as exact thus lowers the log evidence of both asymmetric models relative to the free-width tanh by about $0.5$, with little change in the relative quality of the best fits.
The two changes act in the same direction.
With the SPT-3G relation and our log-normal prior on $B_{\rm kSZ}$, we find $\Delta z_{90}=4.48^{+1.96}_{-1.48}$, with a $95\%$ upper limit of $7.8$.
Marginalizing over $B_{\rm kSZ}$ thus increases the median duration by about $0.2\sigma$ and adopting our definition of the duration and recalibrating the coefficient increases it by a further $0.2\sigma$.
Neither change alters the conclusions of Sec.~\ref{Sec:ModelComparison}: the three models with a free width remain within one unit of $\ln\mathcal{Z}$ of each other. Both will matter more with more precise kSZ data: $\sigma_B\,D^{\rm patchy}_{3000}\simeq0.55\,\mu{\rm K}^2$ is already comparable to the $0.87\,\mu{\rm K}^2$ error.

\begin{table}[tbp]
\centering
\caption{\label{Tab:ksz_calibration}
    Effect on the Weibull history of our two changes to the SPT-3G treatment of the patchy kSZ term, with CMB + $\xHI$ + kSZ (App.~\ref{App:kSZPatchyCalibration}).
    ``Calibrated'': our relation with duration $\Delta z_{\rm HPDR}$, coefficient $2.05\,\mu{\rm K}^2$ and a log-normal prior on $B_{\rm kSZ}$.
    ``SPT-3G'': the relation of Ref.~\cite{SPT-3G:2026mcr} with duration $\Delta z_{90}$ and coefficient $1.75\,\mu{\rm K}^2$, taken as exact ($B_{\rm kSZ}=1$).
    The rows give medians with $68\%$ ranges, the one-sided $95\%$ limit, the fraction below the SPT-3G bound, $\chi^2_{\rm kSZ}$ at the best fit and the comparison with the free-width tanh treated alike.
    $D^{\rm patchy}_{3000}$ is computed with the duration definition and coefficient of each column.
}
\begin{tabular*}{\columnwidth}{@{\extracolsep{\fill}}lcc@{}}
\toprule
 & Calibrated & SPT-3G \\
\midrule
$z_{\rm mid}$ & $7.30^{+0.17}_{-0.14}$ & $7.31^{+0.17}_{-0.14}$ \\
$\Delta z_{90}$ & $4.82^{+2.02}_{-1.65}$ & $4.12^{+1.73}_{-1.27}$ \\
$A_z$ & $5.4^{+4.5}_{-3.0}$ & $4.2^{+4.1}_{-2.4}$ \\
$\Delta z_{90}$, $95\%$ upper limit & $8.3$ & $7.0$ \\
$P(<7.0)$ & $86\%$ & $95\%$ \\
$D^{\rm patchy}_{3000}$ [$\mu{\rm K}^2$] & $1.64^{+0.42}_{-0.35}$ & $1.58^{+0.49}_{-0.37}$ \\
$B_{\rm kSZ}$ & $0.94^{+0.31}_{-0.24}$ & $1$ \\
$\chi^2_{\rm kSZ}$ (best fit) & $1.42$ & $0.95$ \\
$\Delta\chi^2$ vs. Free tanh & $-0.47$ & $-0.48$ \\
$\ln(\mathcal{Z}/\mathcal{Z}_{\rm Free\,tanh})$ & $-0.41$ & $-0.94$ \\
\bottomrule

\end{tabular*}
\end{table}

\subsection{Foreground model and homogeneous term} \label{App:kSZForeground}
We test the dependence on the foreground model by repeating the comparison of Sec.~\ref{Sec:ModelComparison} with the ``free CIB+SZ'' and ``Agora templates'' amplitudes of Ref.~\cite{SPT-3G:2026mcr}, $2.5\pm1.1$ and $3.96\pm0.82\,\mu{\rm K}^2$, in place of the baseline ``free CIB, $\ell^\alpha$ G15 SZ'' amplitude, $1.98\pm0.87\,\mu{\rm K}^2$ (Table~\ref{Tab:ksz_foreground}).
We reweight the CMB + $\xHI$ posteriors with each kSZ likelihood (the effective sample size stays above $88\%$ of that of the sampled posterior). For the baseline value this returns the evidence ratios of Table~\ref{Tab:model_comparison_chisq} within $0.01$, and reweighting the CMB + $\xHI$ + kSZ posteriors instead gives the same evidence ratios within $0.02$.
A larger kSZ amplitude favors longer histories. For the Weibull history we find $\Delta z_{90}=4.8^{+2.0}_{-1.6}$, $5.2^{+2.0}_{-1.8}$ and $5.8^{+2.0}_{-1.9}$ for the three values, with $95\%$ upper limits of $8.3$, $8.7$ and $9.4$; with the largest value the kSZ amplitude no longer shortens the history ($5.7^{+2.2}_{-1.9}$ for CMB + $\xHI$).
The evidence ratio of the Weibull history against the free-width tanh rises from $-0.41$ to $-0.17$ and $+0.34$, and that of the double tanh from $-0.37$ to $-0.21$ and $+0.17$. That of the fixed-width tanh, the shortest history, falls from $-0.81$ to $-1.04$ and $-1.61$, and its fit worsens from $\Delta\chi^2=+6.2$ to $+6.7$ and $+7.9$ ($2.5\sigma$, $2.6\sigma$ and $2.8\sigma$ for one parameter).
The conclusions of Sec.~\ref{Sec:ModelComparison} are unchanged: the three models with a free width remain indistinguishable, with evidence ratios below one in absolute value, and the fixed-width tanh has the worst fit.

\begin{table}[tbp]
\centering
\caption{\label{Tab:ksz_foreground}
    Robustness of the model comparison to the kSZ measurement and to the treatment of the homogeneous term, with CMB + $\xHI$ + kSZ (App.~\ref{App:kSZForeground}). The first three columns use the total kSZ amplitude at $\ell=3000$ from each of the three foreground fits of SPT-3G~\cite{SPT-3G:2026mcr}, in $\mu{\rm K}^2$: ``free CIB, $\ell^\alpha$ G15 SZ'' (our baseline), ``free CIB+SZ'' and ``Agora templates''. The last column keeps the baseline amplitude but treats the uncertain terms closer to Ref.~\cite{Thornton:2026bwk}: a flat prior on the homogeneous term and a one-sided foreground shift $s_{\rm kSZ}$ of width $0.5\,\mu{\rm K}^2$, convolved instead of added in quadrature. $\Delta\chi^2=\chi^2_{\rm tot}-\chi^2_{{\rm tot},\,{\rm Free\,tanh}}$ at the best fits; the last rows give the duration of the Weibull history.
}
\setlength{\tabcolsep}{1pt}
\begin{tabular*}{\columnwidth}{@{\extracolsep{\fill}}lcccc@{}}
\toprule
 & \multicolumn{3}{c}{SPT-3G foreground fit} & \\
 & Baseline & Free SZ & Agora & Ref.~\cite{Thornton:2026bwk} \\
 & $1.98\pm0.87$ & $2.5\pm1.1$ & $3.96\pm0.82$ & $1.98{+}s_{\rm kSZ}$ \\
\midrule
\multicolumn{5}{@{}l}{\textit{$\Delta\chi^2$ against Free tanh}} \\
Fixed tanh & $+6.20$ & $+6.69$ & $+7.92$ & $+6.73$ \\
Weibull & $-0.47$ & $-0.49$ & $-0.55$ & $-0.49$ \\
Double tanh & $-2.62$ & $-2.66$ & $-3.04$ & $-2.66$ \\
\midrule
\multicolumn{5}{@{}l}{\textit{$\ln(\mathcal{Z}/\mathcal{Z}_{\rm Free\,tanh})$}} \\
Fixed tanh & $-0.81$ & $-1.04$ & $-1.61$ & $-1.06$ \\
Weibull & $-0.41$ & $-0.17$ & $+0.34$ & $-0.19$ \\
Double tanh & $-0.37$ & $-0.21$ & $+0.17$ & $-0.22$ \\
\midrule
\multicolumn{5}{@{}l}{\textit{Weibull history}} \\
$\Delta z_{90}$ & $4.8^{+2.0}_{-1.6}$ & $5.2^{+2.0}_{-1.8}$ & $5.8^{+2.0}_{-1.9}$ & $5.2^{+2.0}_{-1.8}$ \\
$95\%$ limit & $8.3$ & $8.7$ & $9.4$ & $8.6$ \\
$P(<7.0)$ & $86\%$ & $81\%$ & $73\%$ & $82\%$ \\
\bottomrule
\end{tabular*}
\end{table}

Finally, we compare our treatment of the homogeneous term and of the foreground model with one closer to that of Ref.~\cite{Thornton:2026bwk}, which convolves the distributions of the uncertain terms instead of adding their errors in quadrature.
For the homogeneous term we take the range of that work itself as a flat prior, between $0.89$ and $2.13\,\mu{\rm K}^2$ (Sec.~\ref{Sec:kSZ}). We rescale it from $\sigma_8\simeq0.82$, the cosmology of the simulations from which Ref.~\cite{Thornton:2026bwk} takes these amplitudes, to $\sigma_8=0.812$ with the dependence of Eq.~\href{https://arxiv.org/html/2601.20551v2\#S8.E18}{18} of Ref.~\cite{SPT-3G:2026mcr}, so that $0.85<D^{\rm homo}_{3000}<2.04\,\mu{\rm K}^2$. We multiply it by $A_{\rm kSZ}=1.03\pm0.035$, which here carries only the uncertainty of $\sigma_8$, so that the center of the prior is $1.49\,\mu{\rm K}^2$ instead of $1.82\,\mu{\rm K}^2$.

For the foreground model we take the measured amplitude to be $1.98\,\mu{\rm K}^2+s_{\rm kSZ}$, using the ``free CIB, $\ell^\alpha$ G15 SZ'' fit as the baseline. The shift $s_{\rm kSZ}$ follows a split normal centered on zero, with width $0.5\,\mu{\rm K}^2$ on the high side, set by the shift to the ``free CIB+SZ'' fit, and zero on the low side. We leave the ``Agora templates'' fit out of this width because it fits the data poorly (Sec.~\ref{Sec:kSZ}).
We integrate over the homogeneous term analytically and over $A_{\rm kSZ}$, $s_{\rm kSZ}$ and $\ln B_{\rm kSZ}$ numerically, and we normalize the likelihood to its maximum over the patchy power at fixed $B_{\rm kSZ}$, so that $\chi^2_{\rm kSZ}=0$ there, as in Eq.~(\ref{Eq:bullet-ksz-likelihood}).
Note that $A_{\rm kSZ}$ and $s_{\rm kSZ}$ are degenerate, and a change in the latter can be absorbed into a shift in $A_{\rm kSZ} D^{\rm homo}_{3000}$  in \texttt{AstroXHI} but we keep them conceptually distinct here.
The results are close to those of the ``free CIB+SZ'' amplitude (last column of Table~\ref{Tab:ksz_foreground}): the evidence ratios change by at most $0.24$ and $\Delta\chi^2$ by at most $0.53$, and the Weibull history has $\Delta z_{90}=5.2^{+2.0}_{-1.8}$.

\bibliographystyle{apsrev4-2}
\bibliography{biblio1}

\end{document}